\PassOptionsToPackage{unicode}{hyperref}
\PassOptionsToPackage{hyphens}{url}
\PassOptionsToPackage{dvipsnames,svgnames,x11names}{xcolor}
\documentclass[
  11pt,
  a4paper,
]{article}
\usepackage{xcolor}
\usepackage[margin=2.5cm]{geometry}
\usepackage{amsmath,amssymb}
\usepackage{iftex}
\ifPDFTeX
  \usepackage[T1]{fontenc}
  \usepackage[utf8]{inputenc}
  \usepackage{textcomp} % provide euro and other symbols
\else % if luatex or xetex
  \usepackage{unicode-math} % this also loads fontspec
  \defaultfontfeatures{Scale=MatchLowercase}
  \defaultfontfeatures[\rmfamily]{Ligatures=TeX,Scale=1}
\fi
\usepackage{lmodern}
\ifPDFTeX\else
\fi
\IfFileExists{upquote.sty}{\usepackage{upquote}}{}
\IfFileExists{microtype.sty}{% use microtype if available
  \usepackage[]{microtype}
  \UseMicrotypeSet[protrusion]{basicmath} % disable protrusion for tt fonts
}{}
\makeatletter
\@ifundefined{KOMAClassName}{% if non-KOMA class
  \IfFileExists{parskip.sty}{%
    \usepackage{parskip}
  }{% else
    \setlength{\parindent}{0pt}
    \setlength{\parskip}{6pt plus 2pt minus 1pt}}
}{% if KOMA class
  \KOMAoptions{parskip=half}}
\makeatother
\makeatletter
\ifx\paragraph\undefined\else
  \let\oldparagraph\paragraph
  \renewcommand{\paragraph}{
    \@ifstar
      \xxxParagraphStar
      \xxxParagraphNoStar
  }
  \newcommand{\xxxParagraphStar}[1]{\oldparagraph*{#1}\mbox{}}
  \newcommand{\xxxParagraphNoStar}[1]{\oldparagraph{#1}\mbox{}}
\fi
\ifx\subparagraph\undefined\else
  \let\oldsubparagraph\subparagraph
  \renewcommand{\subparagraph}{
    \@ifstar
      \xxxSubParagraphStar
      \xxxSubParagraphNoStar
  }
  \newcommand{\xxxSubParagraphStar}[1]{\oldsubparagraph*{#1}\mbox{}}
  \newcommand{\xxxSubParagraphNoStar}[1]{\oldsubparagraph{#1}\mbox{}}
\fi
\makeatother

\usepackage{longtable,booktabs,array}
\usepackage{calc} % for calculating minipage widths
\usepackage{etoolbox}
\makeatletter
\patchcmd\longtable{\par}{\if@noskipsec\mbox{}\fi\par}{}{}
\makeatother
\IfFileExists{footnotehyper.sty}{\usepackage{footnotehyper}}{\usepackage{footnote}}
\makesavenoteenv{longtable}
\usepackage{graphicx}
\makeatletter
\newsavebox\pandoc@box
\newcommand*\pandocbounded[1]{% scales image to fit in text height/width
  \sbox\pandoc@box{#1}%
  \Gscale@div\@tempa{\textheight}{\dimexpr\ht\pandoc@box+\dp\pandoc@box\relax}%
  \Gscale@div\@tempb{\linewidth}{\wd\pandoc@box}%
  \ifdim\@tempb\p@<\@tempa\p@\let\@tempa\@tempb\fi% select the smaller of both
  \ifdim\@tempa\p@<\p@\scalebox{\@tempa}{\usebox\pandoc@box}%
  \else\usebox{\pandoc@box}%
  \fi%
}
\def\fps@figure{htbp}
\makeatother

\NewDocumentCommand\citeproctext{}{}

\makeatletter
 \let\@cite@ofmt\@firstofone
 \def\@biblabel#1{}
 \def\@cite#1#2{{#1\if@tempswa , #2\fi}}
\makeatother
\newlength{\cslhangindent}
\newlength{\csllabelwidth}
\newenvironment{CSLReferences}[2] % #1 hanging-indent, #2 entry-spacing
 {\begin{list}{}{%
  \setlength{\itemindent}{0pt}
  \setlength{\leftmargin}{0pt}
  \setlength{\parsep}{0pt}
  \ifodd #1
   \setlength{\leftmargin}{\cslhangindent}
   \setlength{\itemindent}{-1\cslhangindent}
  \fi
  \setlength{\itemsep}{#2\baselineskip}}}
 {\end{list}}
\usepackage{calc}

\usepackage{setspace}
\makeatletter
\AtBeginDocument{%
  \@for\bka@env:={theorem,lemma,corollary,proposition,definition,remark,refremark,example,conjecture,exercise,assumption}\do{%
    \@ifundefined{c@\bka@env}{}{\expandafter\counterwithout\expandafter{\bka@env}{section}}}}
\AtBeginDocument{\theoremstyle{definition}\newtheorem{condition}{Condition}%
  }
\newcommand\sjsappendix{%
  \clearpage
  \setcounter{section}{0}\renewcommand\thesection{\Alph{section}}%
  \counterwithin*{equation}{section}\renewcommand\theequation{\thesection.\arabic{equation}}%
  \setcounter{table}{0}\renewcommand\thetable{A\arabic{table}}%
  \setcounter{figure}{0}\renewcommand\thefigure{A\arabic{figure}}%
  \@for\bka@env:={theorem,lemma,corollary,proposition,definition,remark,refremark}\do{%
    \@ifundefined{c@\bka@env}{}{%
      \setcounter{\bka@env}{0}%
      \expandafter\edef\csname the\bka@env\endcsname{A\noexpand\arabic{\bka@env}}}}%
  \begin{center}\Large\bfseries Appendix\end{center}\bigskip}
\makeatother
\newcounter{mainfigures}
\let\sjsappendixorig\sjsappendix
\renewcommand\sjsappendix{%
  \setcounter{mainfigures}{\value{figure}}%
  \sjsappendixorig
  \setcounter{figure}{\value{mainfigures}}\renewcommand\thefigure{\arabic{figure}}}
\AtBeginDocument{\captionsetup[figure]{labelfont=bf,labelsep=space}\captionsetup[table]{labelfont=bf,labelsep=space}}

\usepackage{booktabs}
\usepackage{longtable}
\usepackage{array}
\usepackage{multirow}
\usepackage{wrapfig}
\usepackage{float}
\usepackage{colortbl}
\usepackage{pdflscape}
\usepackage{tabularx}
\usepackage{xltabular}
\usepackage{threeparttable}
\usepackage{threeparttablex}
\usepackage[normalem]{ulem}
\usepackage{makecell}
\usepackage{xcolor}
\makeatletter
\@ifpackageloaded{caption}{}{\usepackage{caption}}
\AtBeginDocument{%
\ifdefined\contentsname
  \renewcommand*\contentsname{Table of contents}
\else
  \newcommand\contentsname{Table of contents}
\fi
\ifdefined\listfigurename
  \renewcommand*\listfigurename{List of Figures}
\else
  \newcommand\listfigurename{List of Figures}
\fi
\ifdefined\listtablename
  \renewcommand*\listtablename{List of Tables}
\else
  \newcommand\listtablename{List of Tables}
\fi
\ifdefined\figurename
  \renewcommand*\figurename{Fig.}
\else
  \newcommand\figurename{Fig.}
\fi
\ifdefined\tablename
  \renewcommand*\tablename{Table}
\else
  \newcommand\tablename{Table}
\fi
}
\@ifpackageloaded{float}{}{\usepackage{float}}
\floatstyle{ruled}
\@ifundefined{c@chapter}{\newfloat{codelisting}{h}{lop}}{\newfloat{codelisting}{h}{lop}[chapter]}
\floatname{codelisting}{Listing}

\usepackage{amsthm}
\theoremstyle{plain}
\newtheorem{theorem}{Theorem}[section]
\theoremstyle{plain}
\newtheorem{corollary}{Corollary}[section]
\theoremstyle{plain}
\newtheorem{proposition}{Proposition}[section]
\theoremstyle{definition}
\newtheorem{definition}{Condition}[section]
\theoremstyle{plain}
\newtheorem{lemma}{Lemma}[section]
\theoremstyle{remark}
\AtBeginDocument{}

\newtheorem{refremark}{Remark}[section]

\makeatother
\makeatletter
\@ifpackageloaded{caption}{}{\usepackage{caption}}
\@ifpackageloaded{subcaption}{}{\usepackage{subcaption}}
\makeatother
\usepackage{bookmark}
\IfFileExists{xurl.sty}{\usepackage{xurl}}{} % add URL line breaks if available
\makeatletter
\@ifundefined{xmpquote}{\newcommand{\xmpquote}[1]{#1}}{}
\makeatother
\hypersetup{
  pdftitle={Sharp bounds for a mean under bounded response-probability ratios},
  pdfauthor={Michael Bücker},
  pdfkeywords={\xmpquote{Efficient influence
function}, \xmpquote{Expectile}, \xmpquote{Missing not at
random}, \xmpquote{Partial identification}, \xmpquote{Sensitivity
analysis}},
  colorlinks=true,
  linkcolor={blue},
  filecolor={Maroon},
  citecolor={Blue},
  urlcolor={Blue},
  pdfcreator={LaTeX via pandoc}}

\title{Sharp bounds for a mean under bounded response-probability
ratios}
\author{Michael Bücker}
\date{}
\begin{document}
\maketitle
\begin{center}
Münster School of Business, FH Münster University of Applied Sciences,
Corrensstraße 25, 48149 Münster, Germany\\
Corresponding author: \texttt{michael.buecker@fh-muenster.de}\\
ORCID: \href{https://orcid.org/0000-0003-0045-8460}{0000-0003-0045-8460}
\end{center}
\begin{abstract}
When missingness may depend on the outcome, the mean of the outcome is
not identified. Sensitivity analyses can bound the ratio of response
probabilities between units with equal covariates, but existing bounds
ignore that the response rate is identified and that no response
probability exceeds one. We derive the sharp set that uses both facts
explicitly. Below a critical response rate each endpoint is an expectile
of the respondents' outcomes; above it, a mixture of the respondents'
mean and a tail mean. As the response rate approaches one, the sharp set
shrinks to a point, whereas bounds ignoring this rate keep their width.
Because the ratio bound leaves the scale of the response probabilities
free, the two regimes meet tangentially when the respondents' outcome
density is continuous and positive near the expectile. With such a
density at all quantiles used, cross-fitted estimators are
asymptotically normal and efficient even with positive probability at
the switching point, without the margin condition used at kinks. If the
limit of one binds almost everywhere, in truth and in a stable fit,
one-sided confidence limits need neither a density nor a correct outcome
model. For earnings in the American Community Survey for Ohio, with
response rate 94\% among workers with reported covariates, using the
response rate narrows the set by 60\% when response probabilities may
differ by a factor of up to 2.7; an exploratory analysis of all workers
gives 19\% to 39\%; in the Current Population Survey, with rate 61\%,
the sets nearly coincide.

\smallskip\noindent\textbf{Keywords} Efficient influence
function $\cdot$ Expectile $\cdot$ Missing not at random $\cdot$ Partial
identification $\cdot$ Sensitivity analysis

\smallskip\noindent\textbf{Mathematics Subject Classification (2020)} 62D10 $\cdot$ 62G05 $\cdot$ 62G15 $\cdot$ 62G20 $\cdot$ 62P20
\end{abstract}

\section{Introduction}\label{sec-intro}

When an outcome is missing for some units and missingness may depend on
the outcome itself, the mean of the outcome is not identified. Without
further assumptions the data bound it only if the outcome is bounded,
and the bounds are wide (Manski 1989). A sensitivity analysis indexes
departures from missingness at random by a parameter and reports the
identified set for each value. We study the family that bounds, by a
factor \(e^{\vartheta}\), the ratio of response probabilities between
any two units with the same covariates. Aronow and Lee (2013) show that
the resulting bounds depend on the response probabilities only through
this ratio. When the covariates are observed for nonrespondents too,
these bounds leave two facts unused: the response rate \(p(x)\) is
identified, and no response probability exceeds one. The response
probabilities in a covariate cell must average to \(p(x)\) without
exceeding one, and this limits how unequal they can be.

We derive the sharp identified set that uses both facts, in explicit
form and for a general outcome (Theorem~\ref{thm-sharp}). Each endpoint
is the maximum of a function of one variable, the share of respondents
in a tail who receive the largest weight, and the response rate limits
this share. We call the upper limit of one on the response probabilities
the cap. Below a critical response rate \(p_c(x)\) the cap does not
bind, and the endpoint is an expectile of the respondents' outcomes.
Above \(p_c(x)\) it is a mixture of the respondents' mean and a tail
mean. The sharp set shrinks to a point as the response rate approaches
one. The set that ignores the response rate keeps its width, and beyond
a threshold response rate it is wider than the bounds that use only a
known range of the outcome (§~\ref{sec-rate}).

The central finding concerns the switch between the two regimes. When
the respondents' outcome density is continuous and positive near the
expectile, the regimes meet tangentially: the gain from the cap is
quadratic in \(p-p_c\), with an explicit constant
(Proposition~\ref{prp-gain}), whereas for a binary outcome it is linear.
The reason is that the ratio bound leaves the scale of the response
probabilities free. The endpoint is a maximum over this scale, so the
cap begins to bind where the derivative is zero. In a model with fixed
limits for the probabilities the corresponding cap produces a kink
(§~\ref{sec-rate}). If the density is also continuous and positive at
the quantiles used in the cap regime, the endpoints are pathwise
differentiable whatever the probability that the covariates lie at the
switching point, and a cross-fitted estimator is asymptotically normal
and attains the efficiency bound (§~\ref{sec-inference}). For trimming
and intersection bounds whose branches meet at a kink, the available
theory assumes a margin condition, which limits the probability of
covariate values near the kink, modifies the estimator there, by
smoothing or by a separate rule (Levis et al. 2025; Semenova 2025a, b;
Heiler et al. 2026), or replaces the standard bootstrap (Masten et al.
2024). Under the stated density condition the sharp bounds for the mean
need none of these. If the cap binds for almost every covariate value,
in truth and under the estimates, and the estimated quantiles converge
to some limit, one-sided confidence limits remain valid, though possibly
conservative, without a density and with a misspecified model for the
outcome (Proposition~\ref{prp-robust}). Inference also holds jointly
over a grid of values of \(\vartheta\), which yields a lower confidence
bound for the breakdown value at which a conclusion fails
(Corollary~\ref{cor-grid}).

The gain is large where the response rate is high, as it often is for
single survey items. §~\ref{sec-application} studies earnings in two
surveys. In the American Community Survey for Ohio, where 94\% of the
workers with reported covariates also report their earnings, the cap
narrows the set at \(\vartheta=1\) by 60\%; in an exploratory analysis
of all workers, many of whom also left covariates blank, the reduction
is 19\% to 39\%. In the Current Population Survey, with a response rate
of 61\%, most covariate cells lie near or below the critical rate and
the two sets nearly coincide. In the simulations of
§~\ref{sec-s-simulation} with estimated nuisance functions, intervals
with nominal coverage 0.90 covered with frequency 0.89 to 0.96, also
when half of the covariate distribution lies at the switching point and
when the outcome model is misspecified or the outcome is rounded and
top-coded.

Without the cap, much is known. The class is then the density-ratio
class of robust Bayesian analysis (DeRobertis and Hartigan 1981;
Wasserman and Kadane 1992), the endpoints of its identified set are
expectiles (Newey and Powell 1987; Bellini et al. 2014), and they have a
representation as the maximum of a one-dimensional function over a tail
fraction (Wasserman and Kadane 1992; Delbaen 2013). The cap bounds the
scale of the density ratio from below by the response rate. Where it
binds, the endpoint is the upper expectation of a density-bounded class
(Bellini et al. 2014), which is also a trimming bound (Lee 2009). New
here are, for the ratio between any two units, the explicit form of the
sharp set under both restrictions, the critical rate at which it changes
form, and the smooth passage between the two forms with its consequence
for inference.

Several papers restrict response or treatment probabilities in related
ways. Aronow and Lee (2013) mention in their § 5 the combination with
nonresponse bounds as an open extension, and Miratrix et al. (2018)
sharpen their bounds with shape restrictions. Tudball et al. (2023) add
population information, including a known response rate, as constraints
to sensitivity analyses for selection bias and compute the bounds by
numerical optimization. They extend the class of Aronow and Lee (2013)
in this way for data with finite support and fixed limits on the
selection probabilities. The use of a known response rate as a
restriction is thus theirs. We bound only the ratio, condition on
covariates, and obtain the sharp set in explicit form, with its
dependence on the response rate and efficient inference, for a general
outcome. Manski (2016) bounds the response probability relative to the
response rate and remarks that the implied set typically lacks a simple
explicit form. The constraint that no probability exceeds one also
appears in models for unmeasured confounding. Basit et al. (2023) bound
the ratio of the observed to the full-data propensity score by fixed
limits and raise the lower limit to the propensity score for this
reason. They compute the bounds by linear programming, and the sharp
bounds of Dorn and Yap (2023) for fixed limits on a density ratio cover
their model. Masten and Poirier (2018) bound the difference of the two
scores and obtain explicit sharp bounds with the constraint. Zhang and
Zhao (2026) impose it in an average-case model. In none of these is the
scale of the probabilities free. Under a ratio bound the constraint
binds only when the response rate is high enough, which creates the two
regimes studied here. The marginal sensitivity model and its relatives
(Tan 2006; Zhao et al. 2019; Dorn et al. 2025) instead bound the
response odds in an interval around a reference value. The model of
Yadlowsky et al. (2022) bounds the odds ratio between two units with the
same covariates, and its bounds are also of expectile type. In these
odds-based models every admissible response probability lies below one
by construction, so the cap does not arise. We bound the ratio of the
probabilities themselves, which reads directly as ``one unit is at most
\(e^{\vartheta}\) times as likely to respond as another'' and is the
parametrization of Aronow and Lee (2013) and, relative to the response
rate, of Manski (2016).

\section{Model and sharp identified set}\label{sec-model}

\subsection{The class of response
mechanisms}\label{the-class-of-response-mechanisms}

We observe \(n\) independent copies of \(O=(X,R,RY)\), where \(Y\) is a
real outcome, \(R\) indicates response and the covariates \(X\) are
always observed. The target is \(\mu=E(Y)\). The law of \(O\) identifies
the response rate \(p(x)=\operatorname{pr}(R=1\mid X=x)\) and the law
\(P_{\mathrm{obs},x}\) of \(Y\) given \(R=1\) and \(X=x\), with mean
\(\mu_{\mathrm{obs}}(x)\) and quantile function
\(F^{-1}_{\mathrm{obs},x}\); \(E_{\mathrm{obs}}\) denotes expectation
under \(P_{\mathrm{obs},x}\). It does not identify the response
probability \(\pi_0(y,x)=\operatorname{pr}(R=1\mid Y=y,X=x)\).

\begin{definition}[Bounded response
ratio]\protect\hypertarget{def-ratio}{}\label{def-ratio}

For a given \(\vartheta\ge0\) and almost every \(x\), \(\pi_0(y,x)\le1\)
for all \(y\) and \[
  \operatorname*{ess\,sup}_y \pi_0(y,x)\le e^{\vartheta}\operatorname*{ess\,inf}_y \pi_0(y,x) .
\]

\end{definition}

The parameter \(\vartheta\) bounds how much more likely one unit is to
respond than another with the same covariates: at \(\vartheta=1\) by a
factor of at most 2.7, at \(\vartheta=2\) by at most 7.4;
\(\vartheta=0\) is missingness at random. For finite \(\vartheta\) and
\(p(x)>0\) the response probability is positive for almost every \(y\).
The laws of \(Y\) in the population and among the respondents then have
the same null sets, so the class excludes outcome values that never
respond. The requirement \(\pi_0\le1\) holds for every response
mechanism. It is informative here because the response probabilities
must also reproduce \(p(x)\): if \(p(x)\) is close to one, few of them
can lie far below it. We call the set obtained without the requirement
the \emph{outer} set; it is the population version of the class of
Aronow and Lee (2013).

Fix \(x\) and suppress it until §~\ref{sec-aggregation}. Write
\(\kappa=e^{\vartheta}-1\) and \[
  \mathcal U(\tau)=\int_{1-\tau}^{1}F^{-1}_{\mathrm{obs}}(v)\,dv ,\qquad
  f(\tau)=\frac{\mu_{\mathrm{obs}}+\kappa\,\mathcal U(\tau)}{1+\kappa\tau}\qquad(0\le\tau\le1).
\] Then \(\mathrm{ES}^{+}(\tau)=\mathcal U(\tau)/\tau\) is the mean of
the upper \(\tau\)-tail of the observed law. Let
\(\bar\tau=\min\{1,(1-p)/(p\kappa)\}\), with \(\bar\tau=1\) when
\(\vartheta=0\).

\subsection{The identified set}\label{the-identified-set}

\begin{theorem}[Sharp identified
set]\protect\hypertarget{thm-sharp}{}\label{thm-sharp}

Suppose \(E(|Y|\mid R=1,X=x)<\infty\) and \(0<p(x)<1\). Under Condition
\ref{def-ratio} the identified set for \(E(Y\mid X=x)\) is the closed
interval \([\mu^{-}(x),\mu^{+}(x)]\) with
\begin{equation}\protect\phantomsection\label{eq-sharp}{
  \mu^{+}(x)=\max_{0\le\tau\le\bar\tau(x)} f(\tau) ,
}\end{equation} and \(\mu^{-}(x)\) the same expression computed for
\(-Y\), negated. At a maximizer \(\tau^{*}\) the extremal response
probability equals \(p(1+\kappa\tau^{*})\) below the quantile
\(F^{-1}_{\mathrm{obs}}(1-\tau^{*})\) and \(e^{-\vartheta}\) times that
value above it, with an intermediate value at the quantile if the
observed law has an atom there, so units with large outcomes respond
least.

\end{theorem}

The proof (Appendix) works with inverse weights \(\omega=1/\pi_0\).
Compatibility with the observed law is \(E_{\mathrm{obs}}(\omega)=1/p\),
and the cap is \(\omega\ge1\). Suppose the smallest value of \(\omega\)
is a given number \(c\). The problem is then a Neyman--Pearson problem
that puts the larger weight \(e^{\vartheta}c\) on an upper tail of mass
\(\tau\). Compatibility then reads \(c(1+\kappa\tau)=1/p\), so the cap
\(c\ge1\) is the restriction \(\tau\le\bar\tau\). The function \(f\) is
quasi-concave for every observed law. So if \(\tau^{\circ}\) is its
smallest maximizer over \([0,1]\), the maximizer in (\ref{eq-sharp}) is
\(\tau^{*}=\min(\tau^{\circ},\bar\tau)\).

For \(0<\alpha<1\) the \(\alpha\)-expectile of a law is the solution
\(m\) of \(\alpha E(Y-m)_{+}=(1-\alpha)E(m-Y)_{+}\) (Newey and Powell
1987); \(\alpha=1/2\) gives the mean. In the interior regime defined
below, \(\mu^{+}\) is the expectile of \(P_{\mathrm{obs}}\) at level
\(\alpha=e^{\vartheta}/(1+e^{\vartheta})\) (Appendix, Lemma A3(iii)).

Write \(h(\tau)=F^{-1}_{\mathrm{obs}}(1-\tau)-f(\tau)\). Then
\(f'(\tau)=\kappa h(\tau)/(1+\kappa\tau)\), and \(h\) changes sign from
positive to negative at \(\tau^{\circ}\). In the interior regime
\(\tau^{\circ}\le\bar\tau\), with the quantile function continuous at
\(1-\tau^{\circ}\), \(F^{-1}_{\mathrm{obs}}(1-\tau^{\circ})=\mu^{+}\):
the threshold at which the extremal response probability switches is the
bound itself. In the other regime, the cap regime,
\(\bar\tau<\tau^{\circ}\); because \(h\) changes sign at
\(\tau^{\circ}\), the cap binds exactly when \(h(\bar\tau)>0\), that is,
when \[
  p>p_c=\frac{1}{1+\kappa\tau^{\circ}} .
\] For every non-degenerate observed law
\(\tau^{\circ}=P_{\mathrm{obs}}(Y>m_{\mathrm{out}})\) with
\(m_{\mathrm{out}}=f(\tau^{\circ})\) (Appendix), so \(p_c\) follows from
the expectile \(m_{\mathrm{out}}\) and the share of respondents above
it.

\begin{proposition}[Closed form when the cap
binds]\protect\hypertarget{prp-closed}{}\label{prp-closed}

If \(\bar\tau(x)<\tau^{\circ}(x)\), then
\(\mu^{+}(x)=p(x)\,\mu_{\mathrm{obs}}(x)+\{1-p(x)\}\,\mathrm{ES}^{+}\{\bar\tau(x)\}\).
Equivalently, the identified set requires
\(E(Y\mid R=0,X=x)\le\mathrm{ES}^{+}\{\bar\tau(x)\}\). The analogous
statement holds for \(\mu^{-}\) with the lower tail mean.

\end{proposition}

This is a modified Manski bound: the nonrespondents may have, on
average, outcomes as large as those in the upper \(\bar\tau\)-tail of
the respondents, but no larger. It is also a trimming bound in the sense
of Lee (2009), with trimming fraction \(\bar\tau=(1-p)/(p\kappa)\). As
\(\vartheta\to\infty\) the set grows to the bounds of Manski (1989) on
the support of the observed law. For a binary outcome, (\ref{eq-sharp})
reduces to the band of Aronow and Lee (2013) intersected with these
bounds (Appendix).

\subsection{Relation to known classes}\label{relation-to-known-classes}

Let \(\phi=p\,\omega\) be the density of the full-data law of \(Y\) with
respect to the observed law. Condition \ref{def-ratio} without the cap
says
\(\operatorname{ess\,sup}\phi\le e^{\vartheta}\operatorname{ess\,inf}\phi\).
This is the density-ratio class of DeRobertis and Hartigan (1981). It is
the union over \(a>0\) of the density-bounded classes
\(\{a\le\phi\le e^{\vartheta}a\}\) (Wasserman and Kadane 1992, Theorem
1). Its upper expectation, the largest mean over the class, is the
expectile of the observed law at level
\(e^{\vartheta}/(1+e^{\vartheta})\) (DeRobertis and Hartigan 1981,
Theorem 4.1; Bellini et al. 2014, Proposition 8). Equation
(\ref{eq-sharp}) with \(\bar\tau=1\) is the representation of Wasserman
and Kadane (1992, Theorem 4(b)) and Delbaen (2013, Theorem 4). The cap
\(\omega\ge1\) is \(\phi\ge p\), so it restricts the union to
\(a\ge p\). Theorem~\ref{thm-sharp} shows what this does: the range of
tail fractions shrinks from \([0,1]\) to \([0,\bar\tau]\). In the cap
regime the endpoint is the upper expectation of the density-bounded
class with \(a=p\) (Wasserman and Kadane 1992; Bellini et al. 2014,
proof of Proposition 9).

\subsection{Aggregation}\label{sec-aggregation}

The extremal response probabilities of Theorem~\ref{thm-sharp} are
threshold functions of \(y\), with a threshold that is measurable in
\(x\). They can therefore be chosen covariate value by covariate value,
and the identified set for \(\mu\) is \([\psi^{-},\psi^{+}]\) with
\(\psi^{\pm}=E\{\mu^{\pm}(X)\}\), finite if \(E(|Y|\mid R=1,X)\) is
integrable.

Two further targets follow. The mean of the nonrespondents,
\(E(Y\mid R=0)=\{\mu-E(RY)\}/\operatorname{pr}(R=0)\), has sharp set
\([\mu_{0}^{-},\mu_{0}^{+}]\) with
\(\mu_{0}^{\pm}=\{\psi^{\pm}-E(RY)\}/\operatorname{pr}(R=0)\). Applied
to \(1\{Y\le t\}\), the binary case gives sharp bounds for the
distribution function at each \(t\), though not jointly as a band, and
inverting them gives bounds for a quantile, sharp under the conditions
of Corollary A2(ii) in the Appendix, as Kline and Santos (2013) do under
a Kolmogorov--Smirnov restriction.

\section{Effect of the response rate}\label{sec-rate}

The outer set is the sharp set with \(\bar\tau=1\), so its width does
not depend on \(p\). Its width \(W_{\mathrm{out}}(\vartheta)\) is the
distance between the expectiles of the observed law at levels
\(e^{\vartheta}/(1+e^{\vartheta})\) and \(1/(1+e^{\vartheta})\). The
width \(W=\mu^{+}-\mu^{-}\) of the sharp set does depend on \(p\). Fix
\(x\) and \(\vartheta>0\), and write \(\mathrm{ES}^{-}(\tau)\) for the
mean of the lower \(\tau\)-tail. Proofs are in the Appendix.

\begin{proposition}[Width as the response rate approaches
one]\protect\hypertarget{prp-rate}{}\label{prp-rate}

Suppose \(E(|Y|\mid R=1,X=x)<\infty\) and the observed law is
non-degenerate. For all \(p\) close enough to one the cap binds on both
sides, and then
\(W=(1-p)\{\mathrm{ES}^{+}(\bar\tau)-\mathrm{ES}^{-}(\bar\tau)\}\). As
\(p\to1\), \(W\to0\), at a rate set by the tails of the observed law:
\(W=(1-p)(b-a)\{1+o(1)\}\) if the observed law has support \([a,b]\);
\(W=(1-p)\,2\sigma\{2\log(1/\bar\tau)\}^{1/2}\{1+o(1)\}\) for Gaussian
tails with scale \(\sigma\); and \(W\asymp(1-p)^{1-1/\alpha}\) if the
upper tail is exactly Pareto with index \(\alpha>1\) and the outcome is
bounded below.

\end{proposition}

\begin{proposition}[The outer set and the assumption-free
bounds]\protect\hypertarget{prp-outer}{}\label{prp-outer}

Suppose the observed law is non-degenerate and the outcome is known a
priori to lie in \([a,b]\), so that the assumption-free bounds have
width \((1-p)(b-a)\). For every \(\vartheta>0\) the outer set is wider
than the assumption-free bounds whenever
\(p>p_0(\vartheta)=1-W_{\mathrm{out}}(\vartheta)/(b-a)\), and
\(0\le p_0(\vartheta)<1\). The sharp set is never wider than the
assumption-free bounds.

\end{proposition}

A sensitivity analysis that ignores the response rate therefore reports,
beyond \(p_0\), an interval wider than one would obtain without any
assumption. The comparison concerns widths; the outer set always lies
within the convex hull of the respondents' support. The threshold
\(p_0\) depends on the a priori range \([a,b]\).

\begin{proposition}[Gain from the cap near the critical response
rate]\protect\hypertarget{prp-gain}{}\label{prp-gain}

Let \(\vartheta>0\) and \(E(|Y|\mid R=1,X=x)<\infty\), let
\(m_{\mathrm{out}}=f(\tau^{\circ})\) be the upper endpoint of the outer
set, and suppose the observed law has a density \(\nu\) that is
continuous and positive in a neighbourhood of \(m_{\mathrm{out}}\). Then
\(\mu^{+}=m_{\mathrm{out}}\) for \(p\le p_c\), and as
\(p\downarrow p_c\) \[
  m_{\mathrm{out}}-\mu^{+}=\frac{(p-p_c)^{2}}{2\kappa\,\nu(m_{\mathrm{out}})\,p_c^{3}}\,\{1+o(1)\} .
\]

\end{proposition}

\begin{figure}

\centering{

\pandocbounded{\includegraphics[keepaspectratio,alt={Two panels. Left, three curves near zero at low response rates, rising steeply to between 0.43 and 0.78 at 0.95. Right, smaller reductions; the curve for 0.50 keeps rising, the others peak at 0.9 and 0.8 and then fall.}]{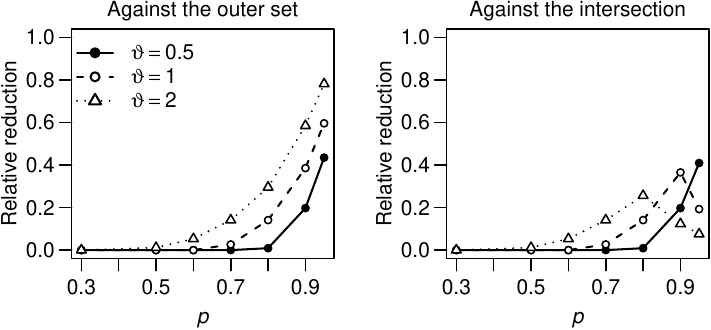}}

}

\caption{\label{fig-gain}Relative reduction in width achieved by the
sharp set, against the response rate \(p\). Left, relative to the outer
set; right, relative to the intersection of the outer set with the
assumption-free bounds. Marginal law of the log earnings of the
respondents in the Current Population Survey (§~\ref{sec-application}),
with the range from 1,000 to 1,099,999 dollars and \(p\) varied
hypothetically; \(\vartheta = 0.5\) (solid), \(\vartheta = 1\) (dashed),
\(\vartheta = 2\) (dotted); points mark the computed values.}

\end{figure}

\begin{figure}

\centering{

\pandocbounded{\includegraphics[keepaspectratio,alt={Two curves at zero for negative values; from zero the dashed line rises linearly to 0.10 and the solid curve bends upwards to 0.03.}]{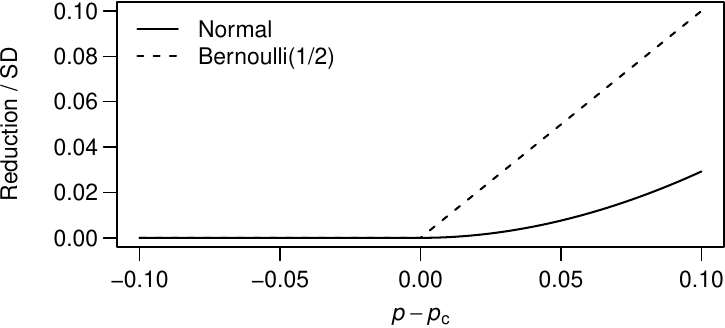}}

}

\caption{\label{fig-local}Reduction of the upper endpoint by the cap, in
units of the standard deviation of the respondents' outcome, against
\(p-p_c\) at \(\vartheta=1\); normal law (solid), quadratic; Bernoulli
law with mean 1/2 (dashed), linear.}

\end{figure}

The endpoint is thus differentiable in \(p\) at \(p_c\) with derivative
zero, and for given \(\vartheta\) and \(p_c\) the gain grows faster the
fewer respondents have outcomes near the expectile. For a binary outcome
the gain is linear in \(p-p_c\) (Fig.~\ref{fig-local}). For a normal law
\(p_c\) is 0.63 at \(\vartheta=1\) and 0.42 at \(\vartheta=2\). These
values serve as a rule of thumb: the gain starts where the response rate
exceeds \(p_c\) and grows quickly from there (Fig.~\ref{fig-gain},
left).

When the range is known, a simpler use of the response rate is to
intersect the outer set with the assumption-free bounds. The sharp set
lies inside this intersection, and the right panel of
Fig.~\ref{fig-gain} compares the two. The gain over the intersection is
largest where neither set dominates: at \(\vartheta=1\) it is 37\% at
\(p=0.9\) and 19\% at \(p=0.95\), and at \(\vartheta=2\) it is 12\% and
8\%. At very high response rates and large \(\vartheta\) the
assumption-free bounds come close to the sharp set when a credible range
is available. The sharp set does not need one.

Because the gain is quadratic, misjudging the regime at a response rate
within order \(n^{-1/2}\) of \(p_c\) moves the endpoint only by order
\(n^{-1}\). This is why inference below needs no condition on how often
\(X\) lies near the switching point. For a binary outcome the endpoint
has a kink at \(p_c\). A continuous law is not sufficient for the
tangential passage: the support must have no gap at the expectile, which
a positive density there ensures. Away from \(p_c\), in the cap regime,
differentiability in \(p\) needs a quantile function that is continuous
at \(1-\bar\tau\), the level used there. Remark A2 in the Appendix has
an example for each case.

The smooth passage is a property of the ratio bound between any two
units. Suppose instead that the ratio \(p(x)/\pi_0(y,x)\) lies between
the fixed limits \(e^{-\vartheta}\) and \(e^{\vartheta}\), as in Basit
et al. (2023). With the cap the lower limit is
\(a=\max(p,e^{-\vartheta})\), and the upper endpoint is
\(a\mu_{\mathrm{obs}}+(e^{\vartheta}-a)\,\mathcal U\{(1-a)/(e^{\vartheta}-a)\}\).
It is constant in \(p\) up to \(p=e^{-\vartheta}\). Its derivative from
the right there is \(-E_{\mathrm{obs}}\{(q-Y)_{+}\}<0\), with \(q\) the
\(e^{\vartheta}/(1+e^{\vartheta})\) quantile of the observed law. This
endpoint has a kink for every non-degenerate law with a continuous
quantile function, however smooth its density. Under Condition
\ref{def-ratio} the scale adjusts to the cap, and the kink disappears.

\section{Estimation and inference}\label{sec-inference}

\subsection{An orthogonal score}\label{an-orthogonal-score}

We estimate \(\psi^{+}\) with a cross-fitted orthogonal score
(Chernozhukov et al. 2018); \(\psi^{-}\) is handled by applying
everything to \(-Y\). The nuisance function is
\(\eta=(p,P_{\mathrm{obs}})\). At each \(x\) write \(m=\mu^{+}(x)\),
\(q=F^{-1}_{\mathrm{obs}}(1-\tau^{*})\), \(D=1+\kappa\tau^{*}\) and
\(\zeta=\{h(\bar\tau)\}_{+}\), which is positive exactly in the cap
regime. The score is
\begin{equation}\protect\phantomsection\label{eq-score}{
  \varphi(O;\eta)=m+\frac{R\{Y+\kappa(Y-q)_{+}+\kappa q\tau^{*}-m D\}}{pD}
  -\frac{\zeta(R-p)}{p^{2}D} ,
}\end{equation} with all quantities evaluated at \(X\). The middle term
is the influence of the respondents' law on \(f(\tau^{*})\). By the
envelope theorem the maximizer \(\tau^{*}\) need not be differentiated,
and the threshold \(q\) enters only through
\(E_{\mathrm{obs}}\{(Y-q)_{+}\}+q\tau^{*}\), whose derivative in \(q\)
vanishes at the truth. The last term is the influence of the response
rate, which enters only through the cap. In the interior regime, where
\(q=m\), the score has the structure of that of Yadlowsky et al. (2022)
for an expectile-type bound. In the cap regime it has the structure of
the debiased trimming score of Semenova (2025b, Definition 4.1). Writing
\(\zeta\) as a positive part rather than with an indicator of the regime
matters for the proofs, because \(\zeta\) is then Lipschitz in the
nuisances across the regime boundary.

Split the sample into \(K\) folds, estimate \(\eta\) on the complement
of each fold, and evaluate the score on the fold. Let \(\hat\psi^{+}\)
be the average of the scores and \((\hat\sigma^{+})^{2}\), written
\(\hat\sigma^{2}\) where only the upper endpoint is concerned, their
sample variance. The estimate \(\hat p\) is truncated to
\([\epsilon,1-\epsilon]\). The same construction for \(-Y\) gives
\(-\hat\psi^{-}\) and \(\hat\sigma^{-}\).

\subsection{Asymptotic normality and efficiency}\label{sec-asymptotics}

The constants \(\epsilon,\delta,\nu_{-},\bar\nu,M,c_1\) below are
positive and do not depend on \(x\) or \(n\). Let
\(\tau_0=\min[\delta,\epsilon/\{\kappa(1-\epsilon)\}]\) and
\(I=[\delta/2,1-\tau_0/2]\), an interval of quantile levels that
contains those at which the extremal response probability can switch.
For an estimate \(\hat\eta\) let \[
e_p(x)=|\hat p(x)-p(x)|,\quad
e_Q(x)=\sup_{u\in I}|\hat F^{-1}_{\mathrm{obs},x}(u)-F^{-1}_{\mathrm{obs},x}(u)|,\quad
e_W(x)=\int_0^1|\hat F^{-1}_{\mathrm{obs},x}(u)-F^{-1}_{\mathrm{obs},x}(u)|\,du ,
\] the last being the Wasserstein distance between the estimated and
true conditional laws, and let \(\|e\|_2\) be the \(L_2(P_X)\) norm. The
assumptions are the following.

\emph{Assumption A1} (positivity). \(\epsilon\le p(x)\le1-\epsilon\).

\emph{Assumption A2} (interior optimum).
\(\delta\le\tau^{\circ}(x)\le1-\delta\), for the law of \(Y\) and for
that of \(-Y\).

\emph{Assumption A3} (density). \(P_{\mathrm{obs},x}\) has a density
\(\nu_x\) that is continuous on the \(c_1\)-neighbourhood of
\(F^{-1}_{\mathrm{obs},x}(I)\), with \(\nu_{-}\le\nu_x\le\bar\nu\)
there; likewise for \(-Y\).

\emph{Assumption A4} (moments). \(E(Y^2\mid R=1,X)\le M\).

\emph{Assumption A5} (rates). \(\|e_p\|_2\), \(\|e_Q\|_2\) and
\(\|e_W\|_2\) are \(o_p(n^{-1/4})\) for each fold, for \(Y\) and for
\(-Y\).

\emph{Assumption A6} (regular estimates). With probability tending to
one, \(\hat P_{\mathrm{obs},x}\) satisfies A2 with \(\delta/2\) in place
of \(\delta\), for all \(x\).

The value \(\tau^{\circ}\) does not change under changes of location and
scale. In an estimated location-scale model it is therefore the same for
all \(x\), and A6 concerns a single estimated error law.

None of these restricts how much mass of \(X\) lies near the boundary
between the regimes. If \(\hat P_{\mathrm{obs},x}\) is represented by
quantiles on a grid of levels, the grid error is part of \(e_Q\) and
\(e_W\), so A5 requires the grid to become finer as \(n\) grows. The
upper limit in A1 keeps \(\bar\tau\) away from zero, where extreme
quantiles would be needed. The theory covers any response rate below a
fixed limit \(1-\epsilon\), with \(\epsilon\) as small as desired, but
not a sequence that approaches one. In a simulation with response rates
between 0.90 and 0.97 the coverage is close to the nominal level
(§~\ref{sec-s-smooth}).

\begin{theorem}[Asymptotic
normality]\protect\hypertarget{thm-inference}{}\label{thm-inference}

Let \(\vartheta>0\) and suppose A1--A6 hold. Then
\(\sigma^{2}=\operatorname{var}\{\varphi(O;\eta)\}>0\),
\(n^{1/2}(\hat\psi^{+}-\psi^{+})\to N(0,\sigma^{2})\) in distribution
and \(\hat\sigma^{2}\to\sigma^{2}\) in probability. The same holds
jointly for both endpoints.

\end{theorem}

The key step (Appendix) is a bound on the conditional bias,
\begin{equation}\protect\phantomsection\label{eq-remainder}{
  \bigl|E\{\varphi(O;\hat\eta)\mid X=x\}-\mu^{+}(x)\bigr|
  \le C\{e_p(x)^{2}+e_Q(x)^{2}+e_W(x)^{2}\} ,
}\end{equation} valid whenever \(e_W(x)\) and \(e_Q(x)\) are below fixed
constants, with \(C\) depending only on \(\vartheta\) and the constants
in A1--A4. The bound holds uniformly across the regime boundary. Under
these conditions the value function
\(c\mapsto f\{\min(c,\tau^{\circ})\}\) is continuously differentiable,
because \(f'(\tau^{\circ})=0\), so misjudging whether the cap binds at
some \(x\) costs only a second-order error: the two branches meet
tangentially. For a bound whose branches meet at a kink, such as the
binary one and with it the distribution function at a fixed \(t\), this
argument fails, and the available theory assumes a margin condition, as
in Semenova (2025a, Assumption 4.4). Remark A2 in the Appendix treats
this case.

The bound also yields efficiency. Missingness at random belongs to the
class, so every law of \(O\) with \(0<p<1\) is compatible with Condition
\ref{def-ratio} and the model is nonparametric.

\begin{proposition}[Efficiency]\protect\hypertarget{prp-efficient}{}\label{prp-efficient}

Let \(\vartheta>0\) and suppose A1--A4 hold for the true law, A1 with
\(2\epsilon\) in place of \(\epsilon\) and A2 with \(2\delta\) in place
of \(\delta\). Consider the submodels \(dP_t=\{1+ts(O)\}dP\) with \(s\)
bounded, of mean zero and continuous in \(y\). Relative to them
\(\psi^{+}\) is pathwise differentiable in the nonparametric model, with
efficient influence function \(\varphi(O;\eta)-\psi^{+}\), whatever the
probability that \(X\) lies at or near the boundary between the regimes.
If A5 and A6 also hold, \(\hat\psi^{+}\) is regular, relative to the
same submodels, and asymptotically efficient.

\end{proposition}

The proof applies (\ref{eq-remainder}) with truth and estimate
exchanged, which gives a remainder \(O(t^{2})\) along smooth submodels
on both sides of the regime boundary. At a kink this fails in general:
the trimming bounds of Heiler et al. (2026) are pathwise differentiable
if and only if the boundary has probability zero. At \(\vartheta=0\) the
score is the augmented inverse-probability-weighted one of missingness
at random.

At high response rates the score is simpler. Where both the truth and
the estimate are in the cap regime,
\(\varphi(O;\hat\eta)=RY+\kappa R(Y-\hat q)_{+}+(1-R)\hat q\). There are
no inverse weights, and the conditional mean is at least \(\mu^{+}(x)\)
for every \(\hat q\) and every law of \(Y\), also one with atoms
(Appendix, Remark A1). If the cap binds almost everywhere, in truth and
under the estimates, and \(\hat q\) converges to some limit, this gives
a valid confidence limit without a density and with a misspecified model
for the conditional law.

\begin{proposition}[Validity under misspecification when the cap
binds]\protect\hypertarget{prp-robust}{}\label{prp-robust}

Suppose that \(0<p(x)<1\), \(E(Y^{2}\mid R=1,X)\le M\) and the cap binds
at the upper endpoint for almost every \(x\). Suppose that, for every
fold, with probability tending to one the cap binds under \(\hat\eta\)
for almost every \(x\), and that \(\|\hat q-\bar q\|_2\to0\) in
probability for one nonrandom function \(\bar q\), the same for all
folds, with \(E\{\bar q(X)^{2}\}<\infty\), not necessarily the true
quantile. Then
\(\liminf_n\operatorname{pr}(\psi^{+}\le\hat\psi^{+}+z_{1-\alpha}\hat\sigma^{+} n^{-1/2})\ge1-\alpha\).

\end{proposition}

The proposition needs neither A3 nor A5, and \(\hat p\) need not be
consistent. The statement for the lower endpoint is the same with
\(-Y\); if the conditions hold for both, the interval of §~\ref{sec-ci}
covers the set with asymptotic probability at least \(1-2\alpha\). The
result concerns coverage and not consistency: \(\hat\psi^{+}\) converges
to a value that is at least \(\psi^{+}\), with equality exactly when,
for almost every \(X\), \(\bar q(X)\) is any of the \(1-\bar\tau(X)\)
quantiles of the observed law, which need not be unique with atoms or
gaps. Otherwise the estimated set is too wide and does not estimate the
sharp set. In the interior regime the bias has no fixed sign, and no
such protection is available.

\subsection{Confidence intervals}\label{sec-ci}

A confidence interval for the identified set is
\([\hat\psi^{-}-z_{1-\alpha}\hat\sigma^{-}n^{-1/2},\ \hat\psi^{+}+z_{1-\alpha}\hat\sigma^{+}n^{-1/2}]\),
where \(z_{1-\alpha}\) is the \(1-\alpha\) quantile of the standard
normal distribution. It covers the set with asymptotic probability at
least \(1-2\alpha\). An interval that covers \(\mu\) itself with
probability \(1-\alpha\) uses the critical value \(c\) of Imbens and
Manski (2004) and Stoye (2009), which solves
\(\Phi(c+n^{1/2}\hat W/\hat s)-\Phi(-c)=1-\alpha\) with
\(\hat W=\hat\psi^{+}-\hat\psi^{-}\) and
\(\hat s=\max(\hat\sigma^{-},\hat\sigma^{+})\); it lies between
\(z_{1-\alpha}\) and the value \(z_{1-\alpha/2}\) needed for the set at
the same level.

\begin{corollary}[Mean of the
nonrespondents]\protect\hypertarget{cor-nonresp}{}\label{cor-nonresp}

Under the conditions of Proposition~\ref{prp-efficient}, including A5
and A6,
\(\hat\mu_{0}^{+}=\{\hat\psi^{+}-n^{-1}\sum_iR_iY_i\}/\{n^{-1}\sum_i(1-R_i)\}\)
is asymptotically normal and efficient, with influence function
\(\varphi_{0}(O)=\{\varphi(O;\eta)-RY-\mu_{0}^{+}(1-R)\}/\operatorname{pr}(R=0)\),
whose sample variance with estimated quantities inserted is consistent.

\end{corollary}

In 300 replications of the simulation design of §~\ref{sec-s-flex} with
additive nuisances and \(n\in\{2000, 5000\}\), coverage of
\([\mu_{0}^{-},\mu_{0}^{+}]\) is between 0.90 and 0.95 at nominal level
0.90.

In practice the set is reported for several values of \(\vartheta\), and
the breakdown value at which a conclusion fails (Kline and Santos 2013;
Masten and Poirier 2020) is read off. The next result covers both uses.

\begin{corollary}[Joint inference over a grid of sensitivity
parameters]\protect\hypertarget{cor-grid}{}\label{cor-grid}

Let \(0<\vartheta_1<\dots<\vartheta_L\) and suppose the conditions of
Theorem~\ref{thm-inference} hold at each \(\vartheta_\ell\). Then the
vector
\(n^{1/2}\{\hat\psi^{\pm}(\vartheta_\ell)-\psi^{\pm}(\vartheta_\ell)\}_{\ell\le L}\)
is asymptotically normal with the covariance matrix of the scores, which
the sample covariance of the estimated scores estimates consistently.
With \(\hat c\) the \(1-\alpha\) quantile of
\(\max_\ell\max(Z_\ell^{+},-Z_\ell^{-})\) for \(Z\) normal with the
estimated correlation matrix of the standardized scores, the intervals
\([\hat\psi^{-}(\vartheta_\ell)-\hat c\,\hat\sigma^{-}_\ell n^{-1/2},\ \hat\psi^{+}(\vartheta_\ell)+\hat c\,\hat\sigma^{+}_\ell n^{-1/2}]\)
cover the sets at all \(\vartheta_\ell\) simultaneously with asymptotic
probability at least \(1-\alpha\).

\end{corollary}

The bands give a lower confidence bound for a breakdown value. For a
value \(v>\psi^{+}(0)\) let \(\vartheta_{\mathrm b}\) be the smallest
\(\vartheta\) with \(\psi^{+}(\vartheta)\ge v\); it exists if \(v\) is
reached at all, since \(\psi^{+}\) is nondecreasing and continuous in
\(\vartheta\). If \(\vartheta_j\) is the first grid point at which the
upper end of the band reaches \(v\), then
\(\vartheta_{\mathrm b}>\vartheta_{j-1}\) with asymptotic probability at
least \(1-\alpha\), where \(\vartheta_0=0\); if the band does not reach
\(v\), then \(\vartheta_{\mathrm b}>\vartheta_L\). For this bound alone
\(z_{1-\alpha}\) may replace \(\hat c\) in the upper limits. When \(v\)
is itself estimated, such as the mean of the respondents, the influence
function of \(\hat v\) is subtracted from the upper scores, and
\(\hat c\) is the \(1-\alpha\) quantile of \(\max_\ell Z_\ell^{+}\) for
their correlation matrix.

The estimated endpoints need not be monotone in \(\vartheta\), although
the true ones are. Replacing each upper limit of the band, computed with
\(\hat c\), by the smallest upper limit at \(\vartheta_\ell\) or any
larger grid value, and each lower limit by the largest lower limit at
\(\vartheta_\ell\) or any larger grid value, makes the band monotone and
keeps its simultaneous coverage.

\section{Simulation}\label{sec-s-simulation}

\subsection{Flexible nuisances}\label{sec-s-flex}

The first design has a nonlinear mean, heteroscedasticity, skewness and
a binding cap. Let \(X = (X_1, X_2, Z) \sim N(0, I_3)\) and
\(Y = \gamma(X) + \sigma(Z)\varepsilon\), where
\(\gamma(x) = \sin(1.5\,x_1) + 0.5\,x_2^2 - 0.5 + 0.6\,z\),
\(\sigma(z) = 0.8\exp(0.4\,z)\) and
\(\varepsilon = (\chi^2_4 - 4)/8^{1/2}\) is independent of \(X\), so
that \(E(Y) = 0\). Responses are drawn with probability
\(\pi_0(y, x) = \operatorname{expit}\{\beta(z, x_1)\}\exp\{b\,F_\varepsilon(\varepsilon)\}\),
where
\(\beta(z, x_1) = 0.4 + 0.9\sin(1.5\,z) + 0.4\,z - 0.4\,x_1 + 0.3\,z x_1\)
and \(b = -0.3\). Larger outcomes are less likely to respond, and the
true selection ratio \(e^{0.3}\) lies within the class for every
\(\vartheta \in \{0.5, 1, 2\}\) considered. The observed law is a
location-scale family with a tilted, skewed error distribution. The cap
binds for 0\%, 26\%, 56\% of the covariate distribution, respectively,
at the upper endpoint and for 1\%, 47\%, 76\% at the lower one. The
design is a stress test outside the sufficient conditions, because the
Gaussian covariates make \(p(x)\) approach zero and the conditional
moments of \(Y\) are not uniformly bounded. The target is computed from
2,000,000 draws of \(X\) and the exact error distribution; its width
\(W\) is 0.32, 0.61, 1.07.

The score is cross-fitted over 5 folds. We fit \(\gamma\) and \(\sigma\)
by a generalized additive location-scale model (Wood et al. 2016) with
smooth terms in all covariates, take \(F_{\mathrm{obs}}^{-1}\) from the
standardized residuals, and fit \(p(x)\) by a generalized additive
logistic model with a tensor-product smooth in \((z,x_1)\) and a smooth
in \(x_2\), truncated to \([0.02, 0.98]\). The plug-in estimator
\(n^{-1}\sum_i \hat\mu^{\pm}(X_i)\) serves as a comparison. The nominal
coverage of the set is 0.90, that is, 0.95 for each endpoint. There are
1000 replications.

\begin{table}

\caption{\label{tbl-sim}Simulation with additive nuisances over 1000
replications. Cov., empirical coverage of the identified set (nominal
0.90, Monte Carlo standard error about 0.009); SD/SE\(^{\pm}\), Monte
Carlo standard deviation over mean estimated standard error for each
endpoint; bias of the score estimators of \(\psi^+\) and \(\psi^-\) and
of the plug-in estimator of \(\psi^+\); \(\bar W_{\mathrm{CI}}/W\), mean
width of the interval relative to the width of the identified set.}

\centering{

\begin{tabular}{rrrrrrrrr}
\toprule
$n$ & $\vartheta$ & Cov. & SD/SE$^{+}$ & SD/SE$^{-}$ & Bias $\hat\psi^+$ & Bias $\hat\psi^-$ & Bias plug-in & $\bar W_{\mathrm{CI}}/W$\\
\midrule
2000 & 0.50 & 0.91 & 1.05 & 1.02 & $0.003$ & $-0.002$ & $-0.005$ & 1.43\\
2000 & 1.00 & 0.92 & 1.07 & 1.01 & $0.008$ & $-0.006$ & $-0.011$ & 1.25\\
2000 & 2.00 & 0.95 & 1.11 & 0.99 & $0.020$ & $-0.017$ & $-0.029$ & 1.19\\
\addlinespace
5000 & 0.50 & 0.91 & 0.99 & 1.00 & $0.002$ & $-0.001$ & $-0.002$ & 1.26\\
5000 & 1.00 & 0.92 & 1.00 & 1.00 & $0.004$ & $-0.002$ & $-0.004$ & 1.15\\
5000 & 2.00 & 0.93 & 1.01 & 1.01 & $0.008$ & $-0.007$ & $-0.012$ & 1.11\\
\bottomrule
\end{tabular}

}

\end{table}%

The intervals cover the set with probability between 0.91 and 0.95
(Table~\ref{tbl-sim}), and the estimated standard errors are accurate at
\(n=5000\). The plug-in estimator of \(\psi^+\) is biased inwards, by
0.029 at \(n = 2000\) and \(\vartheta = 2\). The score estimator moves
the bias outwards at both endpoints, where it does not harm coverage,
and the bias falls with \(n\). Its root mean squared error is 1.02 to
1.16 times that of the plug-in estimator. When the true and the
estimated law are both in the cap regime, the outward direction is a
structural property (Remark~\ref{rem-cap}).

With other nuisance estimators the intervals were wider. In 200
replications of the same design, regression and quantile forests (Athey
et al. 2019; cf. Meinshausen 2006) on a fixed grid of 100 levels covered
with 0.96 to 1.00 and gave intervals 5--11\% wider than the additive
model. Misspecified linear models covered with at least 0.99, with
intervals 37--53\% wider.

\subsection{The switching point and high response
rates}\label{sec-s-smooth}

The second design satisfies A1--A4, places half of the covariate
distribution exactly at the switching point \(p(x)=p_c(x)\), and adds
response rates at which the cap matters most. Let \(X=(X_1,X_2)\) with
independent uniform components on \([-1,1]\). Given \(X\) and \(R=1\)
the outcome is normal with mean \(0.5\sin(3X_1)+0.5\,X_2^2-1/6\) and
standard deviation \(\exp\{0.3\sin(2X_1)\}\). For a normal law
\(\tau^{\circ}\) does not depend on location and scale, so \(p_c\) is
the same for all \(x\) and, by symmetry, for both endpoints: 0.627 at
\(\vartheta=1\) and 0.420 at \(\vartheta=2\). In the design
\emph{switch},
\(p(x)=p_c+0.8\operatorname{sign}(x_1)\max(|x_1|-0.5,0)^2\), so that
\(p(X)=p_c\) with probability one half, and \(p(x)\) leaves this value
smoothly to both sides. In the design \emph{high},
\(p(x)=0.935+0.035\sin(3x_1)\), between 0.90 and 0.97, and the cap binds
everywhere. Every observed law with \(0<p<1\) is compatible with
Condition \ref{def-ratio}, so the observed law is simulated directly.
The \emph{oracle} evaluates the score at the true nuisances. The
estimated version uses the additive location-scale model of
§~\ref{sec-s-flex} and an additive logistic model, with one smooth term
each in \(X_1\) and \(X_2\) and cross-fitting over 5 folds. The spline
bases have a fixed dimension, so A5 holds only up to their approximation
error, which is small for these functions. Intervals are as before, with
1000 replications.

\begin{table}

\caption{\label{tbl-smooth}Simulation with smooth nuisances over 1000
replications. Oracle, score with the true nuisances. Switch, \(p(X)\)
equal to the critical response rate \(p_c\) with probability one half;
High, response rates between 0.90 and 0.97. Cov., empirical coverage of
the identified set (nominal 0.90, Monte Carlo standard error about
0.009); SD/SE\(^{\pm}\), Monte Carlo standard deviation over mean
estimated standard error for each endpoint; bias of \(\hat\psi^{+}\) and
\(\hat\psi^{-}\) with estimated nuisances.}

\centering{

\begin{tabular}{lrrrrrrrrrr}
\toprule
\multicolumn{3}{c}{ } & \multicolumn{3}{c}{Oracle} & \multicolumn{5}{c}{Estimated nuisances} \\
\cmidrule(l{3pt}r{3pt}){4-6} \cmidrule(l{3pt}r{3pt}){7-11}
Design & $\vartheta$ & $n$ & Cov. & SD/SE$^{+}$ & SD/SE$^{-}$ & Cov. & SD/SE$^{+}$ & SD/SE$^{-}$ & Bias$^{+}$ & Bias$^{-}$\\
\midrule
Switch & 1 & 2000 & 0.90 & 1.00 & 0.97 & 0.92 & 0.99 & 0.97 & $0.002$ & $-0.006$\\
Switch & 1 & 5000 & 0.89 & 1.02 & 1.00 & 0.91 & 1.02 & 1.00 & $0.001$ & $-0.002$\\
Switch & 2 & 2000 & 0.88 & 1.01 & 1.01 & 0.93 & 1.00 & 1.00 & $0.006$ & $-0.009$\\
Switch & 2 & 5000 & 0.89 & 0.98 & 0.99 & 0.93 & 0.98 & 0.99 & $0.004$ & $-0.004$\\
\addlinespace
High & 1 & 2000 & 0.91 & 1.00 & 1.00 & 0.93 & 1.00 & 0.99 & $0.004$ & $-0.002$\\
High & 1 & 5000 & 0.90 & 0.99 & 1.02 & 0.91 & 0.99 & 1.02 & $0.000$ & $-0.001$\\
High & 2 & 2000 & 0.91 & 1.01 & 1.00 & 0.93 & 1.00 & 1.00 & $0.005$ & $-0.003$\\
High & 2 & 5000 & 0.90 & 0.98 & 1.02 & 0.91 & 0.98 & 1.02 & $0.001$ & $-0.002$\\
\bottomrule
\end{tabular}

}

\end{table}%

With estimated nuisances, coverage lies between 0.91 and 0.93 with half
of the covariate distribution at the switch and between 0.91 and 0.93 at
high response rates (Table~\ref{tbl-smooth}). The estimated standard
errors are accurate, with a ratio of Monte Carlo standard deviation to
mean estimated standard error between 0.97 and 1.02 over all cells. For
observations with \(p(x)=p_c\) the fit selects the cap formula in a
share of 0.50 to 0.52. Both formulas give the same value there, and as
the tangential passage predicts, the choice does not affect the
coverage.

The oracle covers with 0.88 to 0.90 at the switch. The estimated version
covers more often because the estimation of the nuisances leaves a bias
that points outwards at both endpoints in every cell, by at most 0.21
standard errors; the bias itself falls with \(n\). A smaller experiment
with parametric nuisances, \(n\in\{1000, 4000\}\) and up to the whole
covariate distribution at \(p_c\) gave coverage between 0.89 and 0.92
with estimated nuisances. In a separate run for the oracle, with a share
of 0, 25, 50 and 100\% of the covariate distribution at \(p_c\), up to
20,000 observations and 4,000 to 10,000 replications, coverage was
between 0.88 and 0.91, and its average over \(n\) and \(\vartheta\)
differed by less than 0.01 between the shares. The small shortfall is
thus not tied to the switching point. The bias is negligible and the
standard errors are accurate; a possible explanation is the correlation
between estimate and estimated standard error, 0.55 to 0.77 at the upper
endpoint. Bootstrap-\(t\) limits changed the coverage by at most 0.030
in any cell of the three designs, upwards in the cells with the largest
shortfall.

For a binary outcome the two regimes meet at a kink, and
Theorem~\ref{thm-inference} does not apply. We changed the switch design
to \(\operatorname{pr}(Y=1\mid R=1,X)=0.5+0.25\sin(3X_1)+0.1X_2\), for
which \(p_c(x)\) varies with \(x\), and
\(p(x)=p_c(x)+0.4\operatorname{sign}(x_1)\max(|x_1|-0.5,0)^2\), so that
half of the covariate distribution lies at the kink, with
\(n\in\{2000, 5000, 20000\}\) and the score (\ref{eq-score}) with
\(q=m\) in the interior regime and \(q=1\) in the cap regime. For a
binary outcome \(\tau^{\circ}=\operatorname{pr}(Y=1\mid R=1,X)\), every
threshold in \([0,1]\) is a \(1-\tau^{\circ}\) quantile, and all give
the same mean of the score; \(m\) is the one that solves the expectile
equation. The upper endpoint was covered with probability between 0.951
and 0.981 at nominal level 0.95. The bias of a wrongly selected branch
points outwards (Remark~\ref{rem-cdf}), which protects coverage there
too, but no limit theory or efficiency bound is available at the kink.

\subsection{Misspecified error law and recorded
earnings}\label{sec-s-misspec}

The third design breaks the assumptions behind the estimated nuisances.
We keep the conditional mean and scale of §~\ref{sec-s-smooth} and the
same estimators. In the case \emph{shape} the standardized error is a
centred gamma variable with shape \(\exp(1.7+1.3x_2)\), so its skewness
varies between 0.4 and 1.6 with the covariates, which a location-scale
model excludes. In the case \emph{recorded} the outcome mimics log
earnings with location 10.8 and scale factor 0.8 and normal errors;
earnings are rounded to multiples of 1,000 below 20,000 and of 5,000
above, and top-coded at 250,000, a value that about 5\% of the
respondents share. The target is then the sharp set for the recorded,
discrete outcome. The response rate is \(0.935+0.035\sin(3x_1)\)
(\emph{high}), where the cap binds everywhere, or \(0.75+0.2\sin(3x_1)\)
(\emph{mixed}), which covers both regimes at \(\vartheta=1\).

\begin{table}

\caption{\label{tbl-misspec}Simulation with a misspecified error law
(Shape) and with rounded and top-coded outcomes (Recorded) over 500
replications. High, response rates between 0.90 and 0.97; Mixed, between
0.55 and 0.95. Cov., empirical coverage of the identified set (nominal
0.90, Monte Carlo standard error about 0.013); Cov.\(^{\pm}\), coverage
of each endpoint by its one-sided limit (nominal 0.95); Bias\(^{\pm}\),
mean of the error of \(\hat\psi^{\pm}\) in estimated standard errors.}

\centering{

\begin{tabular}{llrrrrrrr}
\toprule
Outcome & $p(x)$ & $\vartheta$ & $n$ & Cov. & Cov.$^{+}$ & Cov.$^{-}$ & Bias$^{+}$ & Bias$^{-}$\\
\midrule
Recorded & High & 1 & 2000 & 0.94 & 0.98 & 0.95 & $0.27$ & $-0.13$\\
Recorded & High & 1 & 5000 & 0.92 & 0.97 & 0.95 & $0.44$ & $-0.04$\\
Recorded & High & 2 & 2000 & 0.96 & 1.00 & 0.96 & $0.70$ & $-0.17$\\
Recorded & High & 2 & 5000 & 0.95 & 1.00 & 0.95 & $1.15$ & $-0.08$\\
\addlinespace
Recorded & Mixed & 1 & 2000 & 0.92 & 0.95 & 0.97 & $0.15$ & $-0.18$\\
Recorded & Mixed & 1 & 5000 & 0.93 & 0.97 & 0.96 & $0.27$ & $-0.04$\\
Recorded & Mixed & 2 & 2000 & 0.95 & 0.99 & 0.96 & $0.66$ & $-0.22$\\
Recorded & Mixed & 2 & 5000 & 0.95 & 0.99 & 0.96 & $1.02$ & $-0.10$\\
\addlinespace
Shape & High & 1 & 2000 & 0.94 & 0.98 & 0.97 & $0.17$ & $-0.14$\\
Shape & High & 1 & 5000 & 0.93 & 0.95 & 0.98 & $0.07$ & $-0.24$\\
Shape & High & 2 & 2000 & 0.95 & 0.97 & 0.98 & $0.24$ & $-0.37$\\
Shape & High & 2 & 5000 & 0.95 & 0.96 & 0.99 & $0.15$ & $-0.57$\\
\addlinespace
Shape & Mixed & 1 & 2000 & 0.91 & 0.95 & 0.96 & $0.06$ & $-0.15$\\
Shape & Mixed & 1 & 5000 & 0.93 & 0.96 & 0.97 & $0.05$ & $-0.13$\\
Shape & Mixed & 2 & 2000 & 0.93 & 0.95 & 0.97 & $0.14$ & $-0.40$\\
Shape & Mixed & 2 & 5000 & 0.94 & 0.96 & 0.99 & $0.13$ & $-0.49$\\
\bottomrule
\end{tabular}

}

\end{table}%

Coverage lies between 0.91 and 0.96 (Table~\ref{tbl-misspec}), and the
bias points outwards at both endpoints in every cell. At high response
rates this is what Proposition~\ref{prp-robust} predicts; in the mixed
case at \(\vartheta=1\) no result guarantees it. The price is visible at
the upper endpoint of the top-coded outcome, where the mass point lies
near the quantile that the bound uses: at \(\vartheta=2\) the bias grows
from 0.66--0.70 standard errors at \(n=2000\) to 1.02--1.15 at
\(n=5000\). The bias itself is 0.015--0.016 at both sample sizes, so the
interval is conservative and the estimated set stays wider than the
sharp set.

\section{Application: earnings nonresponse in two
surveys}\label{sec-application}

Nonresponse to earnings questions is frequent and depends on earnings
itself (Bollinger and Hirsch 2013). In survey records linked to
administrative earnings it is highest in both tails, even given rich
covariates (Bollinger et al. 2019). Condition \ref{def-ratio} admits
such a U-shaped pattern. We use two public-use files of the U.S. Census
Bureau that differ in the response rate.

\emph{American Community Survey (ACS).} The 2023 one-year file for Ohio
(US Census Bureau 2024a), chosen for its high response rate, contains
33,239 employed wage and salary workers aged 25--64 with no imputed
covariate. The response rate for earnings among them is 0.942.
\emph{Current Population Survey (CPS).} The 2024 Annual Social and
Economic Supplement (US Census Bureau 2024b) contains 49,855 wage and
salary workers of the same age, with a response rate of 0.606; few
covariates are imputed there (at most 6.2\% of the nonrespondents for
any flagged covariate), and we keep these records.

In both files \(R=1\) if earnings were reported and not imputed, and
\(Y = \log\max(\text{earnings}, 1{,}000)\) with annual earnings in US
dollars. The covariates are age, sex, education, race, Hispanic origin,
marital status, class of worker, industry, occupation and hours worked,
and weeks worked in the ACS. The nuisances are the additive models of
§~\ref{sec-s-flex}, cross-fitted over 5 folds with the mgcv package in R
(Wood et al. 2016; R Core Team 2026); §~\ref{sec-s-application} gives
the specification and its calibration on held-out respondents.

\begin{figure}

\centering{

\pandocbounded{\includegraphics[keepaspectratio,alt={Three panels. Left and centre, bands that widen with the sensitivity parameter; in the American Community Survey the dotted outer set lies clearly outside the shaded sharp set, in the Current Population Survey the two nearly coincide. Right, the relative reduction rises to 0.71 in the first survey and to 0.06 in the second.}]{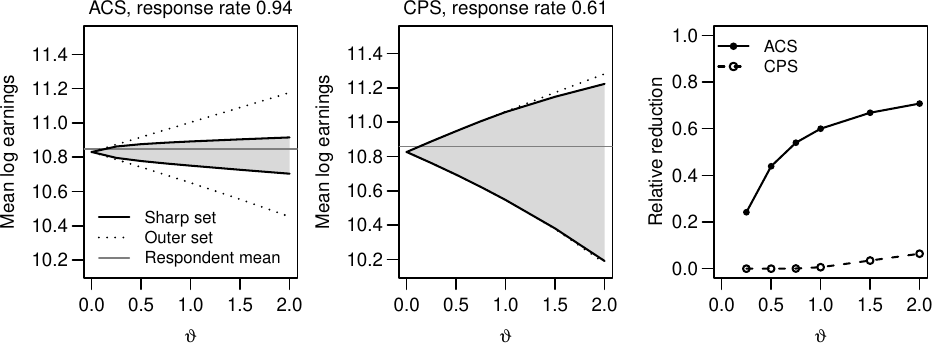}}

}

\caption{\label{fig-cps}Mean log earnings against \(\vartheta\) in the
American Community Survey (left) and the Current Population Survey
(centre): sharp set (shaded), outer set without the cap (dotted) and
respondent mean (grey). Right, reduction in width by the cap, ACS
(solid) and CPS (dashed).}

\end{figure}%

In the ACS the estimated mean under missingness at random is 10.831, and
at \(\vartheta = 1\) the sharp set is \([10.751, 10.892]\)
(Fig.~\ref{fig-cps}). The cap binds for at least one endpoint for more
than 99.9\% of the sample and narrows the set by 60\% compared with the
outer set \([10.651, 11.004]\). At \(\vartheta = 2\) the reduction is
71\%. In terms of the geometric mean, the sharp set at \(\vartheta = 1\)
reaches from 8\% below to 6\% above the missing-at-random value. The
gain does not come from the range of earnings alone: compared with the
intersection of the outer set with the assumption-free bounds in each
covariate cell, for earnings between \$1,000 and \$1,099,999, the sharp
set is still 52\% narrower.

The method needs observed covariates. After a first run on all 41,240
workers we therefore restricted the ACS sample, because 65\% of the
earnings nonrespondents also have an imputed occupation. The 8,001
workers left out have a response rate of 0.356, and the cap gains almost
nothing for them. With the pattern of missing covariates as a further
covariate, the reduction for all workers at \(\vartheta=1\) is between
19\% and 39\%, depending on how the error law of the workers left out is
estimated (§~\ref{sec-s-application}).

What a value of \(\vartheta\) allows can be read from the difference
between nonrespondents and respondents, \(E(Y\mid R=0)-E(Y\mid R=1)\),
whose sharp bounds follow from Corollary~\ref{cor-nonresp}
(Table~\ref{tbl-gap}). Under missingness at random it is \(-0.31\) in
the ACS and \(-0.08\) in the CPS, because the two groups differ in their
covariates. In the ACS at \(\vartheta=0.25\) it lies in
\([-0.90, 0.24]\), so the geometric mean of the nonrespondents' earnings
may be 59\% below to 27\% above that of the respondents. At
\(\vartheta=1\) it may be 81\% below or 2.11 times as high, in the CPS
55\% below or 1.67 times as high. The same \(\vartheta\) is thus a
stronger departure from missingness at random when the response rate is
high. The reason is that in cells where the cap binds, every
nonrespondent at the upper endpoint earns at least the \(1-\bar\tau\)
quantile of the respondents in the same cell, at a response rate of 0.94
and \(\vartheta=1\) the range of the top 3.6\%.

In the CPS, where the response rate lies below the critical value 0.63
of a normal law at \(\vartheta = 1\), the sharp set at this value is
\([10.547, 11.059]\). The cap binds for at least one endpoint for 53\%
of the sample and narrows the set by 0.6\%, as the tangential passage
predicts for response rates near \(p_c\); at \(\vartheta = 2\) it
narrows the set by 6\%.

The breakdown value for the respondent mean is 0.111 in the ACS and
0.128 in the CPS. Simultaneous bands over a grid of \(\vartheta\) from
0.02 to 2 (Corollary~\ref{cor-grid}) show that it exceeds 0.08 and 0.10,
respectively, each with confidence 0.90. In the CPS the respondent mean
is 10.858, against 10.826 under missingness at random. Response
probabilities that differ by a factor of 1.14 within covariate cells
suffice for it to be the population mean. At \(\vartheta = 1\) the
interval with nominal coverage 0.95 for \(\mu\) itself (Imbens and
Manski 2004; Stoye 2009) is \([10.534, 11.067]\). The hot-deck
imputations of the Census Bureau for the CPS nonrespondents have mean
10.789 on our scale, close to our estimate of \(E(Y\mid R=0)\) under
missingness at random, 10.777.

Several features of the data qualify these numbers. The analyses are
unweighted, so the target is the mean in a population from which the
records would be a simple random sample. The intervals treat records as
independent; standard errors clustered by household are at most 5\%
(ACS) and 8\% (CPS) larger. About half of the CPS nonrespondents gave no
supplement interview at all; their covariates come from the basic
monthly interview. Reported earnings heap at round values, 0.3\% (ACS)
and 2.3\% (CPS) of the respondents are at the floor, and the public
files alter the highest earnings; in the ACS file 1.4\% of the
respondents share the largest value. If the earnings at this value were
twice as large, the endpoints at \(\vartheta=1\) would rise by 0.009 and
0.019, and the reduction by the cap would be 58\%.

The recorded outcome therefore violates A3. Theorem~\ref{thm-sharp}
holds for it, but Theorem~\ref{thm-inference} does not apply, and the
intervals are approximations. For the ACS the relevant result is
Proposition~\ref{prp-robust}, and its conditions are nearly met under
the estimates: at \(\vartheta=1\) the cap binds for 99.95\% of the
sample at the upper and 99.93\% at the lower endpoint. The proposition
requires this for almost every covariate value and for the true nuisance
functions too, which the data cannot confirm, and the bias from a small
remainder need not vanish as \(n\) grows. We therefore claim no
guaranteed coverage. In simulations with rounded and top-coded outcomes
the intervals covered with frequency 0.92 to 0.96
(§~\ref{sec-s-misspec}).

The widths, and with them the reduction by the cap, depend on the
outcome model even where coverage does not. On held-out respondents the
share of outcomes below an estimated conditional quantile deviates from
its level by at most 0.007 overall and 0.025 in subgroups. At the
quantiles that the ACS bounds use at \(\vartheta=1\), 4.1\% of the
respondents lie beyond the upper and 4.3\% beyond the lower threshold,
against 3.6\% in the model. Forests in place of the additive models
change no endpoint in the CPS by more than 0.008.

\section{Discussion}\label{sec-discussion}

When covariates are observed for respondents and nonrespondents, the
response rate is identified, and using it costs no further assumption.
Under a bounded ratio of response probabilities it gives the sharp set
in explicit form. For an outcome with a continuous, positive density at
the quantiles used, the change of form at the critical response rate
leaves estimators asymptotically normal and efficient. The gain is
largest for items that most units answer. This is typical of item
nonresponse; under unit nonresponse the covariates must come from the
sampling frame.

The parameter \(\vartheta\) has a direct reading: within covariate
cells, no unit is more than \(e^{\vartheta}\) times as likely to respond
as any other. The data do not determine it. We report the set as a
function of \(\vartheta\), with the breakdown value at which it first
contains a substantively important value and a confidence bound for it.
The gap between respondents and nonrespondents that a given
\(\vartheta\) allows, as computed in §~\ref{sec-application}, helps to
judge which values are plausible.

Theorem~\ref{thm-inference} requires a continuous, positive density at
the relevant quantiles, a response rate bounded away from zero and from
one, and estimates of the response rate and of the conditional outcome
law that converge faster than \(n^{-1/4}\). The remainder contains the
squares of both errors, so the score is not doubly robust. Quantile
forests on a fixed grid of levels do not meet the rate condition, and we
recommend smooth location-scale models. If the cap binds almost
everywhere, in truth and in the fit, and the estimated quantiles
converge to some limit, one-sided validity needs neither the density nor
these rates (Proposition~\ref{prp-robust}), but the estimated set can
then be wider than the sharp one. In the simulations the score with the
true nuisance functions covered slightly less often than the nominal
level, whether or not covariates lay at the switching point; with
estimated ones an outward bias compensated for this. For a binary
outcome, and for the distribution function at a fixed value, the regimes
meet at a kink. When covariates lie at the kink with positive
probability, the efficiency result does not apply; in our simulation the
intervals still covered, because the bias points outwards. The joint
bands cover a finite grid of values of \(\vartheta\); a version uniform
over an interval would need the estimated scores to vary regularly in
\(\vartheta\), which an estimated quantile function does not guarantee.
An efficient treatment of missing covariates, which the American
Community Survey calls for, is open.

\section*{Statements and
Declarations}\label{statements-and-declarations}
\addcontentsline{toc}{section}{Statements and Declarations}

\emph{Funding.} No funding was received for conducting this study.

\emph{Competing interests.} The author has no relevant financial or
non-financial interests to disclose.

\emph{Data availability.} The applications use two public-use files of
the U.S. Census Bureau: the 2023 one-year file of the American Community
Survey for Ohio (US Census Bureau 2024a) and the 2024 Annual Social and
Economic Supplement to the Current Population Survey (US Census Bureau
2024b). The results files are deposited at
\url{https://doi.org/10.5281/zenodo.24078853}.

\emph{Code availability.} The code is deposited at
\url{https://doi.org/10.5281/zenodo.24078853}. It includes numerical
checks of the main identities in the Appendix. The computations used R
versions 4.5.3 and 4.6.2.

\emph{Use of a large language model.}

During the preparation of this work the author used Claude Opus 5.5 and
5.6 (Anthropic) and ChatGPT (OpenAI) in order to assist with drafting,
revising and translating the manuscript, developing and checking
mathematical derivations and proofs, writing the simulation and analysis
code, and critically reviewing the manuscript. After using these tools,
the author reviewed and edited the content as necessary and takes full
responsibility for the content of the publication.

\section*{References}\label{references}
\addcontentsline{toc}{section}{References}

\protect\phantomsection\label{refs}

\sjsappendix

\section{Proofs for the identified set}\label{sec-proofs}

\subsection{Notation}\label{notation}

Throughout, \(x\) is fixed and suppressed, \(\kappa=e^{\vartheta}-1\),
and \(F^{-1}_{\mathrm{obs}}(u)=\inf\{y:F_{\mathrm{obs}}(y)\ge u\}\) is
the left-continuous quantile function of the observed law
\(P_{\mathrm{obs}}\) of \(Y\) given \(R=1\). As in the main text, \[
  \mathcal U(\tau)=\int_{1-\tau}^{1}F^{-1}_{\mathrm{obs}}(v)\,dv ,\qquad
  f(\tau)=\frac{\mu_{\mathrm{obs}}+\kappa\,\mathcal U(\tau)}{1+\kappa\tau} ,\qquad
  \bar\tau=\min\Bigl\{1,\ \frac{1-p}{p\kappa}\Bigr\},
\] \(\tau^{\circ}\) is the smallest maximizer of \(f\) over \([0,1]\)
and \(\tau^{*}=\min(\tau^{\circ},\bar\tau)\). The bounded-ratio
condition is Condition 1 of the main text: \(\pi_0(y)\le1\) for all
\(y\) and
\(\operatorname{ess\,sup}_y\pi_0(y)\le e^{\vartheta}\operatorname{ess\,inf}_y\pi_0(y)\).
Results of the main text are cited by their numbers there; results and
tables with the prefix A belong to this appendix.

The main notation is collected below.

{\def\LTcaptype{none} % do not increment counter
\begin{longtable}[]{@{}
  >{\raggedright\arraybackslash}p{(\linewidth - 4\tabcolsep) * \real{0.3333}}
  >{\raggedright\arraybackslash}p{(\linewidth - 4\tabcolsep) * \real{0.3333}}
  >{\raggedright\arraybackslash}p{(\linewidth - 4\tabcolsep) * \real{0.3333}}@{}}
\toprule\noalign{}
\begin{minipage}[b]{\linewidth}\raggedright
Symbol
\end{minipage} & \begin{minipage}[b]{\linewidth}\raggedright
Meaning
\end{minipage} & \begin{minipage}[b]{\linewidth}\raggedright
Defined in
\end{minipage} \\
\midrule\noalign{}
\endhead
\bottomrule\noalign{}
\endlastfoot
\(O=(X,R,RY)\) & observed data; covariates \(X\), response indicator
\(R\), outcome \(Y\) & § 2.1 \\
\(p(x)\) & response rate \(\operatorname{pr}(R=1\mid X=x)\) & § 2.1 \\
\(P_{\mathrm{obs},x}\), \(\mu_{\mathrm{obs}}\),
\(F^{-1}_{\mathrm{obs}}\), \(E_{\mathrm{obs}}\) & law of \(Y\) given
\(R=1\), \(X=x\); its mean, quantile function, expectation & § 2.1 \\
\(\pi_0(y,x)\) & response probability
\(\operatorname{pr}(R=1\mid Y=y,X=x)\) & § 2.1 \\
\(\vartheta\), \(\kappa\) & sensitivity parameter;
\(\kappa=e^{\vartheta}-1\) & Condition 1, § 2.1 \\
\(\mathcal U(\tau)\), \(\mathrm{ES}^{+}(\tau)\) & integral of the upper
\(\tau\)-tail of \(F^{-1}_{\mathrm{obs}}\); upper tail mean & § 2.1 \\
\(f(\tau)\), \(h(\tau)\) & objective;
\(h=F^{-1}_{\mathrm{obs}}(1-\tau)-f(\tau)\) & § 2.1, § 2.2 \\
\(\bar\tau\), \(\tau^{\circ}\), \(\tau^{*}\) & cap on \(\tau\); smallest
maximizer of \(f\) on \([0,1]\); \(\min(\tau^{\circ},\bar\tau)\) & §
2.1, § 2.2 \\
\(p_c\) & critical response rate, above which the cap binds & § 2.2 \\
\(\mu^{\pm}(x)\), \(\psi^{\pm}\) & conditional bounds;
\(\psi^{\pm}=E\{\mu^{\pm}(X)\}\) & Theorem 1, § 2.4 \\
\(W\), \(W_{\mathrm{out}}\) & width \(\mu^{+}-\mu^{-}\) of the sharp
set; width of the outer set & § 3 \\
\(\varrho_{t}(x)\) & \(\operatorname{pr}(Y\le t\mid R=1,X=x)\) &
Appendix \\
\(\eta\), \(\hat\eta\) & nuisances \((p,P_{\mathrm{obs}})\) and their
estimates & § 4.1 \\
\(m\), \(q\), \(D\), \(\zeta\) & \(\mu^{+}(x)\); threshold
\(F^{-1}_{\mathrm{obs}}(1-\tau^{*})\); \(1+\kappa\tau^{*}\);
\(\{h(\bar\tau)\}_{+}\) & § 4.1 \\
\(\varphi\), \(\sigma^{2}\) & orthogonal score; its variance & § 4.1,
Theorem 2 \\
\(e_p\), \(e_Q\), \(e_W\) & estimation errors of \(p\), of quantiles on
\(I\), of \(F^{-1}_{\mathrm{obs}}\) in \(L_1\) & § 4.2 \\
\(\epsilon,\delta,\nu_{-},\bar\nu,M,c_1\); \(\tau_0\), \(I\) & constants
of A1--A4; derived lower bound and level interval & § 4.2 \\
\end{longtable}
}

\subsection{Theorem 1}\label{theorem-1}

\textbf{Theorem 1} (restated). \emph{Suppose
\(E_{\mathrm{obs}}(|Y|)<\infty\) and \(0<p<1\). Under Condition 1 the
identified set for \(\mu=E(Y)\) is the closed interval \([\mu^-,\mu^+]\)
with} \begin{equation}\protect\phantomsection\label{eq-s-sharpmean}{
  \mu^{+}=\max_{0\le\tau\le\bar\tau} f(\tau)
         =\max_{0\le\tau\le\bar\tau}
          \frac{\mu_{\mathrm{obs}}+(e^{\vartheta}-1)\,\mathcal U(\tau)}
               {1+(e^{\vartheta}-1)\tau} ,
}\end{equation} \emph{and \(\mu^-\) the same expression applied to
\(-Y\), negated; both endpoints are attained. At any maximizer
\(\tau^{*}\) the extremal response probability equals \(1/\mathcal A\)
below the quantile \(F^{-1}_{\mathrm{obs}}(1-\tau^{*})\) and
\(e^{-\vartheta}/\mathcal A\) above it, with
\(\mathcal A=1/[p\{1+(e^{\vartheta}-1)\tau^{*}\}]\), and takes an
intermediate value at that quantile when the observed law has an atom
there. The maximizer need not be unique.}

\begin{proof}
\emph{Reduction to weights.} Write \(\omega=1/\pi_0\) for the inverse of
the \emph{true} response probability. Condition 1 forces
\(\operatorname{ess\,inf}\pi_0>0\): were it zero then
\(\operatorname{ess\,sup}\pi_0\) would be zero as well and \(p\) would
vanish, which the setting excludes. So \(\pi_0\) is bounded away from
zero and above by one, the full-data law \(P\) and the observed law
\(P_{\mathrm{obs}}\) are mutually absolutely continuous, and the
essential bounds in Condition 1 may be taken under either, a point the
rest of the proof uses without further comment. Bayes' rule gives
\(P(dy)=p\,\omega(y)P_{\mathrm{obs}}(dy)\), so a full-data law is
compatible with the observed one if and only if
\(E_{\mathrm{obs}}(\omega)=1/p\): necessity by integrating, and
sufficiency because any \(\omega\ge1\) satisfying it defines a
probability measure through that identity whose implied response
probability is \(1/\omega\) and whose implied response rate is \(p\).
Then \(\mu=p\,E_{\mathrm{obs}}(\omega Y)\), finite because
\(E_{\mathrm{obs}}(|Y|)<\infty\) and \(\omega\le e^{\vartheta}/p\). In
terms of \(\omega\) the condition reads \(\omega\ge1\) and
\(\operatorname{ess\,sup}\omega\le e^{\vartheta}\operatorname{ess\,inf}\omega\),
so the admissible set is \[
  \mathcal W=\bigcup_{\mathcal A\ge1}
  \{\omega:\mathcal A\le\omega\le\mathcal Ae^{\vartheta},\ E_{\mathrm{obs}}(\omega)=1/p\} ,
\] because any \(\omega\) in a member satisfies both requirements, and
every admissible \(\omega\) lies in the member with
\(\mathcal A=\operatorname{ess\,inf}\omega\).

\emph{Fixed floor.} Write \(\omega=\mathcal A\{1+(e^{\vartheta}-1)u\}\)
with \(0\le u\le1\). The normalization reads
\(\mathcal A\{1+(e^{\vartheta}-1)E_{\mathrm{obs}}u\}=1/p\), so
\(\tau:=E_{\mathrm{obs}}u\) fixes
\(\mathcal A=1/[p\{1+(e^{\vartheta}-1)\tau\}]\), and \(\mathcal A\ge1\)
is \(\tau\le(1-p)/\{p(e^{\vartheta}-1)\}\); with \(\tau\le1\) this is
\(\tau\in[0,\bar\tau]\). For given \(\tau\),
\(\mu=\{\mu_{\mathrm{obs}}+(e^{\vartheta}-1)E_{\mathrm{obs}}(uY)\}/\{1+(e^{\vartheta}-1)\tau\}\).

\emph{Inner problem.} Over \(0\le u\le1\) with
\(E_{\mathrm{obs}}u=\tau\), the quantity \(E_{\mathrm{obs}}(uY)\) is
maximized by setting \(u=1\) above the quantile
\(F^{-1}_{\mathrm{obs}}(1-\tau)\) and \(u=0\) below it, with a value in
\([0,1]\) at the quantile itself chosen so that the constraint holds, by
the Neyman--Pearson lemma or the rearrangement inequality, and the
maximum is \(\mathcal U(\tau)\). Since \(u\) is a function of \(y\), an
intermediate value on an atom is a legitimate response probability.

\emph{Outer problem.} Write \(f\) for the objective of
(\ref{eq-s-sharpmean}). Because \(E_{\mathrm{obs}}(|Y|)<\infty\),
\(\mathcal U\) is finite and continuous on \([0,1]\), so \(f\) is
continuous on the compact interval \([0,\bar\tau]\) and attains its
maximum. It is also quasi-concave, which is not needed here but is used
in Corollary A1: \(\mathcal U\) is concave because
\(\mathcal U'(\tau)=F^{-1}_{\mathrm{obs}}(1-\tau)\) is non-increasing,
and for every \(c\) the set
\(\{\tau:\mu_{\mathrm{obs}}+(e^{\vartheta}-1)\mathcal U(\tau)-c[1+(e^{\vartheta}-1)\tau]\ge0\}\)
is the superlevel set of a concave function, hence an interval, so the
maximizers form an interval and need not be a single point. The lower
endpoint follows by applying the argument to \(-Y\), which is legitimate
because the identified set is affine equivariant: neither the bound on
\(\omega\) nor the normalization involves \(Y\), so replacing \(Y\) by
\(a+bY\) replaces the set by \(a+b\) times it.

\emph{Every value in between.} \(\mathcal W\) is convex. For
\(\omega_1,\omega_2\in\mathcal W\) and \(\alpha\in[0,1]\), subadditivity
of the essential supremum, then the ratio bound applied to each
\(\omega_i\), then superadditivity of the essential infimum give \[
\begin{aligned}
  \operatorname{ess\,sup}\{\alpha\omega_1+(1-\alpha)\omega_2\}
  &\le \alpha\operatorname{ess\,sup}\omega_1+(1-\alpha)\operatorname{ess\,sup}\omega_2\\
  &\le e^{\vartheta}\{\alpha\operatorname{ess\,inf}\omega_1+(1-\alpha)\operatorname{ess\,inf}\omega_2\}
  \le e^{\vartheta}\operatorname{ess\,inf}\{\alpha\omega_1+(1-\alpha)\omega_2\} ,
\end{aligned}
\] while \(\omega\ge1\) and the normalization are preserved. The map
\(\omega\mapsto p\,E_{\mathrm{obs}}(\omega Y)\) is linear, so the image
of \(\mathcal W\) is an interval, and with both endpoints attained it is
the closed interval claimed.
\end{proof}

\subsection{Regimes and special cases}\label{regimes-and-special-cases}

\textbf{Corollary A1} (regimes and special cases). \emph{Under the
conditions of Theorem 1:}

\emph{(i) Binary outcome. With
\(\eta_{\mathrm{obs}}=P_{\mathrm{obs}}(Y=1)\in(0,1)\) and
\(\ell=\operatorname{logit}\eta_{\mathrm{obs}}\),}
\begin{equation}\protect\phantomsection\label{eq-s-sharpbinary}{
  [\mu^-,\mu^+]=\big[\max\{\operatorname{expit}(\ell-\vartheta),\,p\eta_{\mathrm{obs}}\},\
                      \min\{\operatorname{expit}(\ell+\vartheta),\,p\eta_{\mathrm{obs}}+1-p\}\big] .
}\end{equation}

\emph{(ii) Limits. As \(\vartheta\to0\) the set shrinks to
\(\{\mu_{\mathrm{obs}}\}\). As \(\vartheta\to\infty\) it grows to}
\begin{equation}\protect\phantomsection\label{eq-s-manskilimit}{
  [\,p\mu_{\mathrm{obs}}+(1-p)\operatorname{ess\,inf}Y,\
     p\mu_{\mathrm{obs}}+(1-p)\operatorname{ess\,sup}Y\,] ,
}\end{equation} \emph{the essential bounds being those of the observed
law, and for every finite \(\vartheta\) the set is bounded whatever the
tails of \(Y\).}

\emph{(iii) When the cap binds. The constraint \(\pi_0\le1\) lowers the
upper endpoint exactly when \(\bar\tau<\tau^{\circ}\). Dropping the
constraint replaces \(\bar\tau\) by \(1\) and gives a set that does not
depend on \(p\) at all.}

\emph{(iv) Interior optimum. Suppose \(\vartheta>0\), and let
\(\tau^{*}\) be a maximizer with \(0<\tau^{*}<\bar\tau\) at which
\(F^{-1}_{\mathrm{obs}}\) is continuous. Then
\(F^{-1}_{\mathrm{obs}}(1-\tau^{*})=\mu^{+}\).}

\begin{proof}
\emph{(i)} The observed law has two atoms, so
\(\mathcal U(\tau)=\min(\tau,\eta_{\mathrm{obs}})\) and, with
\(\kappa=e^{\vartheta}-1\), the objective is
\(f(\tau)=(\eta_{\mathrm{obs}}+\kappa\tau)/(1+\kappa\tau)\) on
\([0,\eta_{\mathrm{obs}}]\) and
\(\eta_{\mathrm{obs}}e^{\vartheta}/(1+\kappa\tau)\) on
\([\eta_{\mathrm{obs}},1]\), a ratio of affine functions on each piece,
not an affine function, so the two kinks do not by themselves locate the
maximum. On the first piece
\(f'=\kappa(1-\eta_{\mathrm{obs}})/(1+\kappa\tau)^{2}>0\) and on the
second \(f\) is strictly decreasing, so
\(\tau^{\circ}=\eta_{\mathrm{obs}}\) is the unique unconstrained
maximizer and \(\mu^{+}=f(\min\{\bar\tau,\eta_{\mathrm{obs}}\})\). If
\(\bar\tau\ge\eta_{\mathrm{obs}}\) then
\(\mu^{+}=f(\eta_{\mathrm{obs}})=\eta_{\mathrm{obs}}e^{\vartheta}/(1+\kappa\eta_{\mathrm{obs}})=\operatorname{expit}(\ell+\vartheta)\).
If instead \(\bar\tau<\eta_{\mathrm{obs}}\le1\) then the minimum
defining \(\bar\tau\) is not \(1\), so \(\kappa\bar\tau=(1-p)/p\) and
\(\mu^{+}=f(\bar\tau)=p\eta_{\mathrm{obs}}+1-p\). The two cases are
separated as claimed: with \(D=1+\kappa\eta_{\mathrm{obs}}\), \[
  \bar\tau\ge\eta_{\mathrm{obs}}
  \iff p\le1/D
  \iff \operatorname{expit}(\ell+\vartheta)\le p\eta_{\mathrm{obs}}+1-p ,
\] the second equivalence because the right-hand side decreases in \(p\)
while the left is free of it and the two agree at \(p=1/D\). So in
either case \(\mu^{+}\) is the smaller of the two candidates, which is
the minimum in (\ref{eq-s-sharpbinary}). The lower endpoint follows by
the affine equivariance established in the proof of Theorem 1.

\emph{(ii)} As \(\vartheta\to0\), \(\kappa\to0\) and
\(f\to\mu_{\mathrm{obs}}\) uniformly on \([0,1]\) because \(\mathcal U\)
is bounded. For the other limit write \[
  f(\tau)=\frac{1}{1+\kappa\tau}\,\mu_{\mathrm{obs}}
         +\frac{\kappa\tau}{1+\kappa\tau}\cdot\frac{\mathcal U(\tau)}{\tau} ,
\] a convex combination of \(\mu_{\mathrm{obs}}\) and a tail average of
\(Y\) under \(P_{\mathrm{obs}}\), which is at most
\(\operatorname{ess\,sup}Y\). The weight \(\kappa\tau/(1+\kappa\tau)\)
increases in \(\tau\) and equals \(1-p\) at \(\tau=\bar\tau\) when
\(\bar\tau<1\), and is at most \(1-p\) when \(\bar\tau=1\); since the
combination increases in the weight whenever
\(\operatorname{ess\,sup}Y>\mu_{\mathrm{obs}}\), this bounds \(f\) above
by the right endpoint of (\ref{eq-s-manskilimit}) for \emph{every}
\(\vartheta\), not only in the limit. The bound is approached because
\(\bar\tau\to0\) and
\(\mathcal U(\tau)/\tau\to\operatorname{ess\,sup}Y\) as \(\tau\to0\).
Boundedness at finite \(\vartheta\) is \(\omega\le e^{\vartheta}/p\)
together with \(E_{\mathrm{obs}}(|Y|)<\infty\).

\emph{(iii)} By the quasi-concavity established in the proof of Theorem
1 the maximizers over \([0,1]\) form an interval, so the constrained
maximum equals the unconstrained one exactly when \(\bar\tau\) reaches
the smallest of them. The maximizer need not be unique: a plateau is
possible, and then a maximizer beyond \(\bar\tau\) costs nothing.

\emph{(iv)} Write \(N(\tau)=\mu_{\mathrm{obs}}+\kappa\mathcal U(\tau)\)
and \(D(\tau)=1+\kappa\tau\), so
\(f'=\kappa\{\mathcal U'(\tau)D(\tau)-N(\tau)\}/D(\tau)^{2}\). At an
interior maximizer \(f'=0\), and for \(\vartheta>0\) the factor
\(\kappa\) is nonzero, so
\(\mathcal U'(\tau^{*})=N(\tau^{*})/D(\tau^{*})=f(\tau^{*})=\mu^{+}\),
which is the claim since \(\mathcal U'=F^{-1}_{\mathrm{obs}}(1-\cdot)\).
At \(\vartheta=0\) the factor vanishes and the conclusion fails: \(f\)
is then constant and every \(\tau\) is a maximizer.
\end{proof}

\subsection{The shape of the
objective}\label{the-shape-of-the-objective}

The following lemma collects what the remaining proofs use about \(f\).
Parts (i)--(iii) hold for every observed law with a finite mean,
including discrete ones; this matters because estimated laws are often
discrete. Write \(h(\tau)=F^{-1}_{\mathrm{obs}}(1-\tau)-f(\tau)\).

\begin{lemma}[Shape of
\(f\)]\protect\hypertarget{lem-structure}{}\label{lem-structure}

Suppose \(\vartheta>0\), \(E_{\mathrm{obs}}(|Y|)<\infty\) and
\(P_{\mathrm{obs}}\) is not a point mass.

\begin{enumerate}
\def\labelenumi{(\roman{enumi})}
\item
  For \(0\le\tau<1\), \(f\) has the right derivative
  \(f'(\tau+)=\kappa h(\tau)/(1+\kappa\tau)\); where
  \(F^{-1}_{\mathrm{obs}}\) is continuous at \(1-\tau\) this is the
  derivative.
\item
  \(f\) is quasi-concave, \(0<\tau^{\circ}<1\), and \(h(\tau)\ge0\) for
  \(\tau<\tau^{\circ}\), \(h(\tau)\le0\) for \(\tau\ge\tau^{\circ}\). If
  \(F^{-1}_{\mathrm{obs}}\) is continuous at \(1-\tau^{\circ}\), then
  \(h(\tau^{\circ})=0\), that is
  \(F^{-1}_{\mathrm{obs}}(1-\tau^{\circ})=f(\tau^{\circ})\).
\item
  \(1\{\bar\tau<\tau^{\circ}\}\,h(\bar\tau)=\{h(\bar\tau)\}_{+}=:\zeta\),
  and \(\zeta=q-\mu^{+}>0\) in the cap regime \(\bar\tau<\tau^{\circ}\),
  where \(q=F^{-1}_{\mathrm{obs}}(1-\tau^{*})\).
\item
  For every \(c\in\mathbb R\) and \(0\le\tau\le1\),
  \begin{equation}\protect\phantomsection\label{eq-s-Amin}{
    \mu_{\mathrm{obs}}+\kappa\{E_{\mathrm{obs}}(Y-c)_{+}+c\tau\}\ \ge\ \mu_{\mathrm{obs}}+\kappa\,\mathcal U(\tau)=(1+\kappa\tau)f(\tau),
  }\end{equation} with equality at \(c=F^{-1}_{\mathrm{obs}}(1-\tau)\)
  when \(0<\tau<1\); for \(\tau\in\{0,1\}\) the infimum over \(c\)
  equals the right-hand side.
\end{enumerate}

\end{lemma}

\begin{proof}
\emph{(i)} \(f\) is a quotient with denominator \(1+\kappa\tau\). The
right derivative of \(\mathcal U\) at \(\tau\) is
\(\lim_{\varepsilon\downarrow0}\varepsilon^{-1}\int_{1-\tau-\varepsilon}^{1-\tau}F^{-1}_{\mathrm{obs}}
=F^{-1}_{\mathrm{obs}}\{(1-\tau)-\}=F^{-1}_{\mathrm{obs}}(1-\tau)\) by
left continuity. The quotient rule gives
\(f'(\tau+)=\kappa\{F^{-1}_{\mathrm{obs}}(1-\tau)(1+\kappa\tau)-\mu_{\mathrm{obs}}-\kappa\mathcal U(\tau)\}/(1+\kappa\tau)^{2}=\kappa h(\tau)/(1+\kappa\tau)\).

\emph{(ii)} Quasi-concavity is shown in the proof of Theorem 1:
\(\mathcal U\) is concave, and since \(1+\kappa\tau>0\), each superlevel
set
\(\{\tau:f(\tau)\ge t\}=\{\tau:\mu_{\mathrm{obs}}+\kappa\mathcal U(\tau)-t(1+\kappa\tau)\ge0\}\)
is the superlevel set of a concave function, hence an interval. The
argument uses no density and no continuity of \(F^{-1}_{\mathrm{obs}}\).
A quasi-concave function is non-decreasing up to its smallest maximizer
\(\tau^{\circ}\) and non-increasing after it. Hence \(f'(\tau+)\ge0\)
for \(\tau<\tau^{\circ}\) and \(f'(\tau+)\le0\) for
\(\tau\ge\tau^{\circ}\), and by (i) and \(\kappa>0\) the sign of \(h\)
is as claimed. The function \(h\) itself need not be monotone: with
atoms it can increase on the decreasing part of \(f\), where
\(F^{-1}_{\mathrm{obs}}\) is flat. At the boundary,
\(h(0)=\operatorname{ess\,sup}Y-\mu_{\mathrm{obs}}>0\), so
\(\tau^{\circ}>0\); the left derivative of \(f\) at one is
\(\kappa\{F^{-1}_{\mathrm{obs}}(0+)-\mu_{\mathrm{obs}}\}/(1+\kappa)
=\kappa(\operatorname{ess\,inf}Y-\mu_{\mathrm{obs}})/(1+\kappa)<0\), so
\(f\) is larger just left of one than at one and \(\tau^{\circ}<1\).
Both inequalities use that \(P_{\mathrm{obs}}\) is not a point mass. If
\(F^{-1}_{\mathrm{obs}}\) is continuous at \(1-\tau^{\circ}\), \(h\) is
continuous there, and the two sign conditions give
\(h(\tau^{\circ})=0\).

\emph{(iii)} If \(\bar\tau<\tau^{\circ}\), then \(h(\bar\tau)\ge0\) by
(ii), so both sides equal \(h(\bar\tau)\); moreover
\(\tau^{*}=\bar\tau\), so \(h(\bar\tau)=q-f(\tau^{*})=q-\mu^{+}\). If
\(\bar\tau\ge\tau^{\circ}\), then \(h(\bar\tau)\le0\) and both sides
vanish. For the strict inequality suppose \(h(\bar\tau)=0\) with
\(\bar\tau<\tau^{\circ}\). For \(\bar\tau\le t<\tau^{\circ}\) then
\(F^{-1}_{\mathrm{obs}}(1-t)\le F^{-1}_{\mathrm{obs}}(1-\bar\tau)=f(\bar\tau)\le f(t)\),
so \(h(t)\le0\), and \(h(t)=0\) by (ii). So \(f\) is constant on
\([\bar\tau,\tau^{\circ}]\), which contradicts that \(\tau^{\circ}\) is
the smallest maximizer.

\emph{(iv)} Write
\(\Pi(c)=E_{\mathrm{obs}}(Y-c)_{+}=\int_0^1\{F^{-1}_{\mathrm{obs}}(v)-c\}_{+}dv\).
The function \(c\mapsto\Pi(c)+c\tau\) is convex with right derivative
\(\tau-P_{\mathrm{obs}}(Y>c)\) and left derivative
\(\tau-P_{\mathrm{obs}}(Y\ge c)\), so it is minimized at every \(c\)
with \(P_{\mathrm{obs}}(Y>c)\le\tau\le P_{\mathrm{obs}}(Y\ge c)\), in
particular at \(c=q_\tau:=F^{-1}_{\mathrm{obs}}(1-\tau)\). There
\(F^{-1}_{\mathrm{obs}}(v)\le q_\tau\) for \(v\le1-\tau\), so
\(\Pi(q_\tau)+q_\tau\tau=\int_{1-\tau}^{1}\{F^{-1}_{\mathrm{obs}}(v)-q_\tau\}\,dv+q_\tau\tau=\mathcal U(\tau)\),
which is finite for \(0<\tau<1\). For \(\tau=0\), \(\Pi(c)\to0\) as
\(c\to\infty\), and for \(\tau=1\),
\(\Pi(c)+c=E_{\mathrm{obs}}\max(Y,c)\to\mu_{\mathrm{obs}}=\mathcal U(1)\)
as \(c\to-\infty\), both by dominated convergence.
\end{proof}

\subsection{Aggregation}\label{sec-s-aggregation}

This section proves the claim of §~\ref{sec-aggregation}. Suppose
\(0<p(x)<1\) for almost every \(x\) and
\(E\{E(|Y|\mid R=1,X)\}<\infty\). Then \(\psi^{\pm}=E\{\mu^{\pm}(X)\}\)
are finite, since \(f\) is a weighted mean of \(\mu_{\mathrm{obs}}\) and
\(\mathcal U(\tau)/\tau\) with weights \(1/(1+\kappa\tau)\) and
\(\kappa\tau/(1+\kappa\tau)\), and
\(|\mathcal U(\tau)|\le E_{\mathrm{obs}}|Y|\), so
\(|\mu^{\pm}(x)|\le e^{\vartheta}E(|Y|\mid R=1,X=x)\). The identified
set for \(\mu\) is \([\psi^{-},\psi^{+}]\).

\emph{Outer inclusion.} For every compatible law,
\(E(Y\mid X=x)\in[\mu^{-}(x),\mu^{+}(x)]\) for almost every \(x\) by
Theorem 1, so \(\mu=E\{E(Y\mid X)\}\in[\psi^{-},\psi^{+}]\).

\emph{Attainment.} Fix a regular version of the conditional law of \(Y\)
given \(R=1\) and \(X=x\). Then \((x,\tau)\mapsto f_{x}(\tau)\) is
measurable in \(x\) and continuous in \(\tau\), so
\(M(x)=\max_{\tau}f_{x}(\tau)\) is the supremum over rational \(\tau\)
and measurable, and so is \(\tau^{\circ}(x)\), because
\(\tau^{\circ}(x)\le t\) exactly when
\(\max_{\tau\le t}f_{x}(\tau)\ge M(x)\), again a supremum over countably
many \(\tau\). Hence
\(\tau^{*}(x)=\min\{\tau^{\circ}(x),\bar\tau(x)\}\), the threshold
\(F^{-1}_{\mathrm{obs},x}\{1-\tau^{*}(x)\}\) and the extremal response
probability of Theorem 1 are measurable in \((y,x)\). Condition 1 and
the cap restrict \(\pi_{0}(\cdot,x)\) at each \(x\) separately, and
compatibility requires only \(E\{\pi_{0}(Y,x)\mid X=x\}=p(x)\) at each
\(x\), so this choice defines a compatible law with
\(E(Y\mid X=x)=\mu^{+}(x)\) for almost every \(x\), and
\(\mu=\psi^{+}\); likewise for \(\psi^{-}\). The compatible laws at each
\(x\) form a convex set, so mixing the two extremal laws with a common
weight gives every value in between, and the set is the closed interval.

\subsection{Proposition 1}\label{proposition-1}

\textbf{Proposition 1} (restated and extended). \emph{If
\(\bar\tau<\tau^{\circ}\), then
\(\mu^{+}=p\mu_{\mathrm{obs}}+(1-p)\mathrm{ES}^{+}(\bar\tau)\) with
\(\mathrm{ES}^{+}(\tau)=\mathcal U(\tau)/\tau\), equivalently
\(E(Y\mid R=0)\le\mathrm{ES}^{+}(\bar\tau)\) describes the upper end of
the identified set. For \(\vartheta>0\) and a non-degenerate observed
law, the cap binds exactly when \(p>p_c=1/(1+\kappa\tau^{\circ})\).
Averaging over \(X\),
\(\psi^{+}=E[p(X)\mu_{\mathrm{obs}}(X)+\{1-p(X)\}\mathrm{ES}^{+}\{\bar\tau(X)\}]\)
when the cap binds for almost every \(x\).}

\begin{proof}
Since \(\tau^{\circ}<1\) by Lemma~\ref{lem-structure}(ii),
\(\bar\tau<\tau^{\circ}\) forces \(\bar\tau=(1-p)/(p\kappa)<1\). Then
\(1+\kappa\bar\tau=1/p\), Theorem 1 and the monotonicity of \(f\) on
\([0,\tau^{\circ}]\) in Lemma~\ref{lem-structure}(ii) give
\(\mu^{+}=f(\bar\tau)\), and
\(f(\bar\tau)=p\{\mu_{\mathrm{obs}}+\kappa\mathcal U(\bar\tau)\}=p\mu_{\mathrm{obs}}+p\kappa\bar\tau\,\mathrm{ES}^{+}(\bar\tau)=p\mu_{\mathrm{obs}}+(1-p)\mathrm{ES}^{+}(\bar\tau)\).
Because \(\mu=p\mu_{\mathrm{obs}}+(1-p)E(Y\mid R=0)\) and \(p<1\), the
inequality \(\mu\le\mu^{+}\) is
\(E(Y\mid R=0)\le\mathrm{ES}^{+}(\bar\tau)\). For the threshold: as
\(\tau^{\circ}<1\), \(\bar\tau<\tau^{\circ}\) is equivalent to
\((1-p)/(p\kappa)<\tau^{\circ}\), that is to
\(p>1/(1+\kappa\tau^{\circ})\). Here
\(\tau^{\circ}=P_{\mathrm{obs}}(Y>m)\) with \(m=f(\tau^{\circ})\): since
\(f(\tau)\ge m\) exactly when
\(\kappa\int_{1-\tau}^{1}\{F^{-1}_{\mathrm{obs}}(v)-m\}\,dv\ge m-\mu_{\mathrm{obs}}\),
the maximizers of \(f\) are those of this integral, which is largest
exactly for
\(P_{\mathrm{obs}}(Y>m)\le\tau\le P_{\mathrm{obs}}(Y\ge m)\). The
aggregated form is the expectation of the conditional one; the endpoints
aggregate by §~\ref{sec-s-aggregation}. The lower endpoint is the same
statement for \(-Y\), with \(\mathrm{ES}^{-}\) the mean of the lower
tail.
\end{proof}

\subsection{Proposition 2}\label{proposition-2}

\textbf{Proposition 2} (restated). \emph{Let \(\vartheta>0\),
\(E_{\mathrm{obs}}(|Y|)<\infty\), \(P_{\mathrm{obs}}\) non-degenerate,
and let \(\mathrm{ES}^{-}(\tau)\) be the mean of the lower \(\tau\)-tail
of the observed law. If the cap binds for both \(Y\) and \(-Y\), then
\(W=\mu^{+}-\mu^{-}=(1-p)\{\mathrm{ES}^{+}(\bar\tau)-\mathrm{ES}^{-}(\bar\tau)\}\),
and both caps bind for all \(p\) close enough to one. As \(p\to1\),
\(W\to0\); the rate is \((1-p)(b-a)\{1+o(1)\}\) for an observed law with
support \([a,b]\),
\((1-p)\,2\sigma\{2\log(1/\bar\tau)\}^{1/2}\{1+o(1)\}\) for Gaussian
tails with scale \(\sigma\), and \((1-p)^{1-1/\alpha}\) up to constants
if the upper tail is exactly Pareto with index \(\alpha>1\) and the
outcome is bounded below.}

\begin{proof}
\emph{Width.} \(\bar\tau\) depends only on \(p\) and \(\vartheta\), so
it is the same for \(Y\) and \(-Y\). Proposition 1 for \(Y\) gives
\(\mu^{+}=p\mu_{\mathrm{obs}}+(1-p)\mathrm{ES}^{+}(\bar\tau)\), and for
\(-Y\), negated,
\(\mu^{-}=p\mu_{\mathrm{obs}}+(1-p)\mathrm{ES}^{-}(\bar\tau)\), since
the upper tail mean of \(-Y\) is minus the lower tail mean of \(Y\).
Subtracting gives \(W\).

\emph{Both caps bind.} Let \(\tau^{\circ}_{+}\) and \(\tau^{\circ}_{-}\)
be the smallest maximizers for \(Y\) and \(-Y\). Both are positive by
Lemma~\ref{lem-structure}(ii) and do not depend on \(p\), while
\(\bar\tau=(1-p)/(p\kappa)\to0\) as \(p\to1\); so
\(\bar\tau<\min(\tau^{\circ}_{+},\tau^{\circ}_{-})\) for \(p\) close to
one.

\emph{Limit.} Write
\(\mathcal U^{-}(\tau)=-\int_0^{\tau}F^{-1}_{\mathrm{obs}}\), so that
\((1-p)\mathrm{ES}^{+}(\bar\tau)=p\kappa\,\mathcal U(\bar\tau)\) and
\((1-p)\mathrm{ES}^{-}(\bar\tau)=-p\kappa\,\mathcal U^{-}(\bar\tau)\),
and \(W=p\kappa\{\mathcal U(\bar\tau)+\mathcal U^{-}(\bar\tau)\}\).
Since \(\int_0^1|F^{-1}_{\mathrm{obs}}|=E_{\mathrm{obs}}(|Y|)<\infty\),
the integrals of \(|F^{-1}_{\mathrm{obs}}|\) over \([1-\bar\tau,1]\) and
\([0,\bar\tau]\) tend to zero as \(\bar\tau\to0\), by dominated
convergence with dominating function \(|F^{-1}_{\mathrm{obs}}|\). Hence
\(W\to0\).

\emph{Rates.} With \(\bar\tau(1-p)^{-1}\to1/\kappa\), the rates follow
from the behaviour of the tail means as \(\tau\to0\). For support
\([a,b]\), \(\mathrm{ES}^{+}(\tau)\to b\) and
\(\mathrm{ES}^{-}(\tau)\to a\). For a Gaussian tail with scale
\(\sigma\), Mills' ratio gives
\(\mathrm{ES}^{+}(\tau)=\sigma\{2\log(1/\tau)\}^{1/2}\{1+o(1)\}\), and
likewise \(-\mathrm{ES}^{-}(\tau)\). For an exact Pareto upper tail with
index \(\alpha>1\) and scale \(y_m\),
\(\mathrm{ES}^{+}(\tau)=\{\alpha/(\alpha-1)\}\,y_m\,\tau^{-1/\alpha}\),
so \((1-p)\mathrm{ES}^{+}(\bar\tau)\asymp(1-p)^{1-1/\alpha}\), while the
lower tail mean stays bounded because the outcome is bounded below.
These are the leading terms.
\end{proof}

\subsection{Proposition 3}\label{proposition-3}

\textbf{Proposition 3} (restated). \emph{Let \(\vartheta>0\) and
\(P_{\mathrm{obs}}\) be non-degenerate, and suppose \(Y\) is known a
priori to lie in \([a,b]\), so that the assumption-free bounds have
width \((1-p)(b-a)\). The outer set, obtained by dropping \(\pi_0\le1\),
has width \(W_{\mathrm{out}}(\vartheta)>0\) free of \(p\). It is wider
than the assumption-free bounds exactly when
\(p>p_0(\vartheta)=1-W_{\mathrm{out}}(\vartheta)/(b-a)\), and
\(0\le p_0(\vartheta)<1\). The sharp set is never wider than the
assumption-free bounds.}

\begin{proof}
\emph{Free of \(p\).} By Corollary A1(iii), the outer set has upper
endpoint \(\max_{0\le\tau\le1}f(\tau)\), which involves only
\(\mu_{\mathrm{obs}}\), \(F^{-1}_{\mathrm{obs}}\) and \(\vartheta\), and
likewise for the lower endpoint. This is the population form of the
observation of Aronow and Lee (2013, p. 236) that their bounds depend on
the selection probabilities only through their ratio.

\emph{Positive width.} By Lemma~\ref{lem-structure}(ii), \(h(0)>0\), so
\(f\) increases strictly at zero and
\(\max_{[0,1]}f>f(0)=\mu_{\mathrm{obs}}\); the same for \(-Y\) gives a
lower endpoint below \(\mu_{\mathrm{obs}}\). Hence
\(W_{\mathrm{out}}>0\).

\emph{Threshold.} The comparison \(W_{\mathrm{out}}>(1-p)(b-a)\) is
\(p>1-W_{\mathrm{out}}/(b-a)\) because \(W_{\mathrm{out}}\) does not
depend on \(p\). As in the proof of Corollary A1(ii), each \(f(\tau)\)
is a convex combination of \(\mu_{\mathrm{obs}}\) and a tail mean of the
observed law, with weight
\(\kappa\tau/(1+\kappa\tau)\le\kappa/(1+\kappa)<1\) on the tail mean, so
the outer endpoints lie in \([y_{\min},y_{\max}]\subseteq[a,b]\), the
convex hull of the support of the observed law. Thus
\(W_{\mathrm{out}}\le b-a\) and \(p_0\ge0\); \(W_{\mathrm{out}}>0\)
gives \(p_0<1\).

\emph{Sharp set.} The identified set under Condition 1 is contained in
the identified set without any assumption, which is
\([p\mu_{\mathrm{obs}}+(1-p)a,\,p\mu_{\mathrm{obs}}+(1-p)b]\); the proof
of Corollary A1(ii) gives the bound for \(f\) directly.
\end{proof}

The proposition compares widths; it says nothing about containment. The
outer set always lies in \([y_{\min},y_{\max}]\), but it need not lie in
the assumption-free interval, whose position depends on \(p\). The
threshold \(p_0\) depends on the a priori range \([a,b]\), which is a
choice, not an observation.

\subsection{Proposition 4}\label{proposition-4}

\begin{proof}
This proves Proposition~\ref{prp-gain}. Near \(m_{\mathrm{out}}\) the
distribution function is strictly increasing and continuously
differentiable, and \(F^{-1}_{\mathrm{obs}}\) is continuous at
\(1-\tau^{\circ}\): otherwise the law would have a gap whose closure
contains \(f(\tau^{\circ})\) by Lemma~\ref{lem-structure}(ii), against
the positive density. So
\(F^{-1}_{\mathrm{obs}}(1-\tau^{\circ})=m_{\mathrm{out}}\),
\(h(\tau^{\circ})=0\), and near \(\tau^{\circ}\) the function \(h\) is
continuously differentiable with
\(h'(\tau)=-1/\nu\{F^{-1}_{\mathrm{obs}}(1-\tau)\}-f'(\tau)\). With
\(f'=\kappa h/(1+\kappa\tau)\) this gives \(f'(\tau^{\circ})=0\) and
\(f''(\tau^{\circ})=-\kappa/\{\nu(m_{\mathrm{out}})(1+\kappa\tau^{\circ})\}=-\kappa p_c/\nu(m_{\mathrm{out}})\).
For \(p>p_c\), \(\mu^{+}=f(\bar\tau)\) and
\(\tau^{\circ}-\bar\tau=\kappa^{-1}(1/p_c-1/p)=(p-p_c)/(\kappa pp_c)\).
Taylor's theorem gives \[
  m_{\mathrm{out}}-\mu^{+}=\frac{\kappa p_c}{2\nu(m_{\mathrm{out}})}\,\frac{(p-p_c)^{2}}{\kappa^{2}p_c^{4}}\,\{1+o(1)\} .
\] For \(p\le p_c\) the cap does not bind.
\end{proof}

\subsection{Distribution function and
quantiles}\label{distribution-function-and-quantiles}

Write \(F(t)=\operatorname{pr}(Y\le t)\) and
\(F(t\mid x)=\operatorname{pr}(Y\le t\mid X=x)\) for the full-data law,
\(\varrho_{t}(x)=\operatorname{pr}(Y\le t\mid R=1,X=x)\) for the
observed one, and \(\ell_{t}=\operatorname{logit}\varrho_{t}\), with
\(\operatorname{expit}(\pm\infty)=1\) and \(0\).

\textbf{Corollary A2} (distribution function and quantiles).
\emph{Suppose \(0<p(x)<1\) for almost every \(x\), and Condition 1
holds.}

\emph{(i) For each \(t\), the identified set for \(F(t\mid x)\) is
\([F^{-}(t\mid x),F^{+}(t\mid x)]\) with} \[
  F^{-}=\max\{\operatorname{expit}(\ell_{t}-\vartheta),\,p\varrho_{t}\},\qquad
  F^{+}=\min\{\operatorname{expit}(\ell_{t}+\vartheta),\,p\varrho_{t}+1-p\},
\] \emph{and the identified set for \(F(t)\) is \([F^{-}(t),F^{+}(t)]\)
with \(F^{\pm}(t)=E\{F^{\pm}(t\mid X)\}\).}

\emph{(ii) Fix \(\alpha\in(0,1)\) and let
\(Q^{-}=\inf\{t:F^{+}(t)\ge\alpha\}\) and
\(Q^{+}=\inf\{t:F^{-}(t)\ge\alpha\}\). The \(\alpha\)-quantile
\(Q_{\alpha}=\inf\{t:F(t)\ge\alpha\}\) of every full-data law compatible
with the observed one lies in \([Q^{-},Q^{+}]\). If \(Y\) given \(R=1\)
has a density that is positive on an open interval and zero outside it,
and \(\varrho_{t}(x)\) is continuous in \(t\) for almost every \(x\),
then every point of \([Q^{-},Q^{+}]\) is the \(\alpha\)-quantile of some
compatible law.}

\emph{(iii) The bounds in (i) are sharp for each \(t\) separately. In
general no single compatible law attains \(F^{+}(t)\) at all \(t\).}

\begin{proof}
Fix \(x\) and suppress it. Represent a compatible full-data law by its
density \(\phi=p\,\omega\) with respect to the observed law, as in the
proof of Theorem 1: \(\phi\) is compatible exactly when
\(E_{\mathrm{obs}}(\phi)=1\), \(\phi\ge p\) and
\(\operatorname{ess\,sup}\phi\le e^{\vartheta}\operatorname{ess\,inf}\phi\).
Each of these constraints is preserved under convex combinations,
because the supremum of a convex combination is at most the combination
of the suprema and the infimum at least the combination of the infima.
So the compatible densities form a convex set, and
\(F(t)=E_{\mathrm{obs}}\{\phi\,1(Y\le t)\}\) is linear in \(\phi\).

\emph{(i)} Let \(Z=1(Y\le t)\). If \(\phi\) is compatible, so is
\(\tilde\phi=E_{\mathrm{obs}}(\phi\mid Z)\): averaging preserves the
mean, the floor \(p\) and the ratio of the essential supremum to the
essential infimum, and \(F(t)\) is unchanged, because it depends on
\(\phi\) only through
\(E_{\mathrm{obs}}(\phi Z)=E_{\mathrm{obs}}(\tilde\phi Z)\). The density
\(\tilde\phi\) is a function of \(Z\) and so defines a compatible law
for the binary outcome \(Z\), whose observed law is Bernoulli with
parameter \(\varrho_{t}\). Conversely, a compatible density
\(\tilde\phi(z)\) for \(Z\) defines \(\phi(y)=\tilde\phi\{1(y\le t)\}\),
which is compatible for \(Y\) and gives the same \(F(t)\). The
identified sets for \(F(t)\) in the two models therefore coincide, and
for \(0<\varrho_{t}<1\) Corollary A1(i) applied to \(Z\) gives the
stated interval. If \(\varrho_{t}\in\{0,1\}\), then
\(\phi\le e^{\vartheta}/p\) makes the full-data law absolutely
continuous with respect to the observed one, so \(F(t)=\varrho_{t}\),
which is what the formula gives with the stated convention. The extremal
densities of Corollary A1(i) are functions of \(Z\) and hence measurable
in \(x\), so they can be chosen covariate value by covariate value, as
in §~\ref{sec-s-aggregation}, and the set for \(F(t)\) is the
expectation of the sets for \(F(t\mid X)\).

\emph{(ii)} Every compatible \(F\) satisfies \(F^{-}\le F\le F^{+}\)
pointwise by (i). If \(t<Q^{-}\) then \(F(t)\le F^{+}(t)<\alpha\), so
\(Q_{\alpha}\ge Q^{-}\). The function \(F^{-}\) is nondecreasing and
right-continuous, since \(\varrho_{t}\) is and the maximum and the
expectation preserve both properties, so \(F^{-}(Q^{+})\ge\alpha\) and
hence \(F(Q^{+})\ge\alpha\), so \(Q_{\alpha}\le Q^{+}\). For attainment,
let \(q\in[Q^{-},Q^{+}]\). Under the continuity assumption \(F^{\pm}\)
are continuous, so \(F^{+}(q)\ge F^{+}(Q^{-})=\alpha\) and
\(F^{-}(q)\le F^{-}(Q^{+})=\alpha\). Since the compatible densities form
a convex set, chosen covariate value by covariate value, and \(F(q)\) is
linear in them, the set of values of \(F(q)\) is the interval
\([F^{-}(q),F^{+}(q)]\), which contains \(\alpha\). Take a compatible
law with \(F(q)=\alpha\). As measures in \(y\),
\(F(dy)=E\{\phi_{X}(y)P_{\mathrm{obs},X}(dy)\}\ge E\{p(X)P_{\mathrm{obs},X}(dy)\}\)
because \(\phi_{X}\ge p(X)\); the right-hand side is
\(\operatorname{pr}(R=1)\) times the law of \(Y\) given \(R=1\). The
density of that law is positive on an open interval \(J\) and zero
outside it, so \(\varrho_{t}(x)=0\) for almost every \(x\) at the left
end of \(J\) and \(\varrho_{t}(x)=1\) at the right end; there
\(F^{\pm}\) equal \(0\) and \(1\), and since \(0<\alpha<1\) and
\(F^{\pm}\) are continuous, \(Q^{-}\) and \(Q^{+}\), and with them
\(q\), lie in \(J\). So \(F\) is strictly increasing near \(q\), and
\(Q_{\alpha}=q\).

\emph{(iii)} Let \(\vartheta>0\) and \(s<t\), and suppose that on a set
of \(x\) of positive probability both upper bounds are given by the
first term and \(0<\varrho_{s}(x)<\varrho_{t}(x)<1\). In this case the
maximum in Corollary A1(i) is attained only if \(\phi\) is at its
essential supremum on \(\{Y\le t\}\) and at its essential infimum on
\(\{Y>t\}\), because the floor \(p\) does not bind and any other
\(\phi\) with the same mean puts less weight on \(\{Y\le t\}\).
Attaining the bound at \(s\) requires the same with \(s\) in place of
\(t\), so \(\phi\) would be at its supremum and its infimum on
\((s,t]\), which differ by the factor \(e^{\vartheta}\).
\end{proof}

The cap enters the quantile bounds twice: through \(p\varrho_{t}+1-p\)
and \(p\varrho_{t}\) in (i), and in (ii) through the floor
\(\phi\ge p\), which keeps the full-data density away from zero wherever
the respondents' density is positive. Without the cap the same argument
applies to the outer set with \(e^{-\vartheta}\) in place of \(p\),
since \(\operatorname{ess\,sup}\phi\ge E_{\mathrm{obs}}(\phi)=1\).

\section{Proofs for estimation and inference}\label{sec-s-inference}

\subsection{Setting and assumptions}\label{setting-and-assumptions}

We observe \(n\) independent copies of \(O=(X,R,RY)\). The nuisance
parameter is \(\eta=(p,P_{\mathrm{obs}})\), with
\(p(x)=\operatorname{pr}(R=1\mid X=x)\) and \(P_{\mathrm{obs},x}\) the
law of \(Y\) given \(R=1\), \(X=x\), with distribution function
\(F_{\mathrm{obs},x}\), left-continuous quantile function
\(F^{-1}_{\mathrm{obs},x}\), and, where it exists, density \(\nu_x\). We
write \(\nu\) for the density because \(f\) denotes the objective of
(\ref{eq-s-sharpmean}). Only the upper endpoint is treated; the lower
one is the upper one for \(-Y\). Throughout \(\vartheta>0\) and
\(\kappa=e^{\vartheta}-1\).

At each \(x\), with \(x\) suppressed, let \(\mathcal U\), \(f\), \(h\),
\(\bar\tau\), \(\tau^{\circ}\) and
\(\tau^{*}=\min(\tau^{\circ},\bar\tau)\) be as in the previous section,
let \(\tilde\tau=(1-p)/(p\kappa)\), so that
\(\bar\tau=\min(1,\tilde\tau)\), and put \[
m=f(\tau^{*})=\mu^{+},\qquad q=F^{-1}_{\mathrm{obs}}(1-\tau^{*}),\qquad
D=1+\kappa\tau^{*},\qquad \zeta=\{h(\bar\tau)\}_{+} .
\] The target is \(\psi^{+}=E\, m(X)\), and the score is
\begin{equation}\protect\phantomsection\label{eq-s-score}{
\varphi(O;\eta)=m+\frac{R\{Y+\kappa(Y-q)_{+}+\kappa q\tau^{*}-m D\}}{pD}
-\frac{\zeta(R-p)}{p^{2}D} ,
}\end{equation} all quantities evaluated at \(X\). By
Lemma~\ref{lem-structure}(iii),
\(\zeta=1\{\bar\tau<\tau^{\circ}\}(q-m)\), so (\ref{eq-s-score}) equals
the form with an indicator of the cap regime, which
Lemma~\ref{lem-score} uses. For an estimate
\(\hat\eta=(\hat p,\hat P_{\mathrm{obs}})\), hats denote the same
quantities computed from \(\hat\eta\): \(\hat f\), \(\hat h\),
\(\hat{\tau}^{\circ}\) (the smallest maximizer of \(\hat f\)),
\(\hat{\bar\tau}\), \(\hat\tau^{*}\),
\(\hat q=\hat F^{-1}_{\mathrm{obs}}(1-\hat\tau^{*})\),
\(\hat m=\hat f(\hat\tau^{*})\), \(\hat D\) and \(\hat\zeta\).

\emph{Estimator.} With \(K\) folds \(I_1,\dots,I_K\), let \(\hat\eta_k\)
be estimated on the observations outside \(I_k\),
\(\hat\psi^{+}=n^{-1}\sum_k\sum_{i\in I_k}\varphi(O_i;\hat\eta_k)\), and
\(\hat\sigma^{2}\) the sample variance of the
\(\varphi(O_i;\hat\eta_k)\). The estimate \(\hat p\) is truncated to
\([\epsilon,1-\epsilon]\); under A1 this does not increase
\(|\hat p-p|\).

\emph{Assumptions.} The error measures \(e_p\), \(e_Q\), \(e_W\), the
interval \(I\) and Assumptions A1--A6 are those of
§~\ref{sec-asymptotics}; \(\|e\|_2=\{E_Xe(X)^2\}^{1/2}\) with the
expectation over a new \(X\), conditionally on the training data. Under
A1, \(\tilde\tau(x)\ge\tau_{\min}:=\epsilon/\{\kappa(1-\epsilon)\}\),
and the same holds for \(\hat p\) after truncation;
\(\tau_0=\min(\tau_{\min},\delta)\).

\emph{Grid.} If \(\hat P_{\mathrm{obs},x}\) is represented by its
quantiles at \(L_n\) levels, the discretization error is part of \(e_W\)
and \(e_Q\), and A5 must hold including it. A fixed \(L\) therefore
violates A5. How fast \(L_n\) must grow depends on the tails. For
bounded support the discretization part of \(e_W\) is \(O(L_n^{-1})\),
so \(L_nn^{-1/4}\to\infty\) suffices; for Gaussian tails it is larger by
a factor of order \((\log L_n)^{1/2}\); under A4 alone it can only be
bounded by \(O(L_n^{-1/2})\), which requires \(L_nn^{-1/2}\to\infty\).

A1 bounded above keeps \(\bar\tau\) away from zero; otherwise extreme
quantiles would be needed. A2 makes uniform in \(x\) what
Lemma~\ref{lem-structure}(ii) gives at each \(x\). A3 asks for a density
on a fixed range of quantile levels and nothing about how much mass of
\(X\) lies near the regime boundary \(\bar\tau(x)=\tau^{\circ}(x)\):
there is no margin condition. The neighbourhood of size \(c_1\) in A3 is
needed because the second-order expansions below integrate over segments
between \(F^{-1}_{\mathrm{obs}}(u)\) and
\(\hat F^{-1}_{\mathrm{obs}}(u)\), which can leave
\(F^{-1}_{\mathrm{obs}}(I)\). Nothing is assumed about smoothness of
\(p\) in \(x\) or about how \(\hat F^{-1}_{\mathrm{obs}}\) is obtained;
for quantile forests A5 is assumed, in particular for the tail part of
\(e_W\).

Let \(T=\{\tau:1-\tau\in I\}=[\tau_0/2,\,1-\delta/2]\). Under A1--A2,
\(\tau^{*}\in[\tau_0,1-\delta]\subset T\).

\subsection{Smoothness of the
objective}\label{smoothness-of-the-objective}

\begin{lemma}[Curvature of
\(f\)]\protect\hypertarget{lem-smooth}{}\label{lem-smooth}

Under A2--A4 there is \(L_f<\infty\), depending only on
\(\vartheta,\delta,\tau_0,\nu_-,M\), such that \(f\) is twice
continuously differentiable on \(T\) with \(|f'|,|f''|,|h'|\le L_f\)
there, and \[
f''(\tau^{\circ})=-\frac{\kappa}{\nu(q^{\circ})(1+\kappa\tau^{\circ})}\le-\frac{\kappa}{\bar\nu(1+\kappa)},
\qquad q^{\circ}=F^{-1}_{\mathrm{obs}}(1-\tau^{\circ}) .
\]

\end{lemma}

\begin{proof}
For \(0<u<1\), Markov's inequality gives
\(|F^{-1}_{\mathrm{obs}}(u)|\le E_{\mathrm{obs}}(|Y|)/\min(u,1-u)\): if
\(y=F^{-1}_{\mathrm{obs}}(u)>0\) then
\(\operatorname{pr}_{\mathrm{obs}}(Y\ge y)\ge1-u\), and symmetrically
for \(y<0\). On \(I\) this is at most \(2M^{1/2}/\tau_0\). Also
\(|\mathcal U|\le E_{\mathrm{obs}}(|Y|)\), so
\(|f|\le(1+\kappa)M^{1/2}\), and \(h\) is bounded on \(T\). By A3 and
the inverse function theorem, \(F^{-1}_{\mathrm{obs}}\) is continuously
differentiable on \(I\) with derivative
\(1/\nu\{F^{-1}_{\mathrm{obs}}(u)\}\le1/\nu_-\). So, by
Lemma~\ref{lem-structure}(i), \(f'=\kappa h/(1+\kappa\tau)\) on \(T\),
and \[
h'(\tau)=-\frac{1}{\nu\{F^{-1}_{\mathrm{obs}}(1-\tau)\}}-f'(\tau),\qquad
f''=\frac{\kappa\{h'(1+\kappa\tau)-\kappa h\}}{(1+\kappa\tau)^2} ,
\] both continuous and bounded on \(T\). At \(\tau^{\circ}\), \(h=0\) by
Lemma~\ref{lem-structure}(ii), so \(f'=0\) and
\(f''(\tau^{\circ})=\kappa h'(\tau^{\circ})/(1+\kappa\tau^{\circ})\),
which is the formula; the bound uses \(\nu\le\bar\nu\) and
\(\tau^{\circ}\le1\).
\end{proof}

\subsection{The score}\label{the-score}

\begin{lemma}[Moment equation and
unbiasedness]\protect\hypertarget{lem-score}{}\label{lem-score}

Suppose \(\vartheta>0\), A1 holds, \(E_{\mathrm{obs}}(|Y|)<\infty\) and
\(P_{\mathrm{obs}}\) is not a point mass.

\begin{enumerate}
\def\labelenumi{(\roman{enumi})}
\item
  \(E\{\varphi(O;\eta)\mid X\}=m(X)\), hence
  \(E\varphi(O;\eta)=\psi^{+}\).
\item
  For fixed \(\tau\) and \(q_\tau=F^{-1}_{\mathrm{obs}}(1-\tau)\),
  \(\mathcal U(\tau)=E_{\mathrm{obs}}(Y-q_\tau)_{+}+q_\tau\tau\), and
  \(q_\tau\) minimizes \(c\mapsto E_{\mathrm{obs}}(Y-c)_{+}+c\tau\). If
  \(P_{\mathrm{obs}}\) has a density bounded by \(\bar\nu\) near
  \(q_\tau\), an error \(d\) in the threshold therefore changes
  \(E_{\mathrm{obs}}(Y-c)_{+}+c\tau\) by at most \(\bar\nu d^{2}/2\); at
  an atom the change can be of first order.
\item
  In the interior regime \(\tau^{\circ}\le\bar\tau\), if
  \(F^{-1}_{\mathrm{obs}}\) is continuous at \(1-\tau^{\circ}\), then
  \(m\) solves \(B(m)=E_{\mathrm{obs}}\{Y-m+\kappa(Y-m)_{+}\}=0\), and
  if moreover \(P_{\mathrm{obs}}\) has no atom at \(m\),
  \(B'(m)=-(1+\kappa\tau^{\circ})\).
\item
  In the cap regime \(\bar\tau<\tau^{\circ}\), if
  \(F^{-1}_{\mathrm{obs}}\) is continuous at \(1-\bar\tau\), then
  \(\partial m/\partial p=-\zeta/(p^2D)\) with \(P_{\mathrm{obs}}\) held
  fixed. In the interior regime \(m\) does not depend on \(p\).
\end{enumerate}

\end{lemma}

\begin{proof}
\emph{(i)} The third term of (\ref{eq-s-score}) has conditional mean
zero because \(E(R-p\mid X)=0\). For any \(a\),
\(E\{Ra(Y)\mid X\}=p\,E_{\mathrm{obs}}a(Y)\), so the second term has
conditional mean
\(\{\mu_{\mathrm{obs}}+\kappa E_{\mathrm{obs}}(Y-q)_{+}+\kappa q\tau^{*}-m D\}/D\),
which by (ii) is
\(\{\mu_{\mathrm{obs}}+\kappa\mathcal U(\tau^{*})\}/D-m=f(\tau^{*})-m=0\).

\emph{(ii)} This is Lemma~\ref{lem-structure}(iv) and its proof.

\emph{(iii)} By Lemma~\ref{lem-structure}(ii), \(q^{\circ}=m\). Then
(ii) gives
\(m(1+\kappa\tau^{\circ})=\mu_{\mathrm{obs}}+\kappa E_{\mathrm{obs}}(Y-m)_{+}+\kappa m\tau^{\circ}\),
which is \(B(m)=0\). Without an atom at \(m\),
\(B'(c)=-1-\kappa\operatorname{pr}_{\mathrm{obs}}(Y>c)\) at \(c=m\)
equals \(-(1+\kappa\tau^{\circ})\).

\emph{(iv)} The cap regime is open in \(p\) and there \(m=f(\bar\tau)\)
with \(\bar\tau=(1-p)/(p\kappa)\), so
\(\partial m/\partial p=f'(\bar\tau)\{-1/(p^2\kappa)\}=-h(\bar\tau)/\{p^2(1+\kappa\bar\tau)\}=-\zeta/(p^2D)\)
by Lemma~\ref{lem-structure}(i), (iii). In the interior regime
\(m=f(\tau^{\circ})\) involves \(p\) only through the constraint, which
is slack.
\end{proof}

Parts (ii)--(iv) explain the form of (\ref{eq-s-score}). The middle term
is the inverse-weighted correction for \(\mu_{\mathrm{obs}}\) and
\(\mathcal U(\tau^{*})\) together, orthogonal in the threshold by (ii);
in the interior regime, where \(q=m\), it is the moment equation of
(iii) divided by its derivative, a conditional-value-at-risk-type
M-functional with a data-determined threshold. The last term is the
correction for \(p\), which by (iv) arises only in the cap regime.

\subsection{The remainder}\label{the-remainder}

Fix \(\hat\eta\) with \(\hat p\in[\epsilon,1-\epsilon]\), and write
\(w=(1+\kappa)e_W\). Let \[
c_2=\frac{\kappa}{4\bar\nu(1+\kappa)},\qquad
\rho=\min\Bigl\{\frac\delta2,\ \frac{1}{2\bar\nu L_f}\Bigr\},\qquad
N=[\tau^{\circ}-\rho,\,\tau^{\circ}+\rho],\qquad
c_0=\frac{c_2\rho^2}{4(1+\kappa)} .
\]

\begin{lemma}[Remainder of the
score]\protect\hypertarget{lem-remainder}{}\label{lem-remainder}

Assume A1--A4. There are constants \(C,C_3<\infty\), depending only on
\(\epsilon,\delta,\nu_-,\bar\nu,M,\vartheta\), such that for every \(x\)
the following hold.

\begin{enumerate}
\def\labelenumi{(\roman{enumi})}
\item
  \emph{Curvature.}
  \(f(\tau^{\circ})-f(\tau)\ge c_2\min\{(\tau-\tau^{\circ})^2,\rho^2\}\)
  for \(0\le\tau\le1\), and
  \(|h(\tau)|\ge|\tau-\tau^{\circ}|/(2\bar\nu)\) on \(N\).
\item
  \emph{Localization and rate.} If \(e_W(x)\le c_0\), then
  \(\hat\tau^{\circ}\in N\); if in addition \(e_Q(x)\le c_1\), then
  \(|\hat\tau^{\circ}-\tau^{\circ}|\le2\bar\nu\{e_Q+(1+\kappa)e_W\}\).
\item
  \emph{Lipschitz property of \(\zeta\).} If \(e_W(x)\le c_0\) and
  \(e_Q(x)\le c_1\), then \(|\hat\zeta-\zeta|\le C(e_p+e_Q+e_W)\),
  across the regime boundary.
\item
  \emph{Quadratic remainder.} If \(e_W(x)\le c_0\) and
  \(e_Q(x)\le c_1\), then \[
  \bigl|E\{\varphi(O;\hat\eta)\mid X=x\}-m(x)\bigr|\le C\{e_p(x)^2+e_Q(x)^2+e_W(x)^2\} .
  \]
\item
  \emph{Crude bound.} If \(\hat P_{\mathrm{obs},x}\) satisfies A2 with
  \(\delta/2\) in place of \(\delta\), then
  \(|E\{\varphi(O;\hat\eta)\mid X=x\}-m(x)|\le C_3\{1+e_W(x)\}\).
\end{enumerate}

\end{lemma}

\begin{proof}
\emph{(i) Curvature.} \(N\subset[\delta/2,1-\delta/2]\subset T\). On
\([\tau^{\circ}-\rho,\tau^{\circ}]\), \(f'\ge0\) by
Lemma~\ref{lem-structure}(ii), so \(h'=-1/\nu-f'\le-1/\bar\nu\). On
\([\tau^{\circ},\tau^{\circ}+\rho]\), \(f'(\tau^{\circ})=0\) and
Lemma~\ref{lem-smooth} give
\(|f'(t)|\le L_f|t-\tau^{\circ}|\le L_f\rho\le1/(2\bar\nu)\), so
\(h'\le-1/(2\bar\nu)\). As \(h(\tau^{\circ})=0\),
\(|h(\tau)|\ge|\tau-\tau^{\circ}|/(2\bar\nu)\) on \(N\), with \(h\)
positive to the left of \(\tau^{\circ}\) and negative to the right.
Integrating \(f'=\kappa h/(1+\kappa t)\) with \(1+\kappa t\le1+\kappa\),
\[
f(\tau^{\circ})-f(\tau)\ge\frac{\kappa}{1+\kappa}\int_{\tau}^{\tau^{\circ}}\frac{\tau^{\circ}-t}{2\bar\nu}\,dt
=c_2(\tau-\tau^{\circ})^2\qquad(\tau\in N,\ \tau<\tau^{\circ}),
\] and the same for \(\tau>\tau^{\circ}\). Outside \(N\), \(f\) is
non-decreasing up to \(\tau^{\circ}\) and non-increasing after it, by
quasi-concavity (Lemma~\ref{lem-structure}(ii)), so
\(f(\tau^{\circ})-f(\tau)\ge\min\{f(\tau^{\circ})-f(\tau^{\circ}\pm\rho)\}\ge c_2\rho^2\).

\emph{(ii) Localization.} Since
\(|\hat\mu_{\mathrm{obs}}-\mu_{\mathrm{obs}}|\le e_W\) and
\(|\hat{\mathcal U}(\tau)-\mathcal U(\tau)|\le\int_{1-\tau}^1|\hat F^{-1}_{\mathrm{obs}}-F^{-1}_{\mathrm{obs}}|\le e_W\),
\(\sup_{\tau}|\hat f(\tau)-f(\tau)|\le w\). As \(\hat\tau^{\circ}\)
maximizes \(\hat f\), \[
f(\tau^{\circ})-f(\hat\tau^{\circ})\le\{\hat f(\tau^{\circ})+w\}-\{\hat f(\hat\tau^{\circ})-w\}\le2w .
\] If \(e_W\le c_0\) then \(2w\le c_2\rho^2/2<c_2\rho^2\), and (i)
forces \(\hat\tau^{\circ}\in N\). Only \(e_W\) enters here; no uniform
consistency is needed. In particular \(\hat f\) is not constant, so
\(\hat P_{\mathrm{obs}}\) is not a point mass.

\emph{(ii) Rate.} For \(\tau\in N\), \(1-\tau\in I\), so
\(|\hat h(\tau)-h(\tau)|\le e_Q+w\). By Lemma~\ref{lem-structure}(ii)
applied to \(\hat P_{\mathrm{obs}}\), which holds for any law with a
finite mean and in particular for discrete estimates,
\(\hat h(\tau)\ge0\) for \(\tau<\hat\tau^{\circ}\) and
\(\hat h(\tau)\le0\) for \(\tau\ge\hat\tau^{\circ}\). If
\(\hat\tau^{\circ}>\tau^{\circ}\), then for
\(\tau\in(\tau^{\circ},\hat\tau^{\circ})\), \(\hat h(\tau)\ge0\) and
\(h(\tau)\le-(\tau-\tau^{\circ})/(2\bar\nu)\), so
\((\tau-\tau^{\circ})/(2\bar\nu)\le e_Q+w\); let
\(\tau\uparrow\hat\tau^{\circ}\). If \(\hat\tau^{\circ}<\tau^{\circ}\),
take \(\tau=\hat\tau^{\circ}\): \(\hat h(\tau)\le0\) and
\(h(\tau)\ge(\tau^{\circ}-\tau)/(2\bar\nu)\). Either way
\(|\hat\tau^{\circ}-\tau^{\circ}|\le2\bar\nu(e_Q+w)\). A discrete
estimate needs no separate treatment; its discretization error is part
of \(e_Q\) and \(e_W\).

\emph{Ranges.} From now on \(e_W\le c_0\) and \(e_Q\le c_1\). Then
\(\hat\tau^{\circ}\in N\) gives
\(\delta/2\le\hat\tau^{\circ}\le1-\delta/2\), and
\(\hat{\bar\tau}\ge\min(1,\tau_{\min})\ge\tau_0\), so
\(\hat\tau^{*}\in T\), and likewise \(\bar\tau\in T\) whenever
\(\bar\tau<\tau^{\circ}\) and \(\hat{\bar\tau}\in T\) whenever
\(\hat{\bar\tau}<\hat\tau^{\circ}\). Also
\(|\hat{\bar\tau}-\bar\tau|\le|\hat{\tilde\tau}-\tilde\tau|=e_p/(\kappa p\hat p)\le e_p/(\kappa\epsilon^2)\),
and on \(T\), \(h\) is Lipschitz with constant \(1/\nu_-+L_f\) and \(f\)
with constant \(L_f\).

\emph{(iii)} There are four cases. If \(\bar\tau<\tau^{\circ}\) and
\(\hat{\bar\tau}<\hat\tau^{\circ}\) (cap regime for both),
\(\zeta=h(\bar\tau)\), \(\hat\zeta=\hat h(\hat{\bar\tau})\) and, the
positive part being 1-Lipschitz,
\(|\hat\zeta-\zeta|\le|\hat h(\hat{\bar\tau})-h(\hat{\bar\tau})|+|h(\hat{\bar\tau})-h(\bar\tau)|\le e_Q+w+(1/\nu_-+L_f)|\hat{\bar\tau}-\bar\tau|\).
If neither is in the cap regime, \(\zeta=\hat\zeta=0\) by
Lemma~\ref{lem-structure}(iii); then \(1-\hat{\bar\tau}\) may lie
outside \(I\), but it is not needed. If \(\bar\tau<\tau^{\circ}\) but
\(\hat{\bar\tau}\ge\hat\tau^{\circ}\), then \(\hat\zeta=0\) and, since
\(h(\tau^{\circ})=0\),
\(\zeta=h(\bar\tau)-h(\tau^{\circ})\le(1/\nu_-+L_f)(\tau^{\circ}-\bar\tau)\)
with
\(\tau^{\circ}-\bar\tau\le(\tau^{\circ}-\hat\tau^{\circ})+(\hat{\bar\tau}-\bar\tau)\).
If \(\bar\tau\ge\tau^{\circ}\) but \(\hat{\bar\tau}<\hat\tau^{\circ}\),
then \(\zeta=0\) and
\(\hat\zeta=\hat h(\hat{\bar\tau})\le h(\hat{\bar\tau})+e_Q+w\); here
\(h(\hat{\bar\tau})\le0\) if \(\hat{\bar\tau}\ge\tau^{\circ}\), and
otherwise
\(h(\hat{\bar\tau})\le(1/\nu_-+L_f)(\tau^{\circ}-\hat{\bar\tau})\le(1/\nu_-+L_f)(\bar\tau-\hat{\bar\tau})\).
In all cases
\(|\hat\zeta-\zeta|\le C(|\hat\tau^{\circ}-\tau^{\circ}|+|\hat{\bar\tau}-\bar\tau|+e_Q+e_W)\),
and (ii) gives the claim.

\emph{(iv) Exact decomposition.} For a law \(G\) with finite mean let
\(\Lambda(\tau,c;G)=\mu_G+\kappa\{E_G(Y-c)_{+}+c\tau\}\), so that, by
Lemma~\ref{lem-structure}(iv),
\(\Lambda(\tau,c;G)\ge(1+\kappa\tau)f_G(\tau)\) with equality at
\(c=G^{-1}(1-\tau)\). Then
\(\hat m\hat D=\Lambda(\hat\tau^{*},\hat q;\hat P_{\mathrm{obs}})\), and
\(E\{\varphi(O;\hat\eta)\mid x\}=\hat m+p\{\Lambda(\hat\tau^{*},\hat q;P_{\mathrm{obs}})-\hat m\hat D\}/(\hat p\hat D)-\hat\zeta(p-\hat p)/(\hat p^2\hat D)\).
With
\(\Delta=\Lambda(\hat\tau^{*},\hat q;P_{\mathrm{obs}})-\Lambda(\hat\tau^{*},\hat q;\hat P_{\mathrm{obs}})\),
rearranging gives the exact identity \[
E\{\varphi(O;\hat\eta)\mid x\}-m
=\underbrace{\frac{\Lambda(\hat\tau^{*},\hat q;P_{\mathrm{obs}})}{\hat D}-m}_{T_1}
+\underbrace{\frac{p-\hat p}{\hat p}\,\frac{\Delta}{\hat D}}_{T_2}
-\underbrace{\frac{\hat\zeta(p-\hat p)}{\hat p^2\hat D}}_{T_3} .
\]

\emph{\(T_2\).} \(y\mapsto y\) and \(y\mapsto(y-c)_{+}\) are
1-Lipschitz, so \(|\Delta|\le w\), and with \(\hat p\ge\epsilon\),
\(\hat D\ge1\), \(|T_2|\le(1+\kappa)\epsilon^{-1}e_pe_W\).

\emph{\(T_1\).} Let \(V(c)=f\{\min(c,\tau^{\circ})\}\) for \(c\ge0\), so
that \(m=V(\bar\tau)\) and, by quasi-concavity,
\(V(c)=\max_{\tau\le c}f(\tau)\). As \(\tau^{\circ}<1\),
\(V(\min\{1,c\})=V(c)\), so the kink of \(\min\{1,\cdot\}\) plays no
role and \(m=V(\tilde\tau)\). Split \[
T_1=\underbrace{\Bigl\{\frac{\Lambda(\hat\tau^{*},\hat q;P_{\mathrm{obs}})}{\hat D}-f(\hat\tau^{*})\Bigr\}}_{(a)}
     +\underbrace{\{f(\hat\tau^{*})-V(\hat{\bar\tau})\}}_{(b)}
     +\underbrace{\{V(\hat{\tilde\tau})-V(\tilde\tau)\}}_{(c)} .
\]

\emph{(a), the threshold quantile.} \(\hat D=1+\kappa\hat\tau^{*}\), and
with \(q_1=F^{-1}_{\mathrm{obs}}(1-\hat\tau^{*})\),
\((a)=\{\Lambda(\hat\tau^{*},\hat q;P_{\mathrm{obs}})-\Lambda(\hat\tau^{*},q_1;P_{\mathrm{obs}})\}/\hat D
=\kappa\hat D^{-1}\int_{q_1}^{\hat q}\{F_{\mathrm{obs}}(t)-F_{\mathrm{obs}}(q_1)\}\,dt\),
because \(\partial_c\Lambda=\kappa\{\tau-1+F_{\mathrm{obs}}(c)\}\) and
\(F_{\mathrm{obs}}(q_1)=1-\hat\tau^{*}\). Since \(1-\hat\tau^{*}\in I\)
and \(e_Q\le c_1\), the segment between \(q_1\) and \(\hat q\) lies in
the \(c_1\)-neighbourhood of \(F^{-1}_{\mathrm{obs}}(I)\), where
\(\nu\le\bar\nu\) by A3. So
\(0\le(a)\le(\kappa\bar\nu/2)(\hat q-q_1)^2\le(\kappa\bar\nu/2)e_Q^2\).

\emph{(b), the envelope.} With \(a=\min(\hat{\bar\tau},\tau^{\circ})\)
and \(b=\min(\hat{\bar\tau},\hat\tau^{\circ})=\hat\tau^{*}\),
\((b)=f(b)-f(a)\). If \(a\ne b\), both lie between \(\tau^{\circ}\) and
\(\hat\tau^{\circ}\), hence in \(N\), where
\(|f'(t)|\le L_f|t-\tau^{\circ}|\); so
\(|(b)|\le L_f|\hat\tau^{\circ}-\tau^{\circ}|^2\). Also \((b)\le0\)
always, since \(\hat\tau^{*}\le\hat{\bar\tau}\) and
\(V(\hat{\bar\tau})=\max_{\tau\le\hat{\bar\tau}}f(\tau)\).

\emph{(c) together with \(T_3\), the cap.} \(V\) is continuously
differentiable on \([\tau_0/2,\infty)\) with
\(V'(c)=f'(c)1\{c<\tau^{\circ}\}\), and \(V'\) is \(L_f\)-Lipschitz
there because \(f'(\tau^{\circ})=0\); this is where no margin condition
is needed. With
\(\hat{\tilde\tau}-\tilde\tau=(p-\hat p)/(\kappa p\hat p)\) and
\(V'(\tilde\tau)=\kappa\zeta/D\), which holds in both regimes by
Lemma~\ref{lem-structure}(i), (iii), Taylor's theorem gives \[
(c)=\frac{\zeta(p-\hat p)}{Dp\hat p}+R_c,\qquad |R_c|\le\frac{L_f}{2}\,\frac{e_p^2}{\kappa^2\epsilon^4} ,
\] and therefore \[
(c)-T_3=\frac{p-\hat p}{\hat p}\Bigl\{\frac{\zeta}{Dp}-\frac{\hat\zeta}{\hat D\hat p}\Bigr\}+R_c .
\] Here \(p,\hat p\ge\epsilon\), \(D,\hat D\ge1\),
\(|\hat D-D|\le\kappa(|\hat\tau^{\circ}-\tau^{\circ}|+|\hat{\bar\tau}-\bar\tau|)\),
\(\zeta\) is bounded by Lemma~\ref{lem-smooth}, and
\(|\hat\zeta-\zeta|\le C(e_p+e_Q+e_W)\) by (iii). So the brace is
\(O(e_p+e_Q+e_W)\) and \(|(c)-T_3|\le Ce_p(e_p+e_Q+e_W)\).

Collecting the bounds on (a), (b), \((c)-T_3\) and \(T_2\), using (ii)
for \(|\hat\tau^{\circ}-\tau^{\circ}|^2\) and \(2st\le s^2+t^2\), gives
(iv).

\emph{(v)} Now \(\hat P_{\mathrm{obs}}\) satisfies A2 with \(\delta/2\),
so \(\hat\tau^{*}\in[\tau_0/2,1-\delta/2]\), and
\(\hat E_{\mathrm{obs}}(|Y|)\le E_{\mathrm{obs}}(|Y|)+e_W\le M^{1/2}+e_W\).
By the quantile bound in the proof of Lemma~\ref{lem-smooth},
\(|\hat q|\le2(M^{1/2}+e_W)/\tau_0\); similarly
\(|\hat m|\le(1+\kappa)(M^{1/2}+e_W)\), and \(\hat\zeta\le C(1+e_W)\),
since \(\hat\zeta>0\) only if \(\hat{\bar\tau}<\hat\tau^{\circ}\), when
\(1-\hat{\bar\tau}\in[\delta/2,1-\tau_0]\). Then
\(|\Lambda(\hat\tau^{*},\hat q;P_{\mathrm{obs}})|\le(1+\kappa)M^{1/2}+2\kappa|\hat q|\),
\(|m|\le(1+\kappa)M^{1/2}\), \(|\Delta|\le w\), \(\hat p\ge\epsilon\)
and \(\hat D\ge1\), and the exact decomposition gives the claim.
\end{proof}

The remainder is not purely a product of errors: \(e_p^2\) comes from
the curvature of \(V\) at the cap, \(e_Q^2\) from the threshold quantile
and \(e_W^2\), through \(|\hat\tau^{\circ}-\tau^{\circ}|^2\), from the
envelope. It suffices that each nuisance is estimated at rate
\(o(n^{-1/4})\); in general a fast estimate of one does not compensate
for a slow estimate of another. The cross term \(e_pe_W\) is the usual
one for inverse weighting. The \(p\)-correction is first order in the
cap regime, so the score is not doubly robust.

\subsection{Theorem 2}\label{theorem-2}

\textbf{Theorem 2} (restated). \emph{Assume A1--A6, with the grid
condition if \(\hat P_{\mathrm{obs}}\) is represented on a grid, and
\(\vartheta>0\). Then
\(n^{1/2}(\hat\psi^{+}-\psi^{+})\to N(0,\sigma^2)\) in distribution,
with \(\sigma^2=\operatorname{var}\{\varphi(O;\eta)\}>0\), and
\(\hat\sigma^2\to\sigma^2\) in probability. Jointly for both endpoints
the limit is bivariate normal with the covariance of the two scores.}

\begin{proof}
For fold \(k\) with \(n_k\) observations and empirical measure
\(\mathbb P_{n,k}\), and \(P\) the law of \(O\), \[
\hat\psi^{+}_k-\psi^{+}=(\mathbb P_{n,k}-P)\varphi(\cdot;\eta)
+(\mathbb P_{n,k}-P)\{\varphi(\cdot;\hat\eta_k)-\varphi(\cdot;\eta)\}
+\{P\varphi(\cdot;\hat\eta_k)-\psi^{+}\} .
\] We may restrict to the event, of probability tending to one, on which
A6 holds for every \(\hat\eta_k\). Let
\(G_k=\{x:e_W(x)\le c_0,\ e_Q(x)\le c_1\}\), computed for
\(\hat\eta_k\); it is \(X\)-measurable given the training folds. By
Markov's inequality, \[
P_X(G_k^{c})\le\frac{\|e_W\|_2^2}{c_0^2}+\frac{\|e_Q\|_2^2}{c_1^2}=o_p(n^{-1/2}) .
\]

\emph{First term.} By Lemma~\ref{lem-score}(i),
\(E\varphi(O;\eta)=\psi^{+}\), and \(\operatorname{var}\varphi<\infty\)
by A1, A4 and the boundedness of \(m\), \(q\), \(\zeta\) established in
Lemma~\ref{lem-smooth}. Summed over folds with weights \(n_k/n\),
\(n^{1/2}\) times this term tends to \(N(0,\sigma^2)\).

\emph{Second term.} Conditionally on the training folds it is an average
of \(n_k\) independent centred variables, so it is
\(O_p(n^{-1/2}\|\varphi(\cdot;\hat\eta_k)-\varphi(\cdot;\eta)\|_{L_2(P)})\)
by Chebyshev's inequality. On \(G_k\): \(\varphi\) is Lipschitz in
\((m,q,\tau^{*},D,p,\zeta)\) with factor \(C(1+|Y|)\), by A1 and the
bounds of Lemma~\ref{lem-smooth}; \((Y-q)_{+}\) is 1-Lipschitz in \(q\);
\(|\hat m-m|\le w+L_f|\hat\tau^{*}-\tau^{*}|\);
\(|\hat q-q|\le e_Q+|\hat\tau^{*}-\tau^{*}|/\nu_-\);
\(|\hat\tau^{*}-\tau^{*}|\le|\hat\tau^{\circ}-\tau^{\circ}|+|\hat{\bar\tau}-\bar\tau|\);
and \(\zeta\) is Lipschitz by Lemma~\ref{lem-remainder}(iii). Hence
\(|\varphi(O;\hat\eta_k)-\varphi(O;\eta)|\le C(1+|Y|)(e_p+e_Q+e_W)\) on
\(G_k\). On \(G_k^{c}\), the bounds in the proof of
Lemma~\ref{lem-remainder}(v) give
\(|\varphi(O;\hat\eta_k)-\varphi(O;\eta)|\le C(1+|Y|)(1+e_W)\). Since
\(Y\) enters only through \(RY\) and \(E\{R(1+|Y|)^2\mid X\}\le2(1+M)\)
by A4, \[
\|\varphi(\cdot;\hat\eta_k)-\varphi(\cdot;\eta)\|_{L_2(P)}^2
\le C(1+M)\bigl[\|e_p+e_Q+e_W\|_2^2+2P_X(G_k^{c})+2\|e_W\|_2^2\bigr]\to0
\] in probability, by A5. This is the argument of the proof of Theorem
3.1 of Chernozhukov et al. (2018), with their Lemma 6.1 passing from
convergence conditional on the training folds to unconditional
convergence; the second term is \(o_p(n^{-1/2})\).

\emph{Third term.} By Lemma~\ref{lem-remainder}(iv) on \(G_k\) and (v)
on \(G_k^{c}\), \[
|P\varphi(\cdot;\hat\eta_k)-\psi^{+}|\le C\bigl(\|e_p\|_2^2+\|e_Q\|_2^2+\|e_W\|_2^2\bigr)
+C_3E_X\{(1+e_W)1_{G_k^{c}}\} .
\] The first part is \(o_p(n^{-1/2})\) by A5. For the second,
\(P_X(G_k^{c})=o_p(n^{-1/2})\), and on \(G_k^{c}\) the sum
\(e=e_p+e_Q+e_W\) exceeds \(c=\min(c_0,c_1)\), so \(e_W\le e\le e^2/c\)
and
\(E_X(e_W1_{G_k^{c}})\le3(\|e_p\|_2^2+\|e_Q\|_2^2+\|e_W\|_2^2)/c=o_p(n^{-1/2})\).
No uniform consistency of \(\hat\eta_k\) in \(x\) is used.

\emph{Variance and joint limit.} \(\hat\sigma^2\to\sigma^2\) follows
from the law of large numbers for \(\varphi(O;\eta)\) and the \(L_2\)
convergence shown for the second term. The limit is non-degenerate.
Given \(X\) and \(R=1\), \(\varphi(O;\eta)\) is a constant plus
\(g(Y)/(pD)\) with \(g(y)=y+\kappa(y-q)_{+}\), whose slope is at least
one, so \(\sigma^{2}\ge E\{\operatorname{var}(Y\mid R=1,X)/(pD^{2})\}\).
Here \(pD^{2}\le e^{2\vartheta}\), and by A3 the density is at least
\(\nu_{-}\) on an interval of length \(2c_1\), so that
\(\operatorname{var}(Y\mid R=1,X)\ge\nu_{-}(2c_1)^{3}/12\). The same
bound holds for \(-Y\). Hence the studentized statistic
\(n^{1/2}(\hat\psi^{+}-\psi^{+})/\hat\sigma\) is asymptotically standard
normal. Applying the argument to \(-Y\), the joint limit follows from
the bivariate central limit theorem for \((\varphi^{+},\varphi^{-})\).
\end{proof}

Consequently, if \(C^{-}\) and \(C^{+}\) are the lower and upper
one-sided Wald limits at level \(1-\alpha\) each,
\(\operatorname{pr}(\psi^{-}\ge C^{-},\ \psi^{+}\le C^{+})\ge1-\operatorname{pr}(\psi^{-}<C^{-})-\operatorname{pr}(\psi^{+}>C^{+})\to1-2\alpha\).
The aggregation over \(x\) enters only through the cross-fitting
decomposition above.

\subsection{Joint inference over a
grid}\label{joint-inference-over-a-grid}

\emph{Proof of Corollary~\ref{cor-grid}.} For each \(\vartheta_\ell\)
and each endpoint the proof of Theorem 2 gives
\(\hat\psi^{\pm}(\vartheta_\ell)-\psi^{\pm}(\vartheta_\ell)=(\mathbb P_n-P)\varphi^{\pm}_\ell+o_p(n^{-1/2})\),
with \(\varphi^{+}_\ell\) the score at \(\vartheta_\ell\) and
\(\varphi^{-}_\ell\) minus the score computed for \(-Y\). A finite
collection of \(o_p(n^{-1/2})\) terms is \(o_p(n^{-1/2})\), so the
multivariate central limit theorem gives the joint normal limit with
covariance
\(\Sigma=\operatorname{var}(\varphi^{+}_1,\dots,\varphi^{+}_L,\varphi^{-}_1,\dots,\varphi^{-}_L)\).
The \(L_2\) convergence of the estimated scores shown for the second
term of that proof gives \(\hat\Sigma\to\Sigma\) in probability, and the
variances are bounded away from zero. The \(1-\alpha\) quantile of
\(\max_\ell\max(Z^{+}_\ell,-Z^{-}_\ell)\) is a continuous function of
the correlation matrix, because it is unique: the distribution function
of this maximum is continuous, as every component has unit variance, and
log-concave, hence strictly increasing until it reaches one. So
\(\hat c\to c\) in probability. The event that every interval covers its
set contains the event
\(\max_\ell n^{1/2}\max\{(\psi^{+}_\ell-\hat\psi^{+}_\ell)/\hat\sigma^{+}_\ell,\ (\hat\psi^{-}_\ell-\psi^{-}_\ell)/\hat\sigma^{-}_\ell\}\le\hat c\),
whose probability tends to \(1-\alpha\) by the joint limit and the
symmetry of the normal law.

\emph{Breakdown value.} The endpoint \(\psi^{+}(\vartheta)\) is
nondecreasing in \(\vartheta\), and continuous by dominated convergence,
because \(\mu^{+}(x)\) is continuous in \(\vartheta\) and
\(|\mu^{+}(x)|\le e^{\vartheta}E(|Y|\mid R=1,X=x)\). So
\(\psi^{+}(\vartheta_{\ell-1})<v\) implies
\(\vartheta_{\mathrm b}>\vartheta_{\ell-1}\), and the bound holds
whenever the band covers. With \(z_{1-\alpha}\) in place of \(\hat c\)
the bound can fail only if the interval at the first grid point at or
above \(\vartheta_{\mathrm b}\) fails to cover, which has asymptotic
probability at most \(\alpha\). An estimated reference value \(\hat v\)
that is asymptotically linear with influence function \(\varphi_v\),
estimated consistently in \(L_2\), enters by replacing
\(\varphi^{+}_\ell\) with \(\varphi^{+}_\ell-\varphi_v\), provided this
difference has positive variance. For the mean of the respondents,
\(\varphi_v=R(Y-v)/\operatorname{pr}(R=1)\), and the variance is
positive: given \(X\) and \(R=1\) the difference is piecewise linear in
\(Y\) with slopes that differ by \(\kappa/(pD)\) on the two sides of
\(q\), where \(Y\) has positive density by A3.

\subsection{Efficiency}\label{efficiency-1}

Let \(\mathcal M\) be the set of laws of \(O\) that satisfy A1--A4 for
some constants. As noted before Proposition 5 of the main text,
Condition 1 restricts the law of \(O\) only through \(0<p<1\), so
\(\mathcal M\) is the model for the observed data. Let \(\mathcal S\) be
the set of bounded functions \(s\) of \(O\) with \(Es(O)=0\) such that
\(y\mapsto s(x,1,y)\) is continuous for every \(x\). For
\(s\in\mathcal S\) with \(|s|\le \bar s\) and \(|t|<1/(2\bar s)\), let
\(dP_t=\{1+ts(O)\}\,dP\).

\textbf{Proposition 5} (restated). \emph{Suppose that \(P\) satisfies A1
with \(2\epsilon\) in place of \(\epsilon\), A2 with \(2\delta\) in
place of \(\delta\), and A3--A4 with constants
\(\epsilon,\delta,\nu_-,\bar\nu,M,c_1\), the interval \(I\) in A3 being
formed with \(\epsilon\) and \(\delta\). Then for every
\(s\in\mathcal S\),} \[
\psi^{+}(P_t)-\psi^{+}(P)=t\,E\{\varphi(O;\eta)s(O)\}+O(t^{2})\qquad(t\to0),
\] \emph{so \(\psi^{+}\) is pathwise differentiable at \(P\) relative to
\(\mathcal S\) with efficient influence function
\(\varphi(O;\eta)-\psi^{+}\). If in addition A5 and A6 hold,
\(\hat\psi^{+}\) is regular at \(P\) and asymptotically efficient.}

\begin{proof}
\emph{Step 1: the nuisances along the path.} Write
\(s_X(x)=E\{s(O)\mid X=x\}\) and \(s_1(x)=E\{s(O)\mid X=x,R=1\}\), both
bounded by \(\bar s\). Under \(P_t\) the marginal of \(X\) has density
\(1+ts_X\) relative to that under \(P\), \[
p_t(x)=p(x)\,\frac{1+ts_1(x)}{1+ts_X(x)},\qquad
\frac{dP_{\mathrm{obs},t,x}}{dP_{\mathrm{obs},x}}(y)=\frac{1+ts(x,1,y)}{1+ts_1(x)} .
\] With \(|t|\bar s\le1/2\) this gives, uniformly in \(x\) and \(y\),
\(|p_t-p|\le4\bar s|t|\),
\(|F_{\mathrm{obs},t,x}-F_{\mathrm{obs},x}|\le4\bar s|t|\), and a
density ratio in \([1-4\bar s|t|,1+4\bar s|t|]\). Hence
\(e_W(x)=W_1(P_{\mathrm{obs},t,x},P_{\mathrm{obs},x})
\le\int|y|\,|dP_{\mathrm{obs},t,x}-dP_{\mathrm{obs},x}|\le4\bar s|t|M^{1/2}\),
by the Kantorovich--Rubinstein duality with 1-Lipschitz test functions
that vanish at zero. On the \(c_1\)-neighbourhood of
\(F^{-1}_{\mathrm{obs},x}(I)\) the density of \(P_{\mathrm{obs},x}\) is
at least \(\nu_-\), so for \(|t|\le\nu_-c_1/(8\bar s)\) the quantiles at
levels in \(I\) move by at most \(4\bar s|t|/\nu_-\le c_1/2\), and
\(e_Q(x)\le4\bar s|t|/\nu_-\).

\emph{Step 2: \(P_t\in\mathcal M\) with fixed constants.} For \(|t|\)
below a bound \(t_0\) that depends only on \(\bar s\) and the constants,
\(P_t\) satisfies A1 with \(\epsilon\), since
\(p\in[2\epsilon,1-2\epsilon]\) and \(|p_t-p|\le4\bar s|t|\). It
satisfies A4 with \(2M\), since the density ratio is at most \(2\). By
Step 1, \(e_W\le c_0\) and \(e_Q\le c_1\) between \(P\) and \(P_t\) for
small \(|t|\), where \(c_0,c_1\) are the constants of \(P\). So
Lemma~\ref{lem-remainder}(ii), applied with \(P\) as the truth and
\(P_t\) as the estimate, gives
\(|\tau^{\circ}_t-\tau^{\circ}|\le2\bar\nu(e_Q+(1+\kappa)e_W)=O(t)\), so
A2 holds for \(P_t\) with \(\delta\); the same holds for \(-Y\). For A3,
the interval \(I\) is the same for \(P\) and \(P_t\), because it depends
only on \(\epsilon\) and \(\delta\). The \(c_1/2\)-neighbourhood of
\(F^{-1}_{\mathrm{obs},t,x}(I)\) lies in the \(c_1\)-neighbourhood of
\(F^{-1}_{\mathrm{obs},x}(I)\) by Step 1. There the density of
\(P_{\mathrm{obs},t,x}\) is continuous, because \(y\mapsto s(x,1,y)\)
is, and lies in \([\nu_-/2,2\bar\nu]\). So \(P_t\) satisfies A1--A4 with
constants \(\epsilon,\delta,\nu_-/2,2\bar\nu,2M,c_1/2\), uniformly in
\(|t|\le t_0\).

\emph{Step 3: the remainder.} Apply Lemma~\ref{lem-remainder}(iv) with
\(P_t\) as the truth and \(\eta\) as the estimate. This is admissible:
\(p\in[\epsilon,1-\epsilon]\), and the lemma uses nothing about the
estimate beyond this. Its constants \(C\), \(c_0\) and \(c_1/2\) depend
only on the constants of Step 2. By Step 1, the errors \(e_p,e_Q,e_W\)
between \(\eta\) and \(\eta_t\) are at most a constant times \(|t|\) for
every \(x\). So for \(|t|\) small enough, \(e_W(x)\le c_0\) and
\(e_Q(x)\le c_1/2\) for every \(x\), and \[
\bigl|E_{P_t}\{\varphi(O;\eta)\mid X=x\}-m_t(x)\bigr|\le C't^{2}\qquad\text{for all }x .
\] The bound holds in both regimes and when the regimes under \(P\) and
\(P_t\) differ, because Lemma~\ref{lem-remainder}(iv) does not
distinguish these cases. Integrating over the law of \(X\) under \(P_t\)
gives \(|E_{P_t}\varphi(O;\eta)-\psi^{+}(P_t)|\le C't^{2}\).

\emph{Step 4: the derivative.} \(\varphi(\cdot;\eta)\in L_2(P)\), as
shown in the proof of Theorem 2, and \(E_P\varphi(O;\eta)=\psi^{+}(P)\)
by Lemma~\ref{lem-score}(i). So
\(E_{P_t}\varphi(O;\eta)=\psi^{+}(P)+t\,E\{\varphi(O;\eta)s(O)\}\)
exactly, and Step 3 gives the expansion. As \(E\{\psi^{+}s(O)\}=0\), the
derivative is \(E[\{\varphi(O;\eta)-\psi^{+}\}s(O)]\), with a gradient
in \(L_2(P)\) that has mean zero.

\emph{Step 5: the efficient influence function.} \(\mathcal S\) is a
linear space. Its closure in \(L_2(P)\) is the whole of \(L_2^0(P)\),
the mean-zero square-integrable functions, because bounded functions
that are continuous in \(y\) are dense in \(L_2(P)\). To see this, write
a function of \(O\) as \((1-r)g_0(x)+rg_1(x,y)\). Indicators of
rectangles \(A\times(u,v]\) are \(L_2\)-limits of products
\(1_A(x)c(y)\) with continuous bounded \(c\), and such rectangles
generate the product \(\sigma\)-field. Subtracting the mean keeps a
function in \(\mathcal S\). A gradient is unique in the closure of the
tangent set, so \(\varphi-\psi^{+}\) is the efficient influence function
{[}{van der Vaart} (1998), § 25.3; the same paths and closure argument
appear in Example 25.24{]}.

\emph{Step 6: efficiency of the estimator.} The proof of Theorem 2 shows
that
\(\hat\psi^{+}-\psi^{+}=n^{-1}\sum_{i}\{\varphi(O_i;\eta)-\psi^{+}\}+o_p(n^{-1/2})\).
An estimator that is asymptotically linear in the efficient influence
function is regular, where regularity refers to the paths \(P_t\), which
are differentiable in quadratic mean with score \(s\) because
\(dP_t/dP=1+ts\) exactly: along \(t=n^{-1/2}\) the laws are contiguous,
and Le Cam's third lemma gives the same limit of
\(n^{1/2}\{\hat\psi^{+}-\psi^{+}(P_t)\}\) under \(P_t\), with limit
\(N(0,\sigma^{2})\) ({van der Vaart} 1998, Lemma 25.23), and by the
convolution theorem ({van der Vaart} 1998, Theorem 25.20) no regular
estimator has a smaller asymptotic variance.
\end{proof}

No step uses the probability that \(X\) lies near the regime boundary.
The derivative at a point \(x\) on the boundary,
\(\bar\tau(x)=\tau^{\circ}(x)\), is the same from both sides: there
\(\zeta=0\), so the \(p\)-term of the score vanishes, and the derivative
in the cap regime, \(-\zeta/(p^{2}D)\) by Lemma~\ref{lem-score}(iv),
tends to zero at the boundary, matching the interior regime, where \(m\)
does not depend on \(p\). At a kink these one-sided derivatives would
differ, and a boundary of positive probability would destroy
differentiability for the trimming bounds of Heiler et al. (2026). The
slack in A1 and A2 is used only in Step 2, to keep \(P_t\) inside the
region where the constants of Lemma~\ref{lem-remainder} apply.

\subsection{The sign of the remainder in the cap
regime}\label{the-sign-of-the-remainder-in-the-cap-regime}

\begin{refremark}[Outward bias in the cap regime]
Let \(x\) be in the cap regime under both \(\eta\) and \(\hat\eta\).
Then \(D=1/p\), \(\hat D=1/\hat p\) and \(\hat\zeta=\hat q-\hat m\) by
Lemma~\ref{lem-structure}(iii), and (\ref{eq-s-score}) at \(\hat\eta\)
reduces to
\(\varphi(O;\hat\eta)=RY+\kappa R(Y-\hat q)_{+}+(1-R)\hat q\), with no
inverse weights. With \(\Pi(c)=E_{\mathrm{obs}}(Y-c)_{+}\),
Lemma~\ref{lem-structure}(iv) and \(1+\kappa\bar\tau=1/p\) give, for
every estimate, \[
E\{\varphi(O;\hat\eta)\mid X=x\}-m(x)=p\kappa\{\Pi(\hat q)-\Pi(q)+\bar\tau(\hat q-q)\}\ge0,
\qquad q=F^{-1}_{\mathrm{obs}}(1-\bar\tau),
\] a Bregman divergence of the convex function \(\Pi\) at its
subgradient \(-\bar\tau\) at \(q\). This is weak duality for the
conditional-value-at-risk representation of the cap-regime bound, the
sign-matching argument of Dorn et al. (2025) in another model, and the
integral identity of Ji et al. (2023, eq. (93)) for Lee bounds. The
identity uses no density, so it holds for laws with atoms. In the
interior regime the bias of the score has no fixed sign.

\label{rem-cap}

\end{refremark}

\textbf{Proposition 6} (restated). \emph{Suppose that \(0<p(x)<1\),
\(E(Y^{2}\mid R=1,X)\le M\) and the cap binds at the upper endpoint for
almost every \(x\). Suppose that, for every fold \(k\), with probability
tending to one the cap binds under \(\hat\eta_k\) for almost every
\(x\), and that \(\|\hat q_k-\bar q\|_2\to0\) in probability for one
nonrandom function \(\bar q\), the same for all folds, with
\(E\{\bar q(X)^{2}\}<\infty\). Then
\(\liminf_n\operatorname{pr}(\psi^{+}\le\hat\psi^{+}+z_{1-\alpha}\hat\sigma n^{-1/2})\ge1-\alpha\).}

\begin{proof}
For \(c\in L_2(P_X)\) let
\(\varphi_c(O)=RY+\kappa R\{Y-c(X)\}_{+}+(1-R)c(X)\), which is square
integrable. On an event of probability tending to one,
\(\varphi(\cdot;\hat\eta_k)=\varphi_{\hat q_k}\) for all \(k\), and by
Remark~\ref{rem-cap} \(P\varphi_{\hat q_k}\ge\psi^{+}\). So \[
  \hat\psi^{+}-\psi^{+}\ \ge\ (\mathbb P_n-P)\varphi_{\bar q}+\sum_k\frac{n_k}{n}(\mathbb P_{n,k}-P)(\varphi_{\hat q_k}-\varphi_{\bar q}) .
\] Since \(|\varphi_c-\varphi_{c'}|\le(1+\kappa)|c(X)-c'(X)|\), the
second term is, conditionally on the training folds, an average of
centred variables with second moment at most
\((1+\kappa)^{2}\|\hat q_k-\bar q\|_2^{2}\) in each fold. By Chebyshev's
inequality it is \(o_p(n^{-1/2})\). This step uses one limit \(\bar q\)
for all folds; a central limit theorem within each fold would not
suffice, because the training samples overlap. The same bound and the
law of large numbers give
\(\hat\sigma^{2}\to\bar\sigma^{2}=\operatorname{var}(\varphi_{\bar q})\)
in probability. Given \(X\) and \(R=1\), \(\varphi_{\bar q}\) is a
function of \(Y\) with slope at least one, so
\(\bar\sigma^{2}\ge E\{p(X)\operatorname{var}(Y\mid R=1,X)\}\). This is
positive, because the cap cannot bind where \(P_{\mathrm{obs},x}\) is a
point mass. Hence
\(\operatorname{pr}(\psi^{+}>\hat\psi^{+}+z_{1-\alpha}\hat\sigma n^{-1/2})\le\operatorname{pr}\{n^{1/2}(\mathbb P_n-P)\varphi_{\bar q}+o_p(1)<-z_{1-\alpha}\hat\sigma\}\to\alpha\).
\end{proof}

\subsection{Corollary 1}\label{corollary-1}

\textbf{Corollary 1} (restated). \emph{Under the conditions of
Proposition 5, including A5 and A6, with
\(\mu_{0}^{+}=\{\psi^{+}-E(RY)\}/\operatorname{pr}(R=0)\), the estimator
\(\hat\mu_{0}^{+}\) of the main text is asymptotically normal with
influence function
\(\varphi_{0}(O)=\{\varphi(O;\eta)-RY-\mu_{0}^{+}(1-R)\}/\operatorname{pr}(R=0)\),
which is the efficient influence function of \(\mu_{0}^{+}\), and the
sample variance of \(\hat\varphi_{0}\) is consistent.}

\begin{proof}
\emph{Identification.} For every compatible full-data law,
\(E(Y)=E(RY)+\operatorname{pr}(R=0)E(Y\mid R=0)\), and \(E(RY)\) and
\(\operatorname{pr}(R=0)\) are functionals of the law of \(O\). So
\(E(Y\mid R=0)\) is an increasing affine function of \(E(Y)\) with
identified coefficients, and its identified set is the image of
\([\psi^{-},\psi^{+}]\).

\emph{Asymptotic normality.} The proof of Theorem 2 shows
\(\hat\psi^{+}-\psi^{+}=n^{-1}\sum_i\{\varphi(O_i;\eta)-\psi^{+}\}+o_p(n^{-1/2})\).
The averages \(\bar a=n^{-1}\sum_iR_iY_i\) and
\(\bar b=n^{-1}\sum_i(1-R_i)\) are averages of independent terms with
finite variance, because \(E(RY^{2})=E\{p(X)E(Y^{2}\mid R=1,X)\}\le M\)
by A4. The map \(g(u,v,w)=(u-v)/w\) is differentiable at
\((\psi^{+},E(RY),\operatorname{pr}(R=0))\) because
\(\operatorname{pr}(R=0)>0\) by A1. The delta method gives the influence
function \[
  \frac{\{\varphi(O;\eta)-\psi^{+}\}-\{RY-E(RY)\}-\mu_{0}^{+}\{(1-R)-\operatorname{pr}(R=0)\}}
       {\operatorname{pr}(R=0)}=\varphi_{0}(O),
\] the equality because
\(\psi^{+}-E(RY)-\mu_{0}^{+}\operatorname{pr}(R=0)=0\).

\emph{Efficiency.} By Proposition 5, \(\psi^{+}\) is pathwise
differentiable with efficient influence function
\(\varphi(O;\eta)-\psi^{+}\); the two means are pathwise differentiable
with influence functions \(RY-E(RY)\) and
\((1-R)-\operatorname{pr}(R=0)\). By the chain rule \(\mu_{0}^{+}\) is
pathwise differentiable with efficient influence function
\(\varphi_{0}\), and \(\hat\mu_{0}^{+}\) is asymptotically linear in it,
hence regular and efficient ({van der Vaart} 1998, Lemma 25.23).

\emph{Variance.} \(\hat\varphi_{0}\) differs from \(\varphi_{0}\) by
\(\varphi(O;\hat\eta)-\varphi(O;\eta)\), whose mean square tends to zero
by the proof of \(\hat\sigma^{2}\to\sigma^{2}\) in Theorem 2, and by
terms in \(\hat\mu_{0}^{+}-\mu_{0}^{+}\) and
\(\bar b-\operatorname{pr}(R=0)\), which are \(o_p(1)\) and multiply
variables with finite second moment. The variance of \(\varphi_{0}\) is
positive: given \(X\) and \(R=1\), \(\varphi_{0}\) is a constant plus
\(\{g(Y)/(pD)-Y\}/\operatorname{pr}(R=0)\) with
\(g(y)=y+\kappa(y-q)_{+}\). Since \(\tau^{*}\le\bar\tau\) and
\(p(1+\kappa\bar\tau)\le1\), \(pD\le1\), so this function of \(Y\) is
nondecreasing and has slope at least \(\kappa\) on \((q,q+c_{1})\),
where \(Y\) has density at least \(\nu_{-}\) by A3. Hence
\(\operatorname{var}\varphi_{0}\ge E\{\operatorname{var}(\varphi_{0}\mid R=1,X)\}>0\).
\end{proof}

The influence function contains no inverse weights beyond those in
\(\varphi\) and needs no further nuisance; its variance is that of a
contrast between \(\varphi\) and the observed part of the outcome,
scaled by \(1/\operatorname{pr}(R=0)\). The lower endpoint is handled in
the same way. A simulation in the design of §~\ref{sec-s-flex} (additive
nuisances, \(n\in\{2000, 5000\}\), a separate run with 300 replications
for each \(n\), one of which failed to fit) gives coverage of
\([\mu_{0}^{-},\mu_{0}^{+}]\) between 0.90 and 0.95 at nominal level
0.90, and ratios of Monte Carlo standard deviation to mean estimated
standard error between 1.03 and 1.09.

\subsection{The distribution function at a fixed
value}\label{the-distribution-function-at-a-fixed-value}

\begin{refremark}[Inference for the distribution function]
Fix \(t\), write \(Z=1(Y\le t)\) and suppress \(x\) in
\(\varrho_{t}(x)\); \(\kappa=e^{\vartheta}-1\). By Corollary A2(i) the
upper endpoint at \(x\) is \(\min\{g_{1}(x),g_{2}(x)\}\) with
\(g_{1}=e^{\vartheta}\varrho_{t}/(1+\kappa\varrho_{t})\) and
\(g_{2}=p\varrho_{t}+1-p=E(RZ+1-R\mid X=x)\). Their influence functions
are \[
  \varphi_{1}=g_{1}+\frac{e^{\vartheta}}{(1+\kappa\varrho_{t})^{2}}\,\frac{R(Z-\varrho_{t})}{p},\qquad
  \varphi_{2}=RZ+1-R ,
\] the second free of nuisances. By the proof of Corollary A1(i),
\(g_{1}\le g_{2}\) exactly when \(p(1+\kappa\varrho_{t})\le1\). The
endpoint \(E\min(g_{1},g_{2})\) is an aggregated intersection bound
whose two branches cross at an angle, so Theorem 2 does not apply. The
score
\(1(\hat g_{1}\le\hat g_{2})\varphi_{1}+1(\hat g_{1}>\hat g_{2})\varphi_{2}\),
with cross-fitted \(\hat\varrho_{t}\) and \(\hat p\), is asymptotically
normal by the arguments of the papers cited below under A1, a margin
condition \(\operatorname{pr}\{|g_{1}(X)-g_{2}(X)|\le u\}\le Cu^{a}\)
for all \(u>0\) and some \(a>0\), which excludes ties of positive
probability (Levis et al. 2025; Heiler et al. 2026; with \(a=1\),
Semenova 2025a), and nuisance rates fast enough that the misclassified
branch contributes \(o_p(n^{-1/2})\); \(L_2\)-rates \(o_p(n^{-1/4})\)
alone do not ensure this. Two facts hold without the margin condition.
First, the error of misclassification has a sign. Up to products of
nuisance errors, the conditional mean of the score is \(g_{1}(x)\) or
\(g_{2}(x)\), whichever branch is selected, and neither is below
\(\min\{g_{1}(x),g_{2}(x)\}\); so a wrong choice biases the upper
endpoint outwards, by \(|g_{1}(x)-g_{2}(x)|\), and costs nothing at an
exact tie. Second, differentiability is lost at a tie: if
\(g_{1}=g_{2}\) with positive probability, the one-sided derivative
along a submodel is there the smaller of the two branch derivatives,
which is not linear in the direction, so \(E\min(g_{1},g_{2})\) has no
influence function and the notion of efficiency in Proposition 5 does
not apply. The lower endpoint is the same with \(-\vartheta\), the
branches \(\operatorname{expit}(\ell_{t}-\vartheta)\) and
\(p\varrho_{t}=E(RZ\mid X=x)\), and the maximum. The nuisance
\(\varrho_{t}(x)\) can be estimated by any regression of \(Z\) on \(X\)
among the respondents.

A continuous law can also produce a kink. Take the equal mixture of the
uniform laws on \([-2,-1]\) and \([1,2]\) with \(e^{\vartheta}=2\). The
upper expectile has the value \(1/2\), which lies in the gap of the
support, and \(p_c=2/3\). The upper endpoint is constant in \(p\) below
\(p_c\), and its right derivative at \(p_c\) is \(-3/4\), because the
trimming quantile jumps to the edge of the gap. Positivity of the
density at the threshold, as in A3, excludes this.

Within the cap regime a positive density at the expectile is not enough
either. Let the observed law be the mixture of the uniform laws on
\([0,1]\) and \([2,3]\) with weights \(0.9\) and \(0.1\), and
\(e^{\vartheta}=2\). The upper expectile lies in \((0,1)\), where the
density is continuous and positive. At \(p=10/11\) the cap binds with
\(\bar\tau=0.1\), where the quantile function jumps from one to two, and
the upper endpoint has the left derivative \(-0.15\) and the right
derivative \(-1.25\) in \(p\). Assumption A3 excludes this because it
requires a positive density on the whole range \(I\) of levels.

\label{rem-cdf}

\end{refremark}

\section{Application: specification and numerical
results}\label{sec-s-application}

The location and the log scale of \(Y\) given \(X\) and \(R=1\), and the
logit of \(p(x)\), contain the same terms: smooth functions of age,
separately for men and women, and of hours worked; indicators for sex
and Hispanic origin; and penalized effects for the categories of
education, race, marital status, class of worker, industry and
occupation. The CPS specification has an indicator for absence from work
in the reference week, the ACS specification a smooth function of weeks
worked. Industry and occupation enter as grouped recodes in the CPS and
as detailed codes in the ACS. The specifications were fixed before the
first run. The error law is the empirical law of the standardized
residuals in the training folds, and \(\hat p\) is truncated to
\([0.01,0.99]\). In the CPS, the share of nonrespondents with an imputed
value is at most 6.2\% for every covariate with an imputation flag, and
these values are treated as observed.

\emph{All workers in the ACS.} The workers with at least one imputed
covariate form a separate stratum with its own nuisance fit, in which an
unreported covariate is a category or an indicator of its own and no
imputed value is used; the estimate is the average of the scores over
both strata. The fit in this stratum, with 2,845 respondents, is weak in
two ways. First, the training residuals are too narrow: 15\% of the
held-out respondents lie above the estimated 95\% quantile. With the
training residuals the reduction for all workers at \(\vartheta=1\) is
39\%. With the error law taken from the residuals of the other held-out
folds, which restores the calibration, the set of this stratum is much
wider, partly wider than the assumption-free bounds for earnings in the
range of Table~\ref{tbl-cps}, and the reduction is 19\%. Second, 2,381
workers have an estimated response probability of at most 0.02, and only
one of them responded, a practical positivity problem; without them and
with the calibrated law the reduction is 42\%. When imputed covariates
are instead treated as observed, it is 25\%.

Table~\ref{tbl-pit} compares, for respondents in the held-out folds, the
levels of the estimated conditional quantiles with the shares of
outcomes below them. The shares agree with the levels overall. The
deviations in groups with low and high fitted means show that the shape
of the error law varies with the covariates, which the location-scale
form excludes.

\begin{table}

\caption{\label{tbl-pit}Held-out calibration of the location-scale
model: share of respondents with an outcome below the estimated
conditional quantile at the given level. Low and high fitted mean or
scale, below and above the median among respondents.}

\centering{

\begin{tabular}{lrrrrrrrr}
\toprule
Group & $n$ & 0.05 & 0.10 & 0.25 & 0.50 & 0.75 & 0.90 & 0.95\\
\midrule
\addlinespace[0.3em]
\multicolumn{9}{l}{\textbf{American Community Survey}}\\
\hspace{1em}All respondents & 31,305 & 0.056 & 0.107 & 0.254 & 0.499 & 0.746 & 0.893 & 0.944\\
\hspace{1em}Men & 15,818 & 0.055 & 0.107 & 0.255 & 0.501 & 0.745 & 0.891 & 0.940\\
\hspace{1em}Women & 15,487 & 0.058 & 0.107 & 0.252 & 0.497 & 0.747 & 0.895 & 0.948\\
\hspace{1em}Age 25--39 & 11,782 & 0.058 & 0.111 & 0.255 & 0.494 & 0.746 & 0.893 & 0.946\\
\hspace{1em}Age 40--64 & 19,523 & 0.056 & 0.104 & 0.253 & 0.502 & 0.746 & 0.893 & 0.942\\
\hspace{1em}High school or less & 8,403 & 0.066 & 0.114 & 0.250 & 0.492 & 0.745 & 0.897 & 0.949\\
\hspace{1em}Bachelor's degree or more & 13,825 & 0.050 & 0.103 & 0.253 & 0.504 & 0.746 & 0.890 & 0.940\\
\hspace{1em}Low fitted scale & 15,653 & 0.064 & 0.118 & 0.267 & 0.500 & 0.741 & 0.890 & 0.943\\
\hspace{1em}High fitted scale & 15,652 & 0.049 & 0.096 & 0.240 & 0.498 & 0.751 & 0.896 & 0.945\\
\hspace{1em}Low fitted mean & 15,653 & 0.063 & 0.113 & 0.254 & 0.497 & 0.743 & 0.892 & 0.945\\
\hspace{1em}High fitted mean & 15,652 & 0.050 & 0.101 & 0.253 & 0.501 & 0.749 & 0.894 & 0.943\\
\addlinespace[0.3em]
\multicolumn{9}{l}{\textbf{Current Population Survey}}\\
\hspace{1em}All respondents & 30,217 & 0.051 & 0.100 & 0.249 & 0.499 & 0.750 & 0.899 & 0.949\\
\hspace{1em}Men & 15,274 & 0.047 & 0.096 & 0.254 & 0.504 & 0.752 & 0.897 & 0.945\\
\hspace{1em}Women & 14,943 & 0.055 & 0.104 & 0.245 & 0.493 & 0.748 & 0.902 & 0.954\\
\hspace{1em}Age 25--39 & 12,824 & 0.055 & 0.100 & 0.232 & 0.487 & 0.751 & 0.909 & 0.958\\
\hspace{1em}Age 40--64 & 17,393 & 0.047 & 0.100 & 0.262 & 0.507 & 0.749 & 0.892 & 0.943\\
\hspace{1em}High school or less & 8,398 & 0.056 & 0.095 & 0.225 & 0.486 & 0.762 & 0.914 & 0.961\\
\hspace{1em}Bachelor's degree or more & 14,333 & 0.048 & 0.104 & 0.265 & 0.506 & 0.744 & 0.888 & 0.942\\
\hspace{1em}Low fitted scale & 15,109 & 0.044 & 0.102 & 0.269 & 0.514 & 0.748 & 0.888 & 0.941\\
\hspace{1em}High fitted scale & 15,108 & 0.057 & 0.098 & 0.230 & 0.483 & 0.752 & 0.910 & 0.958\\
\hspace{1em}Low fitted mean & 15,109 & 0.060 & 0.102 & 0.228 & 0.480 & 0.748 & 0.909 & 0.959\\
\hspace{1em}High fitted mean & 15,108 & 0.042 & 0.099 & 0.271 & 0.518 & 0.752 & 0.890 & 0.940\\
\bottomrule
\end{tabular}

}

\end{table}%

Table~\ref{tbl-cps} lists the sets plotted in Fig.~\ref{fig-cps} with
their confidence intervals. The respondent means are 10.849 (ACS) and
10.858 (CPS).

\begin{table}[h!]

\caption{\label{tbl-cps}Mean log earnings; values behind
Fig.~\ref{fig-cps}. Sharp set \([\hat\psi^-, \hat\psi^+]\) and interval
with nominal coverage 0.90 for the set; outer set without the cap;
percentage of the sample in which the cap binds for at least one
endpoint; percentage reduction in width by the cap, relative to the
outer set and to its intersection with the assumption-free bounds in
each cell (plug-in estimates, earnings between 1,000 and 1,099,999
dollars).}

\centering{

\centering\begingroup\fontsize{9}{11}\selectfont

\begin{tabular}{rccccrr}
\toprule
$\vartheta$ & Sharp set & Interval & Outer set & Cap (\%) & Outer (\%) & Inters. (\%)\\
\midrule
\addlinespace[0.3em]
\multicolumn{7}{l}{\textbf{American Community Survey}}\\
\hspace{1em}0.00 & 10.831 & {}[10.823, 10.838] & 10.831 & 0 & 0.0 & 0.0\\
\hspace{1em}0.25 & {}[10.796, 10.863] & {}[10.788, 10.870] & {}[10.787, 10.874] & 94 & 24.2 & 24.4\\
\hspace{1em}0.50 & {}[10.778, 10.876] & {}[10.770, 10.884] & {}[10.742, 10.918] & 99 & 43.9 & 42.1\\
\hspace{1em}0.75 & {}[10.764, 10.885] & {}[10.755, 10.893] & {}[10.697, 10.961] & 100 & 54.0 & 49.4\\
\hspace{1em}1.00 & {}[10.751, 10.892] & {}[10.742, 10.900] & {}[10.651, 11.004] & 100 & 60.0 & 52.3\\
\hspace{1em}1.50 & {}[10.727, 10.904] & {}[10.717, 10.913] & {}[10.555, 11.090] & 100 & 66.8 & 52.8\\
\hspace{1em}2.00 & {}[10.704, 10.916] & {}[10.694, 10.924] & {}[10.453, 11.177] & 100 & 70.7 & 50.1\\
\addlinespace[0.3em]
\multicolumn{7}{l}{\textbf{Current Population Survey}}\\
\hspace{1em}0.00 & 10.826 & {}[10.817, 10.835] & 10.826 & 0 & 0.0 & 0.0\\
\hspace{1em}0.25 & {}[10.762, 10.888] & {}[10.752, 10.897] & {}[10.762, 10.888] & 0 & 0.0 & 0.0\\
\hspace{1em}0.50 & {}[10.694, 10.948] & {}[10.684, 10.956] & {}[10.694, 10.948] & 0 & 0.0 & 0.0\\
\hspace{1em}0.75 & {}[10.622, 11.006] & {}[10.611, 11.014] & {}[10.622, 11.006] & 16 & 0.1 & 0.1\\
\hspace{1em}1.00 & {}[10.547, 11.059] & {}[10.534, 11.067] & {}[10.546, 11.062] & 53 & 0.6 & 0.7\\
\hspace{1em}1.50 & {}[10.380, 11.148] & {}[10.365, 11.157] & {}[10.377, 11.173] & 94 & 3.5 & 3.1\\
\hspace{1em}2.00 & {}[10.191, 11.223] & {}[10.170, 11.233] & {}[10.178, 11.282] & 100 & 6.4 & 5.5\\
\bottomrule
\end{tabular}
\endgroup{}

}

\end{table}%

Table~\ref{tbl-gap} gives the sharp bounds for the difference between
nonrespondents and respondents and describes the two thresholds that the
bounds use.

\begin{table}[h!]

\caption{\label{tbl-gap}Sharp bounds for \(E(Y\mid R=0)-E(Y\mid R=1)\)
in log earnings with interval (nominal coverage 0.90); percentage of the
sample in which the cap binds under the estimates at the upper and the
lower endpoint; tail beyond the threshold, percentage of respondents in
the model and among held-out respondents at each endpoint.}

\centering{

\centering\begingroup\fontsize{9}{11}\selectfont

\begin{tabular}{rccrrrrrr}
\toprule
\multicolumn{3}{c}{ } & \multicolumn{2}{c}{Cap binds} & \multicolumn{2}{c}{Upper tail} & \multicolumn{2}{c}{Lower tail} \\
\cmidrule(l{3pt}r{3pt}){4-5} \cmidrule(l{3pt}r{3pt}){6-7} \cmidrule(l{3pt}r{3pt}){8-9}
$\vartheta$ & Bounds & Interval & Upper & Lower & Model & Held out & Model & Held out\\
\midrule
\addlinespace[0.3em]
\multicolumn{9}{l}{\textbf{American Community Survey}}\\
\hspace{1em}0.25 & {}[$-0.90$, $0.24$] & {}[$-0.93$, $0.27$] & 93.75 & 92.27 & 20.6 & 21.2 & 20.3 & 20.7\\
\hspace{1em}0.50 & {}[$-1.22$, $0.47$] & {}[$-1.26$, $0.51$] & 99.35 & 99.08 & 9.5 & 10.1 & 9.4 & 9.9\\
\hspace{1em}0.75 & {}[$-1.46$, $0.62$] & {}[$-1.51$, $0.66$] & 99.85 & 99.81 & 5.5 & 6.1 & 5.5 & 6.2\\
\hspace{1em}1.00 & {}[$-1.68$, $0.75$] & {}[$-1.73$, $0.78$] & 99.95 & 99.93 & 3.6 & 4.1 & 3.6 & 4.3\\
\hspace{1em}1.50 & {}[$-2.09$, $0.96$] & {}[$-2.17$, $1.00$] & 99.99 & 99.98 & 1.8 & 2.2 & 1.8 & 2.3\\
\hspace{1em}2.00 & {}[$-2.49$, $1.15$] & {}[$-2.58$, $1.21$] & 100.00 & 100.00 & 1.0 & 1.2 & 1.0 & 1.5\\
\addlinespace[0.3em]
\multicolumn{9}{l}{\textbf{Current Population Survey}}\\
\hspace{1em}0.25 & {}[$-0.25$, $0.08$] & {}[$-0.26$, $0.09$] & 0.00 & 0.00 & 52.6 & 52.6 & 38.1 & 38.1\\
\hspace{1em}0.50 & {}[$-0.42$, $0.23$] & {}[$-0.43$, $0.24$] & 0.45 & 0.00 & 47.5 & 47.6 & 33.7 & 33.6\\
\hspace{1em}0.75 & {}[$-0.60$, $0.37$] & {}[$-0.61$, $0.38$] & 15.80 & 0.86 & 41.7 & 41.9 & 29.1 & 29.0\\
\hspace{1em}1.00 & {}[$-0.79$, $0.51$] & {}[$-0.81$, $0.52$] & 53.21 & 8.35 & 33.5 & 33.9 & 24.7 & 24.6\\
\hspace{1em}1.50 & {}[$-1.21$, $0.74$] & {}[$-1.24$, $0.75$] & 93.68 & 45.29 & 18.5 & 18.6 & 16.0 & 15.8\\
\hspace{1em}2.00 & {}[$-1.70$, $0.93$] & {}[$-1.73$, $0.94$] & 99.52 & 71.85 & 10.2 & 10.1 & 9.6 & 9.4\\
\bottomrule
\end{tabular}
\endgroup{}

}

\end{table}%

\clearpage

\end{document}